\documentclass[a4paper,11pt]{article}
\usepackage[T1]{fontenc}
\usepackage{lmodern}
\usepackage{amsmath,amssymb,amsthm}
\usepackage[margin=26mm]{geometry}
\usepackage{graphicx}
\usepackage[hidelinks]{hyperref}
\hypersetup{pdftitle={When Basin Probabilities Become Noncomputable in Replicator Dynamics},pdfauthor={Daisuke Hirota}}

\newtheorem{theorem}{Theorem}
\newtheorem{lemma}{Lemma}

\title{When Basin Probabilities Become Noncomputable\\in Replicator Dynamics}
\author{Daisuke Hirota}
\date{}

\begin{document}
\maketitle

\begin{abstract}
In rational two-player games, draw each initial mixed strategy independently and uniformly from its simplex. Under continuous-time replicator dynamics, we compute the probability of convergence to a designated strict pure Nash equilibrium whenever either player has at most two strategies. With three strategies on the smaller side, a fixed game has a noncomputable basin probability. For some \(m\) and every rational \(0<\varepsilon<1\), no algorithm gives enclosures of width at most \(\varepsilon\) for all \(3\times m\) games with designated strict pure Nash equilibria. We also obtain noncomputability in a fixed game whose only Nash equilibrium is strict and pure. For simultaneous exponential multiplicative weights, one rational game with payoffs in \([-1,1]\) has a strict pure Nash equilibrium whose basin probability is noncomputable for every computable step-size sequence with \(0<h_k\le1\) and divergent sum. Synchronous pure best response with least-index tie-breaking gives exact rational basin probabilities.
\end{abstract}

\section{Basin probabilities and the strategy-count threshold}

Under continuous-time replicator dynamics, can we compute the probability of convergence to a designated strict pure Nash equilibrium when the initial mixed strategies are drawn independently and uniformly from their simplices? We start from the question of whether a uniform algorithm exists for rational \(3\times3\) games. Allowing rectangular games as well, we ask how many strategies the smaller side must have for a fixed game with a noncomputable basin probability to occur. In a rational two-player game \((A,B)\), let \(n,m\) be the numbers of strategies and let \(\mu\) denote this initial distribution. For the designated equilibrium \(e\), write \(P_e\) for its basin and \(V(A,B,e)=\mu(P_e)\) for its basin probability.

Given a positive rational width \(\varepsilon\), the algorithm must return rational endpoints \(L,U\) in finite time with \(L\le V(A,B,e)\le U\) and \(U-L\le\varepsilon\). In Type A, we fix one triple \((A,B,e)\) for which no algorithm meets this requirement with \(\varepsilon\) as input. In Type B, for each rational width \(0<\varepsilon<1\) fixed in advance, no algorithm meets the requirement on every input \((A,B,e)\) in the specified family.

\begin{theorem}\phantomsection\label{thm:boundary}
\begin{enumerate}
\item There is a uniform algorithm that computes the basin probability given a rational game with \(\min(n,m)\le2\) and a designated strict pure Nash equilibrium.
\item There is a fixed rational \(3\times m_0\) game with \(m_0<1.3\times10^{27}\) and a strict pure Nash equilibrium whose basin probability is noncomputable.
\item There is a finite \(m_1\) such that, for every rational width \(0<\varepsilon<1\), no algorithm returns an enclosing interval of width at most \(\varepsilon\) on every input consisting of a rational \(3\times m_1\) game and a designated strict pure Nash equilibrium.
\end{enumerate}
\end{theorem}

For square games, Type A and Type B occur at the following sizes.

\begin{theorem}\phantomsection\label{thm:size}
\begin{enumerate}
\item There is a fixed rational \(32\times32\) game with a strict pure Nash equilibrium whose basin probability is noncomputable.
\item Fix any rational \(0<\varepsilon<1\). No algorithm returns an enclosing interval of width at most \(\varepsilon\) on every input consisting of a rational \(33\times33\) game and a designated strict pure Nash equilibrium.
\end{enumerate}
\end{theorem}

Whether a uniform algorithm exists for \(3\times3\) games remains open.
The basin probability \(V\) is lower semicomputable by \eqref{eq:ja-capture-lower-bounds}. In the constructions of Theorems~\ref{thm:boundary}(2) and~\ref{thm:size}(1), \(V\) has Turing degree \(\mathbf{0}'\), the degree of the halting problem. See the \hyperref[par:ja-fixed-degree]{proof of the degree assertion in Appendix~\ref*{app:ja-source-law}}. By cloning nontarget strategies, we extend Type A to every size \(3\times m\) with \(m\ge m_0\) and every square size \(d\ge32\). With the same clone counts for every input, Type B likewise extends to each fixed \(3\times m\) with \(m\ge m_1\) and each fixed \(d\times d\) with \(d\ge33\). See \hyperref[par:ja-strategy-cloning]{Appendix~\ref*{app:ja-source-law} on enlarging the game}.

\paragraph*{Organization}
The finite-time certificates of Section~\ref{sec:reduction} serve both the algorithm for two strategies on one side and the reduction for three. After the constructions for square games and games with a unique equilibrium, Section~\ref{sec:update-rules} treats the same probability under two discrete-time update rules. The code and data for the finite checks in Appendix~\ref{app:ja-verification} are available in the \href{https://github.com/anmo-fish/replicator-basin-verification}{verification repository on GitHub}.

\paragraph*{Conventions and notation}
Write \(p\in\Delta^{n-1}\), \(q\in\Delta^{m-1}\) for the mixed strategies. Rows are indexed by \(0,\ldots,n-1\) and columns by \(0,\ldots,m-1\). The continuous-time replicator equations are
\[
 \dot p_i=p_i\bigl((Aq)_i-p^{\mathsf T}Aq\bigr),\qquad
 \dot q_j=q_j\bigl((B^{\mathsf T}p)_j-p^{\mathsf T}Bq\bigr).
\]

\section{Related work}

Zhong~\cite[Definition 1.1 and Theorems 2.1 and 3.1]{Zhong2009} gave an example in which the basin of an asymptotically stable hyperbolic equilibrium of a computable system is an effective union of rational open balls, yet the rational open balls meeting its complement cannot be effectively enumerated. Gra\c{c}a and Zhong constructed an analytic system for which the distance to the complement of the basin is noncomputable~\cite[Definition 2.4 and Theorem 3.2 of arXiv:1409.1163]{GZ2015}. They also gave an example in which this noncomputability persists under small \(C^1\) perturbations~\cite[Definition 2.3 and Theorem A]{GZ2024}.

Andrade, Frongillo, and Piliouras~\cite[Definition 1, Theorem 1, and Corollary 2 of the arXiv version]{AFP} simulated a universal machine on an invariant submanifold of the replicator dynamics of a matrix game. Even with the game fixed, it is undecidable whether the trajectory from the point encoding the input tape reaches the open set corresponding to a specified halting output. In our reduction we track the computation on each input \(w\) from a set of initial points of positive measure and recover whether it halts from the basin probability.

Panageas and Piliouras~\cite{PP2016} used basin measures in potential games to evaluate the average performance of replicator dynamics.

\section{Finite-time capture and the halting problem}\label{sec:reduction}

A uniform payoff gap near a strict equilibrium gives a capture neighborhood \(G\) by \eqref{eq:ja-capture-neighborhood}. The basin \(P_e\) consists of the initial points that enter \(G\) in finite time. Let \(\Phi_k\) be the time-\(k\) flow map. For an integer \(k\ge0\) and a closed rational box \(C\), the certificate succeeds in finite time if \(\Phi_k(C)\subset G\). We run these tests in parallel over all pairs and measure finite unions of certified boxes to approximate \(V\) from below. See \eqref{eq:ja-box-capture} and \eqref{eq:ja-capture-lower-bounds}.

For Type A, we fix the game and compute, from an input \(w\), a closed rational box \(C_w\) of positive measure \(b_w\) in the interior of the product of simplices. If the machine halts, \(C_w\subseteq P_e\). Otherwise \(C_w\cap P_e=\varnothing\). The lower bounds \(d_k\) outside \(C_w\) increase to \(\mu(P_e\setminus C_w)\) by \eqref{eq:ja-capture-lower-bounds}. Thus \(d_k\) tends to \(V\) in the nonhalting case, whereas \(d_k\le V-b_w\) in the halting case. If \(V\) were computable, we could obtain the upper endpoint \(U\) of an enclosing interval of width less than \(b_w\), and \(U-d_k<b_w\) would certify nonhalting. Running the search for this inequality and the machine itself in parallel would decide halting (Lemma~\ref{lem:ja-localization}).

For Type B, we construct the payoff matrices from the input so that a set of initial points of measure at least \(1-\delta\) runs the same computation. If the machine halts, \(V\ge1-\delta\), and otherwise \(V\le\delta\). An enclosing interval of width \(\varepsilon\) distinguishes the cases when \(1-2\delta>\varepsilon\) (Lemma~\ref{lem:ja-gap}).

\section{An algorithm when one player has at most two strategies}

If one player has just one strategy, the probability of convergence to the strict target equilibrium is one. For two rows, take the initial point in the interior of the product of simplices and use the empirical frequency \(u(t)=t^{-1}\int_0^t p_1(s)\,ds\) and the payoff lines \(\ell_j(u)=B_{0j}+(B_{1j}-B_{0j})u\). If column \(j_*\) attains the upper envelope, then \(q_j(t)/q_{j_*}(t)=[q_j(0)/q_{j_*}(0)]e^{t(\ell_j(u(t))-\ell_{j_*}(u(t)))}\). See \eqref{eq:binary-flow-mean} and Figure~\ref{fig:proof-ideas}(a).

On each open interval of the upper envelope, let \(g(v)\) be the average of \(A_{1j}-A_{0j}\) over the column group sharing the maximal payoff line, weighted by the initial column probabilities. The function \(W(v)=-\int_0^v g(a)\,da\) is constant on the interval of accumulation points of \(u(t)\). Suppose this interval has positive length and choose a closed subinterval in its interior. Each sufficiently late upward crossing of that subinterval contributes at least a fixed positive amount to the time integral of the dissipation \(\mathcal D\) in \eqref{eq:binary-flow-dissipation}. There are infinitely many such crossings, but the time integral of \(\mathcal D\) is finite (Appendix~\ref{app:ja-binary-convergence}). Hence \(u(t)\) converges to a single value \(s\). For target \((0,0)\), strictness gives convergence when \(s=0\). Conversely, convergence implies \(p_1(t)\to0\) and hence \(s=0\). For noncapture, enumerate the possible maximizing sets on the intervals, at the intersections, and at the endpoints of the upper envelope, and apply the tests for the corresponding cases in Appendix~\ref{app:ja-binary-enumeration}.

For example, suppose the maximizing set \(J\) at an interior point \(s\) contains two columns with slopes \(d_{j_0}\ne d_{j_1}\), where \(d_j=B_{1j}-B_{0j}\). Project the trajectory to \(x=\log(p_1/p_0)\) and \(Y=\log(q_{j_1}/q_{j_0})/(d_{j_1}-d_{j_0})\). For a constant \(\beta\) determined by the log ratios within \(J\), the limiting system is \(\dot x=F_\beta(Y)\), \(\dot Y=(1+e^{-x})^{-1}-s\), as in \eqref{eq:binary-flow-restricted-field}. If the limit set of the projected trajectory is a regular closed orbit of this system, enclose its \(Y\)-projection between rational bounds \(Y_L,Y_R\). If \(Y(t_0)\in(Y_L,Y_R)\) and \eqref{eq:binary-flow-energy-trap} holds at some time \(t_0\), then \(Y\) never reaches either bound and \(x\) remains bounded. These conditions certify that the initial point lies outside the basin.

The exceptional set not covered by the certificates has measure zero (Appendices~\ref{app:ja-binary-certificates} and~\ref{app:ja-binary-flow-null}). Once the lower bounds \(L_+,L_-\) for capture and for the complement satisfy \(1-L_+-L_-\le\varepsilon\), return \([L_+,1-L_-]\).

\section{Noncomputability with three strategies on the smaller side}

\begin{figure}[t]
\centering
\includegraphics[width=\linewidth]{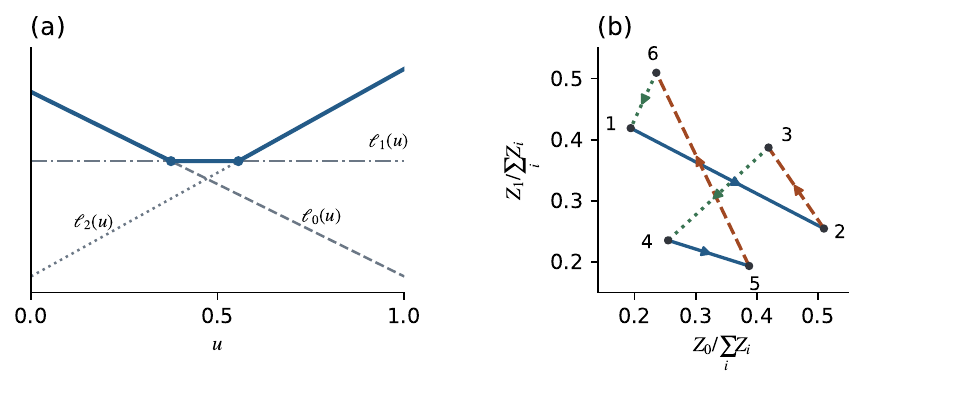}
\caption{(a) Three payoff lines and their upper envelope.
(b) Projection of the reference clock in Appendix~\ref{app:ja-three-clock}.}
\label{fig:proof-ideas}
\end{figure}

For positive initial frequencies, let \(Z\) be the integrated row frequencies, with \(\dot Z=p\). For any pair of columns,
\[
 \log\frac{q_j(t)}{q_k(t)}
 =\log\frac{q_j(0)}{q_k(0)}+(B_{\cdot j}-B_{\cdot k})^{\mathsf T}(Z(t)-Z(0)).
\]
For the fixed game, choose three columns with linearly independent payoff differences \(B_{\cdot j}-B_{\cdot j_0}\) relative to a reference column \(j_0\). Choose \(Z(0)\) so that the constant offsets \(\beta_j\) in \eqref{eq:ja-three-offset} vanish for those three columns. Let the row scores satisfy \(X_i(0)=\log p_i(0)\) and \(\dot X_i=(Aq)_i\). The ideal system selects a row \(i\) maximizing \(X_i\) and a column \(j\) maximizing \(B_{\cdot j}^{\mathsf T}Z\), and sets \(\dot Z=\mathbf e_i\), \(\dot X=A_{\cdot j}\). We build a clock in which the leading row cycles through six intervals and returns to a section where two rows tie for the lead. On the section, \(R\) is the scale of the clock and \(U_1,U_2\) are the data coordinates. The reference return matrix \(M\) multiplies these coordinates by 8 and the remaining direction by \(1/512\) (Appendix~\ref{app:ja-three-clock} and Figure~\ref{fig:proof-ideas}(b)).

Assign a center \((c_{s,1},c_{s,2})\) to each state \(s\) of a reversible two-counter machine. To encode the counter value \(c_i\), we take the displacement \(U_i/R-c_{s,i}\) proportional to \(\theta_i b^{-c_i}\), where \(b>1\) is fixed and \(\theta_i\) ranges in a short interval about one. See \eqref{eq:ja-three-encoding}. In the ideal system the ratio \(Z_1/Z_2\) is constant during the first interval of a round. For each state, it separates the four combinations of zero and positive counter values into disjoint bands. The band determines the leading column and, at return, the center moves to that of the next state. Tests preserve the displacement, and increments and decrements multiply it by a constant, as in \eqref{eq:ja-three-instruction-map}.

In the actual flow, \(R_k\) grows by a factor of at least four per round, and the additive error after normalization is \(O(1/R_k)\) by \eqref{eq:ja-three-round-error}. We break each increment or decrement into smaller instructions with intermediate states, executing one per round. In a round, the magnitude of the ideal displacement \(U_i/R-c_{s,i}\) stays at least \(1/\lambda\) times its previous value, with \(1<\lambda<2\). The sum of the relative errors introduced over all rounds is thus bounded by a constant times a geometric series with ratio \(\lambda/4\). By increasing the initial depth, we can keep this sum below the margin for the zero tests. Then small changes in the initial encoding on the section still produce the same instruction sequence.

We use a fixed machine with an undecidable halting problem (Appendix~\ref{app:ja-three-machine}) and encode its input in the initial counter values. At a halt, a pulse keeps target row 0 in the lead while \(\dot Z\) is close to \(\mathbf e_0\). In that direction the target column's score increases faster than those of the other columns. The target column takes the lead and the trajectory enters the capture neighborhood. A nonhalting trajectory keeps returning to the section where the two leading rows tie. Flowing backward for times in a short open interval from an open subset of the section crossed upward at \(X_0-X_2=0\) gives a full-dimensional open set. We take a closed rational box in this set (Appendix~\ref{app:ja-three-tracking}) and apply Lemma~\ref{lem:ja-localization}. The column bound is given in Appendix~\ref{app:ja-column-bound}.

For Type B, take \(Z(0)=0\) and use a preparation column \(H\) to increase the frequency of row 1. On a preparation set of measure at least \(1-\delta\), let \(T\) be the time at which \(X_1-X_0\) returns to zero from above. Then \(Z(T)=T\mathbf e_1+O(1)\), where \(\mathbf e_1\) is the unit vector for row 1 and the error is uniform in the initial point and the preparation scale \(M\), with \(T\asymp M\). We use column \(C_0\) to enter an input-dependent path and start the computation by crossing \(X_0-X_2=0\) in the direction of increasing \(X_0-X_2\). We vary the payoffs and the path with the input and the prescribed width, while keeping the number of columns fixed (Appendix~\ref{app:ja-three-preparation}).

\section{Upper bounds for square games}

For Theorem~\ref{thm:size}(1), a block of 32 rows and 31 columns runs a binary tag system. Each step deletes a fixed number of letters from the front of a word and appends a fixed word determined by the first letter before deletion. See the \hyperref[par:ja-fixed-binary-tag]{tag system in Appendix~\ref*{app:square-fixed}} and Lemma~\ref{lem:ja-square-core}. When the word becomes too short for another deletion, target row \(H\) takes the lead and the probability of the added target column grows, as in \eqref{eq:ja-square-core-release} and \eqref{eq:ja-square-column}. In this \(32\times32\) game, trajectories from the box encoding the input enter the capture neighborhood if and only if the machine halts.

For Theorem~\ref{thm:size}(2), we add one preparation strategy to each side. If the computation after preparation halts, \(V\ge1-\delta\). Otherwise \(V\le\delta\) (Appendix~\ref{app:square-loader} and Lemma~\ref{lem:ja-gap}).

\section{Noncomputable convergence probability with a unique Nash equilibrium}

We enlarge the game so that no computation strategy belongs to the support of a Nash equilibrium. On trajectories satisfying the entry conditions, keeping the target mass small lets the computation run until the machine halts, or indefinitely on a nonhalting input.

\begin{theorem}\phantomsection\label{thm:unique}
The following hold for continuous-time replicator dynamics.
\begin{enumerate}
\item There is a fixed finite game with integer payoffs whose only Nash equilibrium is strict and pure and has a noncomputable basin probability.
\item There is a finite \(d\) such that, for each fixed rational width \(0<\varepsilon<1\), no algorithm returns an enclosing interval of width at most \(\varepsilon\) for the basin probability on every rational \(d\times d\) game whose only Nash equilibrium is strict and pure.
\end{enumerate}
\end{theorem}

We take the game that runs the two-counter machine (Appendix~\ref{app:mwu-payoffs}) and give each computation strategy three copies, one for each type in a carrier game. In a candidate equilibrium with positive mass on computation strategies on both sides, compare the payoffs of types with the same computation label. By \eqref{eq:ja-carrier-type-difference}, the marginal type distributions conditional on computation strategies form the unique equilibrium of the carrier game, the uniform pair. Against a uniform opponent type, the target strategy and the computation strategy of each type have the same expected carrier payoff, as in \eqref{eq:ja-unique-target-payoff}. The remaining payoff terms strictly favor the target strategy for any distribution of the computation labels. The target is also the unique best response to the opponent's target. Thus no computation strategy can belong to an equilibrium support.

Along the specified entry trajectories, the gap between the largest of the three carrier scores and their arithmetic mean is bounded below by a positive constant times the time since entry. This holds while the target mass and its integral in carrier time stay below their bounds (Lemma~\ref{lem:ja-unique-core}). The resulting upper bound on the target log-odds keeps the target mass below the logical clock's tracking threshold on each round, by \eqref{eq:ja-unique-target-suppression} and \eqref{eq:ja-unique-target-cap}. In the first halting round, suppression lasts until the reference end time \(T_n\) of the third window, given by \eqref{eq:ja-unique-stop-time}. At \(T_n\), the stop-bit log ratio \(F\) is at least the stop threshold \(H_F\) on both sides, and then the release-bit log ratio \(G\) increases by \eqref{eq:ja-unique-flag-speeds}. Once \(G\) reaches the release threshold \(H_G\) on both sides, the additional payoff from the release bit gives the target strategy a strict payoff advantage. See the \hyperref[par:ja-unique-capture]{capture estimate in Appendix~\ref*{app:unique-fixed}}. If the computation never halts, suppression continues. Thus, on the input boxes for the fixed game and the preparation sets for the fixed-width family, trajectories converge to the unique equilibrium exactly when the computation halts (Appendices~\ref{app:unique-fixed} and~\ref{app:unique-width}).

\section{Update rules and basin probabilities}\label{sec:update-rules}

In simultaneous exponential multiplicative weights update (MWU), both players use expected payoffs against the opponent's mixed strategy before the update. On update \(k\) with step size \(h_k>0\), the rule is
\[
 p_i^+=\frac{p_i\exp(h_k(Aq)_i)}{\sum_a p_a\exp(h_k(Aq)_a)},\qquad
 q_j^+=\frac{q_j\exp(h_k(B^{\mathsf T}p)_j)}{\sum_b q_b\exp(h_k(B^{\mathsf T}p)_b)}.
\]
In synchronous pure best response, each player also uses the opponent's pre-update mixed strategy and switches to a pure strategy maximizing expected payoff. Ties are broken by least index. In both cases the initial distribution is \(\mu\).

\begin{theorem}\phantomsection\label{thm:update-rules}
\begin{enumerate}
\item For MWU with any fixed positive rational step size \(h\), the basin probability of a designated strict pure Nash equilibrium is computable in every rational \(2\times2\) game. For this step size there also exists a fixed finite rational game with a strict pure Nash equilibrium whose basin probability is noncomputable.
\item There is a single finite rational game with payoffs in \([-1,1]\) and a strict pure Nash equilibrium whose MWU basin probability is noncomputable for every computable step-size sequence fixed in advance with \(0<h_k\le1\) and \(\sum_{k\ge0}h_k=\infty\). A sequence here is computable if \(h_k\) can be approximated uniformly in the index and the requested precision.
\item Under synchronous pure best response, the basin probability of a designated strict pure Nash equilibrium in any finite rational game can be computed exactly as a rational number.
\end{enumerate}
\end{theorem}

The MWU construction stores counters in log ratios of mixed-strategy probabilities. We track instructions in cumulative time for both fixed and variable step sizes. For synchronous pure best response, rational polytope volumes give the probabilities of moving to each pure strategy profile on the first update. Subsequent updates follow a finite graph.

For Theorem~\ref{thm:update-rules}(1), the two-strategy algorithm is in Appendix~\ref{app:mwu-binary} and the fixed-step noncomputability example is in Appendix~\ref{app:mwu-launch}. Appendix~\ref{app:mwu-variable-step} proves the variable-step result in (2), and Appendix~\ref{app:ja-best-response} proves the pure best-response result in (3).

\section{Minimum size and a conjecture}

By Theorems~\ref{thm:boundary}(1) and~\ref{thm:size}(1), the least side length \(d_\ast\) of a square game exhibiting Type A satisfies \(3\le d_\ast\le32\).

\paragraph*{Conjecture}
There is a rational \(3\times4\) game with a strict pure Nash equilibrium whose basin probability under continuous-time replicator dynamics is noncomputable.

If the conjecture holds, cloning a nontarget row gives a \(4\times4\) example (Appendix~\ref{app:ja-source-law}). Then \(d_\ast\) is 3 or 4, according as a fixed \(3\times3\) game with a noncomputable basin probability exists or not.

\appendix
\section{Capture certificates and the halting problem}\label{app:ja-reduction}

Let the target equilibrium be \(e=(0,0)\). Since the equilibrium is strict,
we can choose rational numbers \(0<\eta<1/2\) and \(\gamma>0\) such that,
whenever \(p_0,q_0\ge1-\eta\),
\[
 (Aq)_0-(Aq)_i\ge\gamma\quad(i\ne0),\qquad
 (B^{\mathsf T}p)_0-(B^{\mathsf T}p)_j\ge\gamma\quad(j\ne0)
\]
hold. To verify each inequality it suffices to check the vertices of the
opponent's truncated simplex. If a player has no alternative strategy, the
corresponding conditions are vacuous.

In continuous time, in the interior we have
\[
 \frac{d}{dt}\log(p_i/p_0)\le-\gamma,\qquad
 \frac{d}{dt}\log(q_j/q_0)\le-\gamma
 \quad(i,j\ne0)
\]
and in discrete time, under simultaneous exponential MWU, the change in each
log ratio per update is at most \(-h_k\gamma\). For both dynamics the sums of
the ratios decrease, so the capture neighborhood
\begin{equation}\label{eq:ja-capture-neighborhood}
 G=\{(p,q):p_0,q_0>1-\eta\}
\end{equation}
is forward invariant. Each ratio tends to zero as time tends to infinity in
the continuous case and by \(\sum_k h_k=\infty\) for MWU. Every alternative
strategy whose initial coordinate is zero keeps that coordinate zero.
Conversely, any trajectory converging to \(e\) enters \(G\) in finite time
or after finitely many updates.

Let \(\Phi_k\) be the flow map at time \(k\) in continuous time and the map
after \(k\) updates for MWU. Capture and forward invariance of \(G\) give
\begin{equation}\label{eq:ja-capture-preimages}
 P_e=\bigcup_{k\in\mathbb N_0}\Phi_k^{-1}(G).
\end{equation}
We take boxes in affine coordinates obtained by dropping one coordinate from
each simplex and measure distances in the maximum norm.
We enumerate the pairs consisting of a closed rational box \(C\) in the
interior of the product of simplices and an integer \(k\in\mathbb N_0\) for which
\begin{equation}\label{eq:ja-box-capture}
 \Phi_k(C)\subset G
\end{equation}
holds. For each pair we refine an interval enclosure of the image and output
the pair when the entire enclosure lies in \(G\). Since \(\Phi_k(C)\) is
compact, every pair satisfying the inclusion is output in finite time. We run
this semidecision procedure in parallel on all pairs. In continuous time we
use the polynomial vector field to compute a speed bound \(M_f\) and a
Lipschitz bound \(L_f>0\) on a rational outer box containing the product of
simplices in its interior. Use step size \(\Delta=T/N\) in Euler's method up
to time \(T\). For the exact solution \(z(t)\) and the Euler iterates \(z_j\)
from the same initial point, set \(e_j=\|z_j-z(j\Delta)\|_\infty\).
A step from \(z_j\) inside the outer box satisfies
\(e_{j+1}\le(1+L_f\Delta)e_j+L_fM_f\Delta^2/2\).
Solving this recurrence from \(e_0=0\) bounds the global error by
\(M_f\Delta(e^{L_fT}-1)/2\). The exact solution stays in the product of
simplices. Thus, if this bound is smaller than the distance from the product
of simplices to the boundary of the outer box, all computed points stay
inside the outer box by induction. We subdivide the initial box and add
the maximum distance within each subbox from its center, multiplied by
\(e^{L_fT}\), to the global error bound. This gives an enclosure of
\(\Phi_k(C)\). For MWU with payoffs bounded by \(K\) in absolute
value, the denominator in the \(j\)-th update is at least \(e^{-Kh_j}\).
Given a computable sequence of step sizes, we apply interval bounds for
the exponential and division over \(k\) updates.

In these coordinates \(\mu\) has density \((n-1)!(m-1)!\).
Let \(F_k\) be the union of the first \(k\) certified boxes.
Let \(F_{w,k}\) be the union of those first \(k\) boxes that are
disjoint from a closed rational box \(C_w\). Since each \(\Phi_k^{-1}(G)\)
and \(P_e\setminus C_w\) are open, the two enumerations cover \(P_e\) and
\(P_e\setminus C_w\), respectively, off the boundary of the simplices.
Consequently,
\begin{equation}\label{eq:ja-capture-lower-bounds}
 \mu(F_k)\uparrow V,\qquad
 \mu(F_{w,k})\uparrow\mu(P_e\setminus C_w).
\end{equation}
We compute the measure of each finite union by subdividing the boxes at
their edge endpoints to eliminate overlaps.

\paragraph*{Certificates on both sides}
Suppose sufficient conditions for lying outside the basin are effectively
given as open conditions. We also enumerate rational boxes contained in their
finite-time preimages. In continuous time, openness allows us to restrict the
search to rational times. If \(L_+,L_-\) are the measures of finite unions of
boxes certified to be captured and boxes certified to lie outside the basin,
respectively, then
\begin{equation}\label{eq:ja-two-sided-enclosure}
 L_+\le V\le 1-L_-,\qquad (1-L_-)-L_+=1-L_+-L_-.
\end{equation}
If the set missed by both enumerations has measure zero, then
\(L_++L_-\to1\). We can therefore return the interval as soon as
\(1-L_+-L_-\le\varepsilon\).

The lower bounds \(\mu(F_{w,k})\) on \(\mu(P_e\setminus C_w)\) are used to
decide halting in a fixed game. For a prescribed interval width, we use a
gap between the basin probabilities in the halting and nonhalting cases.

\begin{lemma}[Localization in a fixed game]\label{lem:ja-localization}
Fix a machine with an undecidable halting set. Suppose that for a fixed game
and target equilibrium \(e\), the lower bounds in
\eqref{eq:ja-capture-lower-bounds} on \(\mu(P_e\setminus C)\) can be effectively
enumerated for each closed rational box \(C\). Suppose that from a machine input
\(w\) we can compute a closed rational box \(C_w\) of positive measure. If
\(C_w\subseteq P_e\) when the machine halts and \(C_w\cap P_e=\varnothing\)
when it does not halt, then \(V\) is noncomputable.
\end{lemma}
\begin{proof}
The number \(b_w=\mu(C_w)>0\) is rational. If \(V\) is computable, we can
obtain the upper endpoint \(U\) of a guaranteed interval of width at most
\(b_w/4\). Let \(d_k=\mu(F_{w,k})\) be the lower bounds in
\eqref{eq:ja-capture-lower-bounds} on \(\mu(P_e\setminus C_w)\). If the
machine halts, then \(d_k\le V-b_w\), so \(U-d_k\ge b_w\) for every \(k\).
If the machine does not halt, then \(d_k\to V\), so
\(U-d_k\to U-V\le b_w/4\). Run the machine while searching for a \(k\) with
\(U-d_k<b_w\). In either case, one of the two procedures succeeds in finite
time and decides halting.
\end{proof}

\begin{lemma}[Decision at a prescribed width]\label{lem:ja-gap}
Fix a machine with an undecidable halting set. Fix rational numbers
\(0<\varepsilon<1\) and \(0<2\delta<1-\varepsilon\). Suppose that from an
input \(w\) to the machine we can compute a rational game and a target
equilibrium with \(V\ge1-\delta\) when the machine halts and \(V\le\delta\)
when it does not halt. There is no algorithm that returns a guaranteed
interval of width at most \(\varepsilon\) for this family of inputs.
\end{lemma}
\begin{proof}
Let \(U\) be the upper endpoint of the returned interval. If the machine
halts, then \(U\ge1-\delta\). If it does not halt, then
\(U\le V+\varepsilon\le\delta+\varepsilon<1-\delta\). This comparison of
rational numbers decides halting.
\end{proof}

\subsection{Computable initial distributions and strategy cloning}\label{app:ja-source-law}

Suppose the initial distribution \(\nu\) is absolutely continuous with respect
to \(\mu\) and that the \(\nu\)-measures of rational boxes are uniformly
computable. For example, for a probability distribution with a computable
continuous density on the interior of the simplices, the integrals over the
interior of a box and the interior of its complement can both be approximated
from below. Since the boundary of a box has measure zero and the total mass is
one, the measure of the box is computable. Write \(V_\nu=\nu(P_e)\).

By partitioning each finite union into boxes, we obtain the lower bounds in
\eqref{eq:ja-capture-lower-bounds} with \(\nu\) in place of \(\mu\). If one
player has at most two strategies, the \(\mu\)-null set excluded in
Appendix~\ref{app:ja-binary-flow} is also \(\nu\)-null. Thus
\eqref{eq:ja-two-sided-enclosure} applies to the \(\nu\)-measures of the finite
unions inside and outside the basin and gives approximations to \(V_\nu\) at
any guaranteed width.

\phantomsection\label{par:ja-fixed-degree}
\paragraph*{Turing degree of the basin probability in the fixed examples}
Suppose \(\nu\) assigns positive measure to every interior rational box with
positive side lengths. In the fixed games of Theorem~\ref{thm:boundary}(2)
and Theorem~\ref{thm:size}(1), we can compute a rational lower bound
\(0<c_w\le\nu(C_w)\) for the interior box \(C_w\) associated with input \(w\)
to the universal machine. In the proof of Lemma~\ref{lem:ja-localization},
replace \(b_w\) by \(c_w\) and \(d_k\) by \(\nu(F_{w,k})\) to reduce the
halting problem to approximating \(V_\nu\) to arbitrary precision.
Conversely, \(V_\nu>q\) is semidecidable for each rational \(q\). A halting
oracle decides this comparison, so bisection of a rational interval gives
approximations to \(V_\nu\). Thus \(V_\nu\) has Turing degree \(\mathbf{0}'\)
in these fixed examples.

\paragraph*{Uncomputability at every prescribed width}
Use the same initial distribution \(\nu\ll\mu\) for games of the prescribed
shape. For a width \(0<\varepsilon<1\), absolute continuity gives a rational
\(0<\delta<(1-\varepsilon)/2\) such that
\begin{equation}\label{eq:ja-width-absolute-continuity}
 \mu(U)\le\delta \quad\Longrightarrow\quad
 \nu(U)<(1-\varepsilon)/2
\end{equation}
holds. Here \(\delta\) is a constant for the fixed \(\nu,\varepsilon\).
Carrying out the construction for the uniform distribution with this
\(\delta\) gives \(\mu(P_e^c)\le\delta\) when the machine halts and
\(\mu(P_e)\le\delta\) when it does not halt. Thus \(V_\nu\) is greater than
\((1+\varepsilon)/2\) in the halting case and less than
\((1-\varepsilon)/2\) in the nonhalting case. Comparing the upper endpoint of
an interval of width \(\varepsilon\) with \((1+\varepsilon)/2\) decides
halting. The argument applies to the constructions in
Theorem~\ref{thm:boundary}(3) and Theorem~\ref{thm:size}(2).

\paragraph*{Increasing the number of strategies}\phantomsection\label{par:ja-strategy-cloning}
Take the player with \(r\) strategies to be the row player and let
\(r_a\ge1\) be the number of strategies corresponding to the original row
\(a\). Keep a single copy of the target row. Within each group the copies
receive the same payoff, and only their total probability enters the
opponent's payoffs. Summing the equations within each group gives the original
replicator equations, and the target remains a strict pure Nash equilibrium.
Since summation leaves both target probabilities unchanged, the basin in the
enlarged game is the preimage of \(P_e\) under the summation map.

Let \(\nu\) be the pushforward of the uniform distribution for the enlarged
game under the summation map. The simplex of ways to split the total
probability \(p_a\) has volume \(p_a^{r_a-1}/(r_a-1)!\). Thus the pushforward
density after repeated cloning is
\begin{equation}\label{eq:ja-multiple-clone-density}
 \frac{d\nu}{d\mu}(p,q)=
 \frac{(\sum_a r_a-1)!}{(r-1)!}
 \prod_a\frac{p_a^{r_a-1}}{(r_a-1)!}.
\end{equation}
If strategies are cloned for both players, take the product of the row and
column densities.

Cloning a single nontarget row \(i\) gives \(r_i=2\) and \(r_a=1\) for the
other rows, so \(d\nu/d\mu=rp_i\). This operation preserves noncomputability
of the basin probability in any fixed game. For \(F_k\) from
\eqref{eq:ja-capture-lower-bounds} and a rational \(0<\eta<1\), splitting
according to \(p_i<\eta\) and \(p_i\ge\eta\) gives
\[
 \mu(P_e\setminus F_k)\le (r-1)\eta+\frac{\nu(P_e)-\nu(F_k)}{r\eta}
\]
as an error bound. If \(\nu(P_e)\) is computable, we can choose \(\eta\)
small and, using \(\nu(F_k)\uparrow\nu(P_e)\), find a \(k\) for which the
right-hand side is smaller than the prescribed width. The value \(\mu(F_k)\)
and this error bound then allow us to compute \(\mu(P_e)\).

The \(\nu\)-measure of a rational box is computable and is positive for
interior boxes, so the reduction in Lemma~\ref{lem:ja-localization} applies
to Type A. For Type B, choosing the same copy counts for all inputs in the
game family fixes \(\nu\) and allows a common choice of \(\delta\) in
\eqref{eq:ja-width-absolute-continuity}.

\section{The continuous-time proof when one player has two strategies}
\label{app:ja-binary-flow}

We prove Theorem~\ref{thm:boundary}(1). Interchanging the players if necessary,
we label the row and column of the target equilibrium \(e\) by \(0\). If the
row player has a single strategy, \(\log(q_0/q_j)\) grows at the constant rate
\(B_{00}-B_{0j}>0\) for every competing column \(j\ne0\), so \(V=1\).
We now consider two row strategies and \(m\) column strategies. The boundary
of the product of simplices is null under the initial distribution \(\mu\),
so we consider trajectories with all coordinates positive.

\subsection{Empirical frequencies and energy}

We construct a function \(W\) from the upper envelope of the column payoff
lines and show that the accumulation values of the empirical frequency lie
on a single level of \(W\). Let \(P=p_1\) be the probability of row \(1\)
and let \(x=\log(p_1/p_0)\) be the row log ratio. Write
\(\sigma(x)=(1+e^{-x})^{-1}\) and \(S(x)=\log(1+e^x)\). For columns
\(j=0,\ldots,m-1\), put
\[
  g_j=A_{1j}-A_{0j},\qquad
  d_j=B_{1j}-B_{0j},\qquad
  \ell_j(v)=B_{0j}+d_j v
\]
so that strictness of the target equilibrium gives \(g_0<0\) and
\(\ell_0(0)>\ell_j(0)\) for \(j\ne0\). With initial column probabilities
\(w_j=q_j(0)\) and empirical frequency \(u(t)=t^{-1}\int_0^t P(\tau)\,d\tau\),
integration of the column log-ratio equations gives
\begin{equation}
\label{eq:binary-flow-mean}
 q_j(t)=\frac{w_j e^{t\ell_j(u(t))}}{\sum_k w_k e^{t\ell_k(u(t))}},
 \qquad
 \dot x=F_t(u),\qquad
 t\dot u=\sigma(x)-u ,
\end{equation}
where \(F_t(v)=\sum_j g_j w_je^{t\ell_j(v)}/\sum_j w_je^{t\ell_j(v)}\).

Let \(I\) be a column group, consisting of all columns with identical
\(\ell_j\), and put
\begin{equation}\label{eq:binary-flow-group-mean}
 w_I=\sum_{j\in I}w_j,\qquad g_I=\sum_{j\in I}w_jg_j/w_I
\end{equation}
for its weight and row payoff difference. Since the probability ratios
within a column group are constant, the columns of \(I\) can be combined in
\(F_t\) into a single term of weight \(w_I\) and row payoff difference
\(g_I\). Throughout, \(j\) indexes the original columns. The upper envelope
of the payoff lines for distinct groups consists of finitely many intervals,
with a unique maximizing group on each open interval. Write \(g(v)\) for
the row payoff difference of that group and set
\begin{equation}\label{eq:binary-flow-potential}
 W(v)=-\int_0^v g(a)\,da,\qquad W_t(v)=-\int_0^v F_t(a)\,da
\end{equation}
For fixed initial weights, uniformly for \(t\ge1\),
\begin{equation}
\label{eq:binary-flow-integral}
 \sup_{0\le v\le1}|W_t(v)-W(v)|\le C/t,\qquad
 \sup_{0\le v\le1}|\partial_tW_t(v)|\le C/t^2
\end{equation}
Indeed, on an interval with maximizing line \(\ell_*\), the probability of
a column \(j\) in another group is bounded by a constant times
\(\exp[-t(\ell_*-\ell_j)]\). Since \(\partial_t F_t\) is the weighted covariance
of \(g_j\) and \(\ell_j\), we can replace \(\ell_j\) by \(\ell_j-\ell_*\)
to bound its absolute value by
\(\sum_j C(\ell_*-\ell_j)e^{-t(\ell_*-\ell_j)}\). If the nonnegative affine
function \(\delta=\ell_*-\ell_j\) is nonconstant on the interval, then
integration with respect to \(\delta\) shows that the integrals of
\(e^{-t\delta}\) and \(\delta e^{-t\delta}\) are \(O(t^{-1})\) and
\(O(t^{-2})\), respectively. For a positive constant \(\delta\), both
integrals are exponentially small. Summing over the finitely many intervals
gives \eqref{eq:binary-flow-integral}.

Put \(Z=x/t\) and \(D=\max(0,Z)-u Z\ge0\). Differentiating the energy
\[
 E(t)=S(x(t))/t-u(t)Z(t)+W_t(u(t))
\]
with respect to \(\log t\) and substituting \eqref{eq:binary-flow-mean} gives
\begin{equation}\label{eq:binary-flow-energy}
 \frac{dE}{d\log t}=-S(x)/t+(2u-\sigma(x))Z+t\partial_tW_t(u)
                 \le -2D+C/t.
\end{equation}
For the upper bound in \eqref{eq:binary-flow-energy}, we use
\(0\le S(x)-\max(0,x)\le\log 2\) and
\(0\le\max(0,x)-\sigma(x)x\le |x|e^{-|x|}\). The energy \(E\) is bounded below,
and \(E+C/t\) is nonincreasing. Thus \(E\) has a finite limit and \(D\) is
integrable with respect to \(\log t\). The bounded payoff differences give
bounds on \(Z\), \(dZ/d\log t\), and \(du/d\log t\), so \(D\) is Lipschitz
continuous in \(\log t\). Consequently \(D\to0\). Since
\(E=D+W(u)+O(1/t)\), \(W\) takes the same value at every accumulation value
of \(u\). In particular, if
\(\underline u=\liminf u<\overline u=\limsup u\), then continuity implies
that \(W\) is constant on \([\underline u,\overline u]\).

\subsection{Ruling out repeated crossings of a flat interval}\label{app:ja-binary-convergence}

Suppose \([\underline u,\overline u]\) has positive length and \(W\) is
constant on it. We choose a closed subinterval in its interior and show that
each sufficiently late upward crossing dissipates a fixed positive amount.
First, \(\underline u>0\). Indeed, by strictness of the target equilibrium
there is a \(\delta>0\) such that if \(0\le u\le\delta\) at a sufficiently
late time, then \(\dot x\le g_0/2<0\). At a downward crossing of
\(u=\delta\), we have \(P\le\delta\). Afterward \(P\) decreases, so
\(u\le\delta\) persists and \(P,u\to0\). The same conclusion holds if
\(u\le\delta\) eventually. Thus \(\liminf u=0\) implies \(\limsup u=0\).

List in increasing order as \(s_1,\ldots,s_k\) the endpoints of
\([\underline u,\overline u]\) and the points in it where distinct payoff
lines meet on the upper envelope. Let
\(J_i=\{j:\ell_j(s_i)=\max_a\ell_a(s_i)\}\) and put
\[
 Y_i=t(u-s_i),\qquad
 F_i(y)=\frac{\sum_{j\in J_i}w_jg_j e^{d_j y}}
               {\sum_{j\in J_i}w_j e^{d_j y}},\qquad
 G_i(y)=\int_0^y F_i(v)\,dv
\]
On a sufficiently small closed neighborhood of each \(s_i\), the payoff lines
outside \(J_i\) are separated uniformly from the maximum. Hence
\(F_t(u)=F_i(Y_i)+O(e^{-ct})\) in that neighborhood. On each closed interval
between neighborhoods, a single group maximizes the payoff and its row payoff
difference is zero because \(W\) is flat. There \(F_t(u)=O(e^{-ct})\).
On the side of \(s_i\) toward the flat interval, \(F_i(y)\) tends
exponentially to zero in the corresponding tail. Hence
\(F_i(Y_i)=O(e^{-ct})\) whenever \(u(t)\) lies on that side at least a
fixed positive distance from \(s_i\).

Choose a nondecreasing \(C^1\) function \(\zeta(u)\) that equals \(s_i\) on
each neighborhood of \(s_i\) and interpolates smoothly between the
neighborhoods. Take \(\zeta\) constant to the left of the first neighborhood
and to the right of the last,
with \(\zeta'\) bounded below by a positive constant on a closed subinterval
between two adjacent neighborhoods. Choose the support of \(\zeta'\) to be
a compact subset of \((0,1)\). With \(\Phi'(u)=\zeta'(u)\log(u/(1-u))\),
define
\[
 H(t)=S(x)-\zeta(u)x-\sum_{i=1}^k G_i(Y_i)+\Phi(u)
\]
At sufficiently late times \(u\) lies in the neighborhoods and the intervals
between them. Since \(\dot Y_i=P-s_i\),
\begin{align}
 \dot H
 &= -\zeta'(u)\bigl(x-\log(u/(1-u))\bigr)\dot u
    +(P-\zeta(u))F_t(u)-\sum_i(P-s_i)F_i(Y_i)\notag\\
 &= -\underbrace{\zeta'(u)\bigl(x-\log(u/(1-u))\bigr)\dot u}_{\mathcal D(t)}
    +O(e^{-ct}).
 \label{eq:binary-flow-dissipation}
\end{align}
By \(\dot u=(P-u)/t\) and monotonicity of \(\sigma\), we have
\(\mathcal D(t)\ge0\).

The function \(H\) is bounded below. We have \(S(x)-\zeta(u)x\ge0\), and
\(\Phi\) is bounded. In all tails corresponding to the flat interval,
\(F_i\) tends exponentially to zero, so \(G_i\) is bounded above there.
Outside the left endpoint \(s_1=\underline u\), as \(Y_1\to-\infty\),
\(G_1\) can diverge to \(+\infty\) only if \(F_1(-\infty)<0\). In that
case, at sufficiently late times and for sufficiently negative \(Y_1\),
we have \(\dot x<-\eta\) for some \(\eta>0\). Here we use
\(\liminf u=\underline u\) to keep \(u\) in the neighborhood of the left
endpoint whenever it is to the left of that endpoint. At a downward
crossing of a negative threshold for \(Y_1\), we have \(P\le s_1\).
Then \(\dot x<-\eta\) and \(\dot Y_1\le0\) persist, so \(u\to0\),
contradicting \(\underline u>0\). The same contradiction arises if at a
late time the trajectory is already below the threshold and stays there.
Thus \(Y_1\) is eventually bounded below in this case. If \(s_k<1\),
then at the right endpoint \(G_k\) can diverge to \(+\infty\) as
\(Y_k\to+\infty\) only if \(F_k(+\infty)>0\). In that case, at an upward
crossing of a positive threshold we have \(P\ge s_k\). Then \(\dot x>\eta\)
and \(\dot Y_k\ge0\) persist, so \(u\to1\), contradicting
\(\limsup u=s_k<1\). The same contradiction arises if the trajectory is
already above the threshold at a late time and stays there. If \(s_k=1\),
then \(Y_k=t(u-1)\le0\). The lower bound for \(H\) and
\eqref{eq:binary-flow-dissipation} therefore imply that the time integral of
\(\mathcal D\) is finite.

Now take a closed interval \([a,b]\subset(0,1)\) between neighborhoods with
\(\zeta'\ge c_0>0\). For a sufficiently late upward crossing, consider the
time from the last visit to \(a\) before the first arrival at \(b\). Over
this time interval, \(\int|\dot x|\,dt\) is exponentially small in its
starting time. At arrival at \(b\) we have \(P\ge b\), so
\(x\ge\log(b/(1-b))-o(1)\) throughout the crossing. On
\([a,a+(b-a)/3]\), the difference \(x-\log(u/(1-u))\) is bounded below
by a positive constant. The total upward variation of \(u\) in this part
is at least \((b-a)/3\). Since \(\mathcal D(t)\ge0\) on the rest as well,
each crossing contributes at least a fixed positive amount to the integral.
If \(\underline u<\overline u\), infinitely many such crossings occur,
contradicting finiteness of the dissipation integral. Thus \(u\) converges
for every interior initial point.

\subsection{Capture by the target equilibrium and certificates outside its basin}\label{app:ja-binary-certificates}

Let \(s=\lim_{t\to\infty}u(t)\). If \(s=0\), then by
\eqref{eq:binary-flow-mean} and strictness of the target equilibrium we have
\(q_0\to1\) and \(\dot x\to g_0<0\), so the trajectory converges to \(e\).
Suppose henceforth that \(s>0\) and let
\(J=\{j:\ell_j(s)=\max_a\ell_a(s)\}\) index the columns whose payoff lines
attain the maximum at \(s\). Fix \(j_0\in J\). At sufficiently late times,
the ratios \(q_j/q_{j_0}\) for \(j\notin J\) are at most \(C e^{-ct}\).
This follows from \eqref{eq:binary-flow-mean} since
\(\ell_j(u)-\ell_{j_0}(u)\) is bounded above by a negative constant. Write
\(t_0\) for the time at which we test the certificate,
\(a_j=q_j(t_0)/q_{j_0}(t_0)\) for \(j\notin J\), and \(M=\max_j|g_j|\).
We bound the contribution of columns outside \(J\) up to the first exit
of \(x\) from an interval \(I_x\). If for rational \(\kappa_j>0\) we have
\begin{equation}\label{eq:binary-flow-external-gap}
 \ell_j(\sigma(x))-\ell_{j_0}(\sigma(x))\le-\kappa_j
 \qquad (j\notin J,\ x\in I_x)
\end{equation}
then up to the first exit,
\begin{equation}\label{eq:binary-flow-external-odds}
 q_j(t)\le \frac{q_j(t)}{q_{j_0}(t)}
 \le a_j e^{-\kappa_j(t-t_0)},\qquad
 \int_{t_0}^t q_j(v)\,dv\le a_j/\kappa_j.
\end{equation}

We exclude initial points at which the weighted average of the \(g_j\) in
some column group vanishes despite at least one nonzero \(g_j\). For each
group \(I\) containing at least one \(g_j\ne0\), the equation
\begin{equation}\label{eq:binary-flow-group-cancellation}
 \sum_{j\in I}w_jg_j=0
\end{equation}
defines a proper hyperplane in the initial column coordinates. The finite
union of these hyperplanes is \(\mu\)-null. Henceforth, a column group with
zero row payoff difference has \(g_j=0\) for every column in the group.

\paragraph{A single maximizing group.}
If \(J\) consists of one group, then \(g_J\) from
\eqref{eq:binary-flow-group-mean} is the limit of \(\dot x\). If \(g_J<0\),
then \(s=0\), and if \(g_J>0\), then \(s=1\). If \(g_J=0\), then \(\dot x\)
is integrable, \(x\to x_\infty\in\mathbb R\), and
\(s=\sigma(x_\infty)\in(0,1)\). In this case, choose a rational interval
\(I_x=[x_L,x_R]\) satisfying \eqref{eq:binary-flow-external-gap} with
\(x_\infty\) in its interior. Since all \(g_j\) in \(J\) are zero,
\(|x-x(t_0)|\) is at most \(\sum_{j\notin J}|g_j|a_j/\kappa_j\) up to the
first exit. Thus if
\begin{equation}\label{eq:binary-flow-row-interval}
 \sum_{j\notin J}|g_j|a_j/\kappa_j
  <\min\{x(t_0)-x_L,\ x_R-x(t_0)\}
\end{equation}
then there is no exit. Since \(x\) stays bounded, the trajectory lies
outside the basin. Condition \eqref{eq:binary-flow-row-interval} is open and
the trajectories in this case satisfy it at sufficiently late times.

If the payoff difference is positive and \(s=1\), choose \(x_L\) large
enough that \(I_x=[x_L,\infty)\) satisfies
\eqref{eq:binary-flow-external-gap}. The probability ratios within the
group are constant, so we can evaluate \(g_J\) from the current state. Under
the open condition
\begin{equation}\label{eq:binary-flow-positive-group}
 x(t_0)>x_L,\qquad g_J>2M\sum_{j\notin J}a_j
\end{equation}
we have \(\dot x\ge g_J-2M\sum_{j\notin J}a_j>0\) up to the first exit.
Thus \(x\ge x_L\) persists, certifying that the trajectory lies outside the
basin.

\paragraph{A tie between payoff lines with different slopes.}
Here \(s\) is the frequency at which distinct payoff lines meet on the upper
envelope, so \(s\) is rational. Choose \(j_0,j_1\in J\) with
\(d_{j_1}\ne d_{j_0}\). Then
\[
 Y=\frac{\log(q_{j_1}/q_{j_0})}{d_{j_1}-d_{j_0}},
 \qquad \dot Y=P-s,\qquad Y(t)=Y(0)+t(u(t)-s).
\]
It follows that \(Y(t)/t\to0\). For every \(j\in J\) we also have
\(\log(q_j/q_{j_0})=(d_j-d_{j_0})Y+\beta_j\), where \(\beta_j\) is
independent of time. Set \(\beta_{j_0}=\beta_{j_1}=0\) and write \(\beta\)
for the remaining free constant coordinates. Define the row payoff
difference conditional on the column belonging to \(J\) and its primitive by
\begin{equation}\label{eq:binary-flow-restricted-field}
 F_\beta(Y)=
 \frac{\sum_{j\in J}g_j e^{\beta_j+(d_j-d_{j_0})Y}}
      {\sum_{j\in J}e^{\beta_j+(d_j-d_{j_0})Y}},\qquad
 G_\beta(Y)=\int_0^Y F_\beta(v)\,dv
\end{equation}
and put \(K_s(x)=S(x)-sx\) and \(H_s=K_s(x)-G_\beta(Y)\). Writing the
actual row log-ratio equation as \(\dot x=F_\beta(Y)+\xi\), we obtain
\[
 |\xi|\le 2M\sum_{j\notin J}q_j,\qquad
 \dot H_s=(P-s)\xi.
\]
Thus \(H_s\to H_\infty\) with \(|H_s(t)-H_\infty|\le C e^{-ct}\). If
\(F_\beta\) vanishes identically, then the payoff difference of each group
is zero. Indeed, distinct groups contribute distinct rational exponents to
the numerator of \(F_\beta\). For a suitable positive integer \(k\), its
numerator therefore has the form
\begin{equation}\label{eq:binary-flow-laurent}
 \sum_c C_c(\beta)z^{kc},\qquad
 z=e^{Y/k},\qquad C_c(\beta)=
 \sum_{\substack{j\in J\\d_j-d_{j_0}=c}}g_j e^{\beta_j}
\end{equation}
If this Laurent polynomial is nonzero, multiplying by a positive monomial
gives an ordinary polynomial. The payoff matrices therefore determine finite
upper bounds for the number of zeros and their multiplicities. If
\(F_\beta(Y)\to0\) as \(Y\to+\infty\) or \(Y\to-\infty\), the convergence
on that side is exponential.

\paragraph{An interior tie \(0<s<1\).}
If \(F_\beta\equiv0\), then \(x\) has a finite limit \(x_\infty\) and
\(s=\sigma(x_\infty)\). Away from the hyperplanes
\eqref{eq:binary-flow-group-cancellation}, we have \(g_j=0\) for all
\(j\in J\). Choose a rational interval satisfying
\eqref{eq:binary-flow-external-gap} that contains the limit of \(x\) in
its interior. Then \eqref{eq:binary-flow-row-interval} bounds the
displacement due to columns outside \(J\). Now suppose \(F_\beta\) is
nonzero as a function. The function \(K_s\) attains its unique minimum
\(K_s^{\min}\) at \(x_*=\log(s/(1-s))\) and diverges to infinity in both
directions.

Suppose \(Y(t)\) visits arbitrarily far into a tail where \(F_\beta\) has a
nonzero limit. If \(G_\beta\to-\infty\) along that tail, the values of
\(H_s=K_s-G_\beta\) along those visits contradict the finite energy limit,
since \(K_s\) is bounded below. In the right tail if \(F_\beta(+\infty)>0\), and in the left
tail if \(F_\beta(-\infty)<0\), we have \(G_\beta\to+\infty\).
If the trajectory enters the far right tail, it does so with \(P\ge s\),
and there \(\dot x\) is bounded below by a positive constant. If it enters
the far left tail, it does so with \(P\le s\), and there \(\dot x\) is bounded
above by a negative constant. In either case \(Y\) continues moving outward, contradicting
\(Y/t\to0\). The same contradiction occurs if the trajectory is already in
the tail at a late time and stays there. If \(F_\beta\to0\) in a tail,
then \(G_\beta\to G_\pm\in\mathbb R\). If
\(H_\infty+G_\pm<K_s^{\min}\), the trajectory cannot enter that tail far
enough out. If \(H_\infty+G_\pm>K_s^{\min}\), then sufficiently far out
\(|P-s|\) is bounded below by a positive constant, and the sign of
\(P-s\) cannot change in the tail. Once the trajectory crosses outward, it
cannot leave the tail, again contradicting \(Y/t\to0\). We exclude the
remaining equality levels for the tails and the critical levels containing
equilibria of the limiting system (\(\sigma(x)=s,\ F_\beta(Y)=0\)).
\begin{equation}\label{eq:binary-flow-interior-exceptions}
\begin{aligned}
 H_\infty&=K_s^{\min}-G_\pm
       &&\text{(in a tail where \(G_\beta\to G_\pm\in\mathbb R\))},\\
 H_\infty&=K_s^{\min}-G_\beta(y_*)
       &&\text{(\(F_\beta(y_*)=0\))}.
\end{aligned}
\end{equation}
We show in Appendix~\ref{app:ja-binary-flow-null} that these initial points
have measure zero. Away from \eqref{eq:binary-flow-interior-exceptions},
\(Y\) is bounded. Since \(H_s\) converges and \(K_s(x)\to+\infty\) as
\(|x|\to\infty\), \(x\) is bounded as well. Because the perturbation
satisfies \(\xi\to0\), the \(\omega\)-limit set is invariant under the
flow of \(\dot x=F_\beta(Y)\), \(\dot Y=\sigma(x)-s\). To see this,
follow the trajectory for any fixed finite time forward and backward from
a sequence of times at which the trajectory approaches a limit point, and
apply continuous dependence on finite time intervals. The \(\omega\)-limit
set is compact and connected, and it lies on the regular energy level
\(K_s(x)-G_\beta(Y)=H_\infty\). Each connected component of a regular
level is a single orbit of a nonvanishing vector field, so the compact
invariant limit set is a single closed curve. The equation
\(K_s(x)=H_\infty+G_\beta(Y)\) has two solutions when the right-hand side
exceeds \(K_s^{\min}\), the single solution \(x_*\) when it equals the
minimum, and no solution when it is smaller. Thus at both endpoints of the
projection of the closed curve onto the \(Y\)-axis,
\(H_\infty+G_\beta(Y)=K_s^{\min}\). Since we excluded the critical levels
in \eqref{eq:binary-flow-interior-exceptions}, we have \(F_\beta\ne0\)
at both endpoints. We can therefore choose rational numbers \(Y_L,Y_R\)
just outside the two endpoints satisfying
\(H_\infty<K_s^{\min}-G_\beta(Y)\).
For as long as the trajectory lies in \(Y_L<Y<Y_R\), for \(j\notin J\)
we have
\[
 \log\frac{q_j(t)/q_{j_0}(t)}{q_j(t_0)/q_{j_0}(t_0)}
 =(\ell_j(s)-\ell_{j_0}(s))(t-t_0)
 +(d_j-d_{j_0})(Y(t)-Y(t_0)).
\]
The coefficient of \(t-t_0\) is strictly negative, and the interval width
bounds \(Y(t)-Y(t_0)\). Suppose \(Y(t_0)\in(Y_L,Y_R)\) and the initial
energy plus an upper bound for \(\int|\dot H_s|\,dt\) up to the first exit
satisfies
\begin{equation}\label{eq:binary-flow-energy-trap}
 H_s(t_0)+2M\sum_{j\notin J}
 \frac{a_j e^{|d_j-d_{j_0}|(Y_R-Y_L)}}{\ell_{j_0}(s)-\ell_j(s)}
 <\min_{Y\in\{Y_L,Y_R\}}\bigl(K_s^{\min}-G_\beta(Y)\bigr)
\end{equation}
Then there is no exit and \(x\) stays bounded. The right-hand side is the
minimum energy on the boundary \(Y=Y_L,Y_R\) and exceeds \(H_\infty\).
Since \(H_s(t_0)\to H_\infty\) and \(a_j\to0\), condition
\eqref{eq:binary-flow-energy-trap} holds for sufficiently late \(t_0\).

\paragraph{An endpoint tie \(s=1\).}
Here \(\dot Y=P-1\le0\). Suppose \(Y\to-\infty\). If \(F_\beta\le0\)
for sufficiently negative \(Y\), then integrability of \(\xi\) implies
that \(x\) is bounded above, contradicting \(u\to1\). Thus by
\eqref{eq:binary-flow-laurent}, \(F_\beta>0\) on some left tail. Choose a
rational threshold \(Y_R\) for that tail and take \(x_L\) large enough that
\(I_x=[x_L,\infty)\) satisfies \eqref{eq:binary-flow-external-gap}.
By \(\dot Y\le0\) and \eqref{eq:binary-flow-external-odds}, if
\begin{equation}\label{eq:binary-flow-endpoint-tail}
 Y(t_0)<Y_R,\qquad
 x(t_0)-x_L>2M\sum_{j\notin J}a_j/\kappa_j
\end{equation}
then \(Y<Y_R\) persists and \(x\) never falls to \(x_L\). On the actual
trajectory we have \(\dot x\ge-Ce^{-ct}\) from some time onward, so \(x\)
has a finite limit or tends to \(+\infty\). A finite limit contradicts
\(u\to1\), so \eqref{eq:binary-flow-endpoint-tail} holds at sufficiently
late times.

If \(Y\to y_*\in\mathbb R\), then \(1-P\) is integrable and is uniformly
continuous by boundedness of the payoff rates. Hence \(P\to1\).
If \(F_\beta(y_*)<0\), this is impossible. If \(F_\beta(y_*)>0\), choose a
rational interval around \(y_*\) on which \(F_\beta\) has a lower bound
\(2\lambda>0\). When \(I_x=[x_L,\infty)\) satisfies
\eqref{eq:binary-flow-external-gap}, if
\begin{equation}\label{eq:binary-flow-endpoint-interval}
 x(t_0)>x_L,\quad Y_L<Y(t_0)<Y_R,\quad
 2M\sum_{j\notin J}a_j<\lambda,\quad
 \frac{e^{-x(t_0)}}{\lambda}<Y(t_0)-Y_L
\end{equation}
then \(\dot x\ge\lambda\) and
\(\int_{t_0}^t(1-P)\,dv\le e^{-x(t_0)}/\lambda\) up to the first exit, so no
exit occurs. This gives another certificate for lying outside the basin that
holds from some time onward. Finally suppose \(F_\beta(y_*)=0\). If
\(F_\beta\equiv0\), integrability of \(\dot x\) contradicts \(x\to+\infty\).
In the remaining case, \(K_1(x)\to0\) gives the critical level
\begin{equation}\label{eq:binary-flow-endpoint-exceptions}
 H_\infty=-G_\beta(y_*),\qquad F_\beta(y_*)=0.
\end{equation}

\subsection{Null sets for critical levels and finite tail levels}
\label{app:ja-binary-flow-null}

We use volume preservation in log-ratio coordinates to show that the initial
points corresponding to the exceptions in
\eqref{eq:binary-flow-interior-exceptions} and
\eqref{eq:binary-flow-endpoint-exceptions} form a null set.

Take the row log ratio \(x\) and the \(m-1\) free column log ratios as
coordinates. The log-ratio equations express the velocity of each player's
coordinates as a function of the other player's coordinates alone. Hence the
flow has zero divergence and preserves Lebesgue measure in these coordinates.
Since the velocity is bounded, the flow map at any finite time is a
diffeomorphism of the whole space. In these coordinates the original uniform
product measure has density \((m-1)!\,p_0p_1\prod_{j=0}^{m-1} q_j\), which is
bounded above.

For each candidate \(s,J\) with a tie between maximizing lines of different
slopes, the map from the column log ratios to
\((Y,\beta,(\log(q_j/q_{j_0}))_{j\notin J})\) is linear with a constant
nonzero determinant. For fixed \(s,J\), the flow preserves \(\beta\) on every
trajectory. The derivative of the flow map is therefore block triangular.
Since its full determinant is \(1\), on each slice of fixed \(\beta\) the
flow also preserves Lebesgue measure in the remaining coordinates. We can
partition the initial points into countably many ranges to fix bounds on the
initial log ratios, the time from which the exponential decay estimate holds,
and the constants \(C,c\). On any subset with these data fixed, we estimate
volume on a slice of fixed \(\beta\). Bounded velocities give a width of
\(O(1+t)\) for the log ratios at time \(t\), so the volume factor from all
coordinates except the one being estimated is bounded by a polynomial in
\(t\).

For interior \(s\), on every slice of fixed \(\beta\) the right-hand sides
of \eqref{eq:binary-flow-interior-exceptions} take finitely many values
\(h\). If \(H_\infty=h\), then \(|K_s(x)-G_\beta(Y)-h|\le Ce^{-ct}\).
Fixing \(Y\) as well, we find that for every \(b\in\mathbb R\) the set of
\(x\) satisfying \(|K_s(x)-b|\le Ce^{-ct}\) has length \(O(e^{-ct/2})\).
Indeed, on a fixed interval around the minimum, \(K_s''\) has a positive
lower bound, and on the two remaining half-lines, \(|K_s'|\) has a
positive lower bound. Even after multiplying by the polynomial factor from
the remaining coordinates, the volume at time \(t\) tends to zero. By
volume preservation, the initial volume is zero.

For \(s=1\) and a finite limit of \(Y\), we also fix a compact interval
containing \(Y\) at late times from countably many candidates. On a fixed
slice \(\beta\) for which \(F_\beta\) is nonzero as a function, at every
point some derivative of \(G_\beta\) of positive order is nonzero. This
follows from \(G_\beta'=F_\beta\) and \eqref{eq:binary-flow-laurent}.
By compactness we can subdivide the interval into finitely many small
intervals, each with a positive lower bound on the absolute value of some
derivative of order \(r\ge1\). On such an interval, if \(r+1\) points
satisfying \(|G_\beta(Y)-b|\le\delta\) are pairwise at least \(\eta\)
apart, the absolute value of their divided difference is bounded by
\(O(\delta\eta^{-r})\). The mean value theorem for divided differences gives
\(\eta\le C''\delta^{1/r}\). Thus if \(\eta>C''\delta^{1/r}\), the set can
be covered by at most \(r\) neighborhoods of radius \(\eta\), and its
length is \(O(\delta^{1/r})\) uniformly in \(b\).

Fix \(x\) at time \(t\) and apply this estimate to
\[
 |K_1(x)-G_\beta(Y)+G_\beta(y_*)|\le Ce^{-ct},
 \qquad F_\beta(y_*)=0
\]
There are finitely many candidates for \(y_*\) on each slice. The exponential
decay of the sublevel set's width dominates the polynomial growth of the
volume factor from the remaining coordinates. Thus the exceptional set has
zero initial volume on the slice. The constants in the width bound may depend
on the fixed \(\beta\). Integrating over the \(\beta\)-slices by Fubini's theorem and
taking the union over the countably many ranges and the finitely many
choices of \(s,J\), we find that the initial points satisfying
\eqref{eq:binary-flow-interior-exceptions} or
\eqref{eq:binary-flow-endpoint-exceptions} form a \(\mu\)-null set.

\subsection{Computing the measure from both sides}\label{app:ja-binary-enumeration}

To certify that initial points lie outside the basin, take a rational
representative of each open interval of the upper envelope, together with the
breakpoints and endpoints. For each such \(s>0\), let \(J\) be the set of
maximizing columns at \(s\), and test the following certificates.
\[
\begin{array}{l|c|l}
\text{Candidate condition}&\text{Certificate}&\text{Rational bounds to enumerate}\\ \hline
g_j=0\ (j\in J)&\eqref{eq:binary-flow-row-interval}&x_L,x_R\\
s=1,\ J\text{ is one group}&\eqref{eq:binary-flow-positive-group}&x_L\\
0<s<1,\ \text{tie between different slopes}&\eqref{eq:binary-flow-energy-trap}&Y_L,Y_R\\
s=1,\ \text{tie between different slopes}&\eqref{eq:binary-flow-endpoint-tail}&x_L,Y_R\\
s=1,\ \text{tie between different slopes}&\eqref{eq:binary-flow-endpoint-interval}&x_L,Y_L,Y_R
\end{array}
\]
For a candidate satisfying the first row, test only that certificate. In the
event of a tie, compute \(Y,\beta\) from the current log ratios. Use interval
bounds for exponentials, logarithms, and integrals over finite intervals to
verify the strict inequalities throughout the box. Along with
\eqref{eq:binary-flow-energy-trap}, check \(Y(t_0)\in(Y_L,Y_R)\). For
\eqref{eq:binary-flow-endpoint-interval}, enumerate rational \(\lambda>0\)
and subdivide \([Y_L,Y_R]\) to certify \(F_\beta>2\lambda\) throughout
the interval. When the certificate uses \eqref{eq:binary-flow-external-gap},
take \(I_x=[x_L,x_R]\) for \eqref{eq:binary-flow-row-interval} and
\(I_x=[x_L,\infty)\) for \eqref{eq:binary-flow-positive-group},
\eqref{eq:binary-flow-endpoint-tail}, and \eqref{eq:binary-flow-endpoint-interval}.
The payoff difference is affine in \(P=\sigma(x)\), so we verify the strict
inequality at the endpoints of \(\overline{\sigma(I_x)}\) for a choice
of \(\kappa_j>0\) with slack.

To certify the positivity \(F_\beta>0\) on a left tail needed in
\eqref{eq:binary-flow-endpoint-tail}, use the coefficients \(C_c(\beta)\)
in \eqref{eq:binary-flow-laurent}. The coefficient for a group \(I\) of
columns with the same payoff line is a positive constant times
\(\sum_{j\in I}w_jg_j\). After omitting groups with all \(g_j=0\), the
remaining coefficients can vanish only on
\eqref{eq:binary-flow-group-cancellation}. For the smallest exponent
\(c_0\), certify \(C_{c_0}>0\) by a strictly positive lower bound and
search for a rational \(Y_R\) satisfying
\(\sum_{c>c_0}|C_c|e^{(c-c_0)Y_R}<C_{c_0}\). Then \(F_\beta\) is positive
throughout \(Y\le Y_R\).

Inside the basin, we certify capture using \eqref{eq:ja-capture-preimages}.
Every initial point outside the basin, except on the null sets in
\eqref{eq:binary-flow-group-cancellation},
\eqref{eq:binary-flow-interior-exceptions}, and
\eqref{eq:binary-flow-endpoint-exceptions}, satisfies one of the certificates
\eqref{eq:binary-flow-row-interval}, \eqref{eq:binary-flow-positive-group}, or
\eqref{eq:binary-flow-energy-trap}--\eqref{eq:binary-flow-endpoint-interval}
at some finite time. The interval in \eqref{eq:ja-two-sided-enclosure}
therefore reaches any prescribed guaranteed width.

\section{Reversible computation in a three-row game}\label{app:ja-three-actuator}

For Theorem~\ref{thm:boundary}(2), we construct a payoff table and a positive-measure input box on which the flow tracks a reversible computation. For Theorem~\ref{thm:boundary}(3), we add a preparation stage that sends most initial points to the encoded input.

\subsection{The payoff table and the six-interval return}\label{app:ja-three-clock}

For the actual flow from an interior point, let the row scores \(X\) and the coordinates \(Z\in\mathbb R^3\) evolve by \(\dot X=Aq\) and \(\dot Z=p\). Taking \(X_i(0)=\log p_i(0)\) gives \(p_i=e^{X_i}/\sum_\ell e^{X_\ell}\). In the piecewise-linear model, choose a row \(i\) maximizing \(X_i\) and a column \(j\) maximizing \(B_{\cdot j}^{\mathsf T}Z\), and set \(\dot Z=\mathbf e_i\) and \(\dot X=A_{\cdot j}\), where \(\mathbf e_i\) is the \(i\)-th coordinate vector.

We use the homogeneous partition defined by the zero sets of rational linear forms \(g_\ell\) to choose the columns. Let \(\sigma_{C,\ell}\) be the sign of \(g_\ell\) in the open cell \(C\). Then
\begin{equation}\label{eq:ja-three-roof}
 \sum_\ell |g_\ell(Z)|=\max_C\sum_\ell \sigma_{C,\ell}g_\ell(Z).
\end{equation}
Inside \(C\), the score of \(C\) exceeds that of \(C'\) by
\(2\sum_{\ell:\,\sigma_{C,\ell}\ne\sigma_{C',\ell}}|g_\ell(Z)|\).
For each cell, the gradient of the linear piece in \eqref{eq:ja-three-roof} gives the column of \(B\), and the row-score velocity on that cell gives the corresponding column of \(A\). Add three rational homogeneous planes with linearly independent normals, each cutting an original cell in the region \(Z_0,Z_1,Z_2>0\). Assign the original row velocities on both sides of each subdivision. The difference between the columns of adjacent cells across an added plane is twice its normal, so the column differences of cells meeting the positive region span \(\mathbb R^3\).
For the actual flow, fix a reference column \(j_0\) and, for any \(Z(0)\), set
\begin{equation}\label{eq:ja-three-offset}
 \beta_j=\log(q_j(0)/q_{j_0}(0))-(B_{\cdot j}-B_{\cdot j_0})^{\mathsf T}Z(0).
\end{equation}
The column frequencies are the normalized exponentials of the scores \(B_{\cdot j}^{\mathsf T} Z+\beta_j\) obtained by integrating \(\dot Z=p\). For the fixed example, choose three retained columns for which \(B_{\cdot j}-B_{\cdot j_0}\) are linearly independent, and take \(Z(0)\) so that \(\beta_j=0\) for those three columns. The preparation path uses \(Z(0)=0\) (Appendix~\ref{app:ja-three-preparation}).

Read row indices modulo \(3\). Start on the section where rows \(i-1,i\) have equal maximum scores and row \(i+1\) trails by \(u>0\). Increase only the score of row \(i\) at unit speed until \(Z_i=a Z_{i+1}+b Z_{i+2}\), then increase only the score of row \(i+1\) at unit speed. If the switch takes place after time \(\tau=a Z_{i+1}+b Z_{i+2}-Z_i>0\), the next tie for the maximum score occurs after a further time \(u+\tau\). At that point the previous row \(i-1\) trails by \(\tau\). Thus the transformation in the cyclic ordering \((Z_i,Z_{i+1},Z_{i+2},u)\) is
\begin{equation}\label{eq:ja-three-interval-map}
 C(a,b)=
 \begin{pmatrix}
 0&1&0&0\\
 0&0&1&0\\
 -1&2a&2b&1\\
 -1&a&b&0
 \end{pmatrix}.
\end{equation}
Each interval runs between two successive sections of equal maximum scores. Number the intervals \(k=0,\ldots,5\), with row \(i=k\bmod 3\) leading in interval \(k\). Multiply the even-interval map \(C(421/36,-34/3)\) on the left by the odd-interval map \(C(1/2,7/24)\). The two-step product \(D\) satisfies
\begin{equation}\label{eq:ja-three-base-return}
 \begin{gathered}
 \det(zI-D)=(z-2)(z-1/8)(z^2+2z+4),\qquad
 Dv_*=2v_* ,\qquad v_*=(61,132,122,3)^{\mathsf T}.
 \end{gathered}
\end{equation}
Hence \(M=D^3\) has eigenvalues \(8\) and \(1/512\) with eigenspaces of dimensions three and one, respectively. At the reference point, the six values of \(\tau\) are \(100,6,200,12,400,24\) in order, and every traversal time is positive. The label \(k+1\) in Figure~\ref{fig:proof-ideas}(b) marks the start of interval \(k\).

In the projection to \((Z_0,Z_1)/\sum_i Z_i\), the interval pairs \((0,2),(0,4),(2,4)\) have segments that cross transversely before their switching planes and prescribe different row velocities. Enclose each crossing in the projected plane in the corresponding rational rectangle in \eqref{eq:ja-three-geometry}, and set the row velocities to zero in the cone over that rectangle.

Solving the entry and exit equations for \(Z_i\) and subtracting the entry value from the exit value gives a rational linear form in the held coordinates \(Z_{i+1},Z_{i+2}\). This difference is the traversal time under \(\dot Z=\mathbf e_i\). To restore the lost increments in row scores, double the row velocities on a portion of a compensating band away from the pulses, with the same traversal time as the crossing rectangle. The entry and exit sides are given in \eqref{eq:ja-three-geometry}. We \hyperref[par:ja-three-band-filter]{screen the candidate bands} in \eqref{eq:ja-three-band-check} using the crossing passages and check the lead of the top row in \eqref{eq:ja-three-leader-check}.

\subsection{Realizing the command maps in a single payoff table}\label{app:ja-three-machine}

Let \(j=i\bmod3\) be the leading row in interval \(i\). At entry write \((z_i,z_{i+1},z_{i+2})\) for the cyclic coordinates \((Z_j,Z_{j+1},Z_{j+2})\), and \(u_i=X_j-X_{j+1}\) for the next row's lag. Use small rational linear forms in \(Z_{j+1},Z_{j+2}\) as score increments for rows \(j-1,j+1\). Implement each increment as a pulse whose band width times its velocity equals the increment. The pulse on row \(j+1\) changes the next crossing time, and the pulse on row \(j-1\) changes that row's lag at the crossing. This adjusts the bottom two rows of \eqref{eq:ja-three-interval-map} to \((-1,a_i,b_i,1)\) and \((-1,c_i,d_i,0)\).

Using the lag from the previous interval, write \(u_i=-z_{i-1}+c_{i-1}z_i+d_{i-1}z_{i+1}\). To use the same coordinate transformation at the entry section of interval \(0\) and at the return section, set \((c_{-1},d_{-1})=(c_5,d_5)=(1/2,7/24)\). Eliminating \(u_i\) gives the interval map
\begin{equation}\label{eq:ja-three-companion}
 z_{i+3}=-z_{i-1}+(c_{i-1}-1)z_i+
           (d_{i-1}+a_i)z_{i+1}+b_i z_{i+2}.
\end{equation}
Take \((w_0,\ldots,w_3)=(z_{-1},z_0,z_1,z_2)\) as the initial frame and let \(w_4,\ldots,w_9\) be the forms generated by the recurrence. The reference \(w_4\) is the third row of \eqref{eq:ja-three-interval-map} for the even interval, namely \(-Z_0+(421/18)Z_1-(68/3)Z_2+u_0\). Since the leading coefficient in \eqref{eq:ja-three-companion} is \(-1\), any four consecutive forms have determinant \(1\) in the initial frame. Given \(w_4\) and the final frame \(w_6,\ldots,w_9\), the remaining form \(w_5\) is determined by the linear system in four unknowns
\begin{equation}\label{eq:ja-three-frame-linear}
 \det(w_j,w_{j+1},w_{j+2},w_{j+3})=1,\qquad j=2,3,4,5.
\end{equation}
The determinant of the coefficient matrix is \(1054/9\) at the reference map and remains nonzero nearby. For \(j=0,1\), the determinant is \(1\) by the initial frame and the first recurrence step, and for \(j=6\) it is \(1\) by the prescribed final map. Thus any rational map with determinant \(1\) sufficiently close to \(M\) can be realized with rational coefficients. This reconstruction also works after a small perturbation of \(w_4\).

Using the input encoding function \(g\) from Korec~\cite[Main Theorem (a1) and Fig.~1]{Korec1996}, the fixed universal machine \(U_{32}\) simulates machine \(a\) on input \(d\) when the original registers \(1,2\) contain \(g(a),d\), respectively, and the others contain zero. In Fig.~1, every decrement state is entered from a branch that has tested the same register to be positive. Thus restricting decrements to positive register values preserves the computation and whether it reaches the designated halting state. Record the zero and positive tests and the increments and decrements as separate commands.

Introduce an initial state with no incoming edges. Following Morita~\cite[Lemma~3.1 and Theorem~3.1]{Morita}, use merges with no operation to reduce the number of incoming edges to at most two, and use a history record to distinguish two branches that may arrive with the same counter values. Starting the added counters at zero preserves reachability of the designated halting state.
Morita's prime-power encoding~\cite[Theorem~4.1]{Morita} sends the original counter tuple \((n_i)_i\) to \((\prod_i p_i^{n_i},0)\), where the primes \(p_i\) are assigned in counter order. Thus the computation from the entry values \((3^{g(a)}5^d,0)\) reaches the designated halting state if and only if machine \(a\) halts on input \(d\). After the conversion, every two-way branch and every two-way merge uses zero and positive tests of the same counter. The edge count is given in \eqref{eq:ja-three-edge-count}.

In the rational eigenbasis of \(M\), write \(R,U_1,U_2,W\) for the depth, the two data coordinates, and the contracting coordinate. The basis vector for the depth is \(v_*\) from \eqref{eq:ja-three-base-return}, followed by the vectors in \eqref{eq:ja-three-data-basis} in order. Put \(\mathbf U=(U_1,U_2)^{\mathsf T}\) and encode state \(s\) by
\begin{equation}\label{eq:ja-three-encoding}
 \frac{\mathbf U}{R}=\mathbf c_s+
   \rho(\theta_1 b^{-c_1},\theta_2 b^{-c_2})^{\mathsf T},
 \qquad
 \left|\frac WR\right|<\eta_0\rho.
\end{equation}
Here \(\mathbf c_s\) is the state center, \(c_1,c_2\) are the counter values, \(\rho,\eta_0>0\) are small rational numbers, and \(\theta_1,\theta_2\) range over short fixed intervals near \(1\). Put \(b=\lambda^{K}\), where the rational number \(1<\lambda<2\) is close to \(1\) and the integer \(K\) is large enough to separate the encodings of zero and positive counter values. Split each increment and decrement into \(K\) commands using intermediate states. Each of these commands multiplies one displacement by \(\lambda^{\pm1}\), so the intermediate encodings are bounded as well.

Let \(T\) be the diagonal matrix of the two encoding multipliers for the command \(s\to s'\). Prescribe the four-dimensional map
\begin{equation}\label{eq:ja-three-instruction-map}
 R'=8R,\qquad
 \mathbf U'=8T(\mathbf U-\mathbf c_s R)+8\mathbf c_{s'}R,\qquad
 W'=\frac{W}{512\det T}.
\end{equation}
Its determinant is \(1\), and it lies in the realizable neighborhood when \(\lambda-1\) and the distances between centers are small enough. A split command changes only one counter at a time, so \(\det T\ge\lambda^{-1}>1/2\), and the multiplier on \(W/R\) is \(1/(4096\det T)<1/2000\).

In an interval led by row \(j\), \(Z_{j+1}/Z_{j+2}\) is constant, so we choose the columns using bands in this ratio. The held ratios in intervals \(0,\ldots,5\) are, in order,
\begin{equation}\label{eq:ja-three-held-ratios}
 \frac{w_2}{w_3},\quad \frac{w_3}{w_4},\quad \frac{w_4}{w_5},\quad
 \frac{w_5}{w_6},\quad \frac{w_6}{w_7},\quad \frac{w_7}{w_8}.
\end{equation}
The ratio for interval \(0\) is determined by the departure frame, and those for intervals \(4,5\) are determined by the arrival frame \((w_6,w_7,w_8,w_9)\). At \(v_*\), the differentials of the ratios for intervals \(0,4,5\) are nonzero on each of the two data basis vectors and on their sum and difference, by \eqref{eq:ja-three-corner-derivatives}. Thus for small \(\rho\), the vertex images for the four zero/positive combinations in \eqref{eq:ja-three-encoding} are at least \(c\rho\) apart. The linear terms are distinct and the remainder is \(O(\rho^2)\). Taking \(b\) large and narrowing the intervals for \(\theta_i\) and the bound \(\eta_0\) separates the bands around the vertices as well. Choose rational state centers so that the values at the centers are distinct for each held ratio, then choose the encoding widths smaller than the separation between centers. This distinguishes branches at departure and merges at arrival.

For intervals \(1,2,3\), keep the arrival frame fixed, perturb \(w_4\mapsto w_4+\alpha w_2\), and solve \eqref{eq:ja-three-frame-linear} for \(w_5\). At \(v_*\), the derivatives at \(\alpha=0\) of \(w_3/w_4,w_4/w_5,w_5/w_6\) are all nonzero, by \eqref{eq:ja-three-middle-derivatives}. They remain nonzero in a small neighborhood, so for each command we can choose a rational parameter avoiding the finitely many ratios already used. We then decrease \(\rho\) to separate the bands of each intermediate ratio across commands while preserving the \(c\rho\) separation at departure and arrival.

Combine the paths for all commands into a single partition. All commands share the rectangles at the three crossings and use the entry and exit sides in \eqref{eq:ja-three-geometry} for each interval. Restore the increments lost during each crossing in the compensating bands of that interval. Near each row-switching point, all commands use the same row velocities, and the command-specific pulses lie away from these neighborhoods. Different commands in the same interval lie in disjoint bands of the held ratio. The remaining nonadjacent intervals are separated by the distances between their reference paths. Thus wherever the regions enclosing the paths overlap, their prescribed velocities agree. The separation and score leads can be checked at the vertices of rational boxes at unit depth by comparing linear forms or linear-fractional expressions with positive denominators. Use \eqref{eq:ja-three-roof} to construct the columns from the resulting partition.

\subsection{Tracking and halting in the actual flow}\label{app:ja-three-tracking}

To compare the actual flow with the piecewise-linear paths, assume that the column score offsets satisfy
\begin{equation}\label{eq:ja-three-offset-tracking}
 \max_j|\beta_j|\le G
\end{equation}
for a uniform constant \(G\). If the homogeneous column score \(B_{\cdot j}^{\mathsf T}Z\) at the current \(Z\) trails the maximum by at least \(d\), the gap including the offsets is at least \(d-2G\), so \(q_j\le e^{2G-d}\). For rows, \(\max_\ell X_\ell-X_i\ge d\) implies \(p_i\le e^{-d}\). We use two kinds of transverse crossings.
\begin{enumerate}
\item\label{case:ja-three-column-switch}
At a column switch, the leading row \(i\) exceeds both other rows by a gap proportional to the depth, and the ideal crossing velocity at \(g_\ell=0\) is \(g_\ell(\mathbf e_i)\ne0\). Fix one side of the plane. The cells near the path on that side prescribe the same row velocities. By \eqref{eq:ja-three-roof}, the columns corresponding to cells with sign opposite to \(g_\ell(Z)\) trail by at least \(2|g_\ell(Z)|\). Cells with the same sign that prescribe different row velocities are separated from the path, so their columns trail by a gap proportional to the depth. The columns that prescribe the velocity on the chosen side contribute zero error to \(Aq\). Integrating the exponential tails on both sides of the crossing thus gives an \(O(1)\) integrated error in \(\dot X\).
\item\label{case:ja-three-row-switch}
At a row switch, the third row and the columns giving velocities different from those prescribed near the switch trail by gaps proportional to the depth. With the same row-score velocities on both sides, the score difference of the two leading rows crosses zero at a speed bounded away from zero. The same integration gives \(O(1)\) integrated error in \(\dot Z\).
\end{enumerate}

Away from the switches, the trailing rows and the columns with velocities different from those prescribed trail by gaps proportional to the depth. The integrated error is \(O(R e^{-\gamma_0 R})\). The margin \(\gamma_0>0\) and the error constants can be computed uniformly over the finite set of commands. If a depth-proportional gap were first to fall below half its ideal value, the comparison up to that time would still give \(O(1)\) integrated error and \(O(1)\) shifts in switch times. At sufficient depth this rules out such a time. Relative to the piecewise-linear path starting at the same entry point, the discrepancies in \((R,\mathbf U,W)\) and in arrival time at the next section are \(O(1)\).

Let \(x_k>0\) and \(\widehat x_k\) be the ideal and actual values of the normalized displacement \(U_i/R-c_{s,i}\) in round \(k\). The one-round \(O(1)\) error in \eqref{eq:ja-three-instruction-map} becomes \(O(1/R_k)\) after division by the depth. Thus the relative error satisfies
\begin{equation}\label{eq:ja-three-round-error}
 \left|\frac{\widehat x_{k+1}}{x_{k+1}}-1\right|
 \le
 \left|\frac{\widehat x_k}{x_k}-1\right|
 +\frac{C_{\mathrm{err}}}{R_k x_{k+1}} .
\end{equation}
Here \(R_{k+1}=8R_k+O(1)\), so for sufficiently large \(R_0\) we have \(R_k\ge4^kR_0\). Since \(x_{k+1}\ge x_0\lambda^{-k-1}\) and \(\lambda<2\), the sum of the increments is at most
\[
 \frac{C_{\mathrm{err}}\lambda}{R_0x_0}\sum_{k\ge0}(\lambda/4)^k.
\]
Choose the initial depth effectively so that the sum is within the decision margin for both encodings. By \eqref{eq:ja-three-instruction-map}, \(W/R\) contracts by a factor less than \(1/2000\) and the additive error in one round is \(O(1/R_k)\), so \(W/R\) stays within the allowed width in \eqref{eq:ja-three-encoding}. The tracking holds in every round with open tolerances for both initial encodings and the score offsets.

If the held ratio \(Z_1/Z_2\) of interval \(0\) lies in the halting-state band, apply a positive pulse \(J\) to row \(0\) in a band away from switches and crossings. Take the width along \(Z_0\) to be \(\lambda_*Z_1\), where \(\lambda_*>0\) is a fixed rational number. At entry to the band, row \(0\) has a strict lead, which the pulse increases. The time spent in the band is at least \(cR\), so both \(X_0-X_1\) and \(X_0-X_2\) are at least \(cJR-C_1R\) at exit.

The column payoffs of the target column \(*\) are
\begin{equation}\label{eq:ja-three-target-column}
 B_{\cdot *}=K_*(1,-C_*,-C_*)^{\mathsf T}.
\end{equation}
Choose \(C_*\) above the upper bound on \(Z_0/(Z_1+Z_2)\) in the compact projected region of the computation paths and \(K_*\) above the largest payoff of an existing column against row \(0\). Since the maximum in \eqref{eq:ja-three-roof} is nonnegative, the target column trails by a gap proportional to the depth during computation and strictly leads in direction \(\mathbf e_0\). Take row payoffs \(A_{0*}>A_{1*},A_{2*}\). Fix the pulse band and \(B\) before choosing \(J\).

From the band exit, while \(p_0\ge1-e^{-R}\), the velocity \(\dot Z\) is exponentially close to \(\mathbf e_0\). Hence within time at most \(C_2R\), the target column's score is at least \(R\) above that of every other column. Meanwhile, the rate of decrease of \(X_0-X_i\) for \(i=1,2\) is bounded above by \(L\) independently of \(J\), since the pulse increases these differences. Choose \(J\) so that
\begin{equation}\label{eq:ja-three-stop-gate}
 cJ>C_1+LC_2+3.
\end{equation}
Then \(X_0-X_i>3R\) holds for the required time, which is at most \(C_2R\), and for sufficiently large \(R\) there can be no first violation of \(p_0\ge1-e^{-R}\) within that time. When the target column leads by at least \(R\), we have \(q_*\ge(1+(m_0-1)e^{-R})^{-1}\). Together with the bound on \(p_0\), this meets the conditions in \eqref{eq:ja-capture-neighborhood}. If the computation does not halt, the flow returns infinitely often to the section where the two largest row scores are equal, which prevents convergence to the designated pure equilibrium.

For the encoding of input \(w\), choose open ranges on the section for the depth, the two displacements, the contracting coordinate, and the independent column score offsets. Flow backward for a short time from an interior point of these ranges to obtain an initial point that crosses \(X_0-X_2=0\) upward at a positive time.

Search for a closed rational box \(C_w\) and rational times \(0<t_-<t_+\). Put \(D_{02}=X_0-X_2\). Use interval bounds to certify \(D_{02}(t_-)<0<D_{02}(t_+)\) for every point in the box, and \(\dot D_{02}(t)>0\) and the entry inequalities for the depth, the two displacements, the contracting coordinate, and the column score offsets throughout \(t\in[t_-,t_+]\) (Appendix~\ref{app:ja-reduction}). The inequalities hold strictly in a neighborhood of the point obtained by backward flow, so the search terminates and each point of the box enters the input range at a unique crossing in \([t_-,t_+]\).
If the computation halts then \(C_w\subseteq P_e\), and if it runs indefinitely then \(C_w\cap P_e=\varnothing\). Lemma~\ref{lem:ja-localization} therefore applies.

\subsection{An upper bound on the number of columns}\label{app:ja-column-bound}

To bound the number of columns, we bound the number of partition planes in terms of the number of commands, then count the cells of the partition.

Take the multiplier of each split command to be \(\lambda=1+1/q\), where \(q=500{,}000{,}000\).
With \(K=\lceil 11(q+1)/10\rceil\),
\(
 b=\lambda^K\ge e^{11/10}>3
\),
so \(c_i=0\) and \(c_i>0\) are separated even when the \(\theta_i\) in \eqref{eq:ja-three-encoding} range over intervals of positive width. We check that the switching planes and bands can be shared at this value of \(\lambda\).

The two data basis vectors and the contracting direction are, respectively,
\begin{equation}\label{eq:ja-three-data-basis}
 (-157/394,3,-2,0),\quad (-634/591,4,-4,0),\qquad
 (-112/129,-8/43,-14/129,1).
\end{equation}
The derivatives of the held ratios in \eqref{eq:ja-three-held-ratios} along the two data directions at the reference point \((61,132,122,3)\) are as follows for intervals \(0,4,5\), which govern departure and arrival.
\begin{equation}\label{eq:ja-three-corner-derivatives}
 \begin{array}{c|rr}
  \text{Interval} & \text{First coefficient} & \text{Second coefficient}\\ \hline
  0 & 315/7442 & 254/3721\\
  4 & 106413/5864296 & 129133/4398222\\
  5 & -5157/381392 & -18991/858132
 \end{array}
\end{equation}
The two coefficients in each pair have the same sign, and their absolute values \(a,b\) satisfy \(3a/2<b<2a\).
After choosing the sign so that both coefficients are positive, we allow each data coordinate to range over \([0,1/3]\) or \(\{1\}\). In increasing order, the four linear images are \([0,(a+b)/3]\), \([a,a+b/3]\), \([b,b+a/3]\), and \(\{a+b\}\), and they are disjoint.

There are five choices of the multiplier \(T\) in \eqref{eq:ja-three-instruction-map}. For each choice we use the map before the state centers are shifted.
\begin{equation}\label{eq:ja-three-representatives}
 \operatorname{diag}(8,8s_1,8s_2,1/(512s_1s_2)),\qquad
 (s_1,s_2)=(1,1),\ (\lambda^{\pm1},1),\ (1,\lambda^{\pm1})
\end{equation}
The diagonal entries are ordered by the reference ray, the two data directions, and the contracting direction. We check that the partition planes can be shared, with strict margins that persist when the state centers are shifted and a perturbation \(\alpha\) is added to each command.

Take \((Z_0/2+7Z_1/24-u,Z_0,Z_1,Z_2)\) as the input frame.
For each map, keep \(w_0,\ldots,w_4\) at their reference values and solve \eqref{eq:ja-three-frame-linear} for \(w_5\) using the final frame. Then add \(\alpha w_2\) to \(w_4\) and differentiate \eqref{eq:ja-three-frame-linear} with the final frame fixed. At \(v_*=(61,132,122,3)\), the derivatives with respect to \(\alpha\) at \(\alpha=0\) of the held ratios for intervals \(1,2,3\) lie in the following intervals, respectively, for each of the five maps.
\begin{equation}\label{eq:ja-three-middle-derivatives}
 (-1/4,-1/5),\qquad (65,66),\qquad (-28,-27)
\end{equation}
For all five maps, in interval \(k\) with row \(i=k\bmod3\), set
\[
 g(Z_{-i})=aZ_{i+1}+bZ_{i+2},\qquad
 (a,b)=
 \begin{cases}
 (421/36,-34/3),& k\text{ even},\\
 (1/2,7/24),& k\text{ odd}
 \end{cases}
\]
with row indices read modulo \(3\). The time to the switching plane \(Z_i=g(Z_{-i})\), the same plane as in \eqref{eq:ja-three-interval-map}, is \(g(Z_{-i})-Z_i\).
Write the bottom two rows of the interval map as
\[
 Z_i'=-Z_i+u+2g(Z_{-i})-E(Z_{-i}),\qquad
 u'=-Z_i+g(Z_{-i})-H(Z_{-i}).
\]
For each held coordinate, use a single band to implement its coefficient in \(E\) on one row and its coefficient in \(H\) on the other. This requires two pulse bands per interval.

Start each path at \(v_*\) from \eqref{eq:ja-three-base-return}.
The initial point, the point on the switching plane, and the endpoint have advancing coordinate equal to its initial value, \(g(Z_{-i})\), and \(Z_i'\), respectively. Project these points to \((Z_0,Z_1)/\sum_i Z_i\).
Enclose each row-switching point \((x,y)\) on the reference path in
\((x-h,x+2h)\times(y-h,y+2h)\), with \(h=10^{-6}\).
For a crossing at \((x,y)\), use
\((x-h,x+2h)\times(y-\kappa h,y+2\kappa h)\).
The interval pairs in the following table refer to the segments before the row-velocity switching planes.
\begin{equation}\label{eq:ja-three-geometry}
\begin{array}{c|c|c|cc}
 \text{Interval pair}&\text{Crossing}&\kappa&
  \text{First entry and exit}&\text{Second entry and exit}\\ \hline
(0,2)&(4356,4026)/12103&3/2&\text{left, right}&\text{right, left}\\
(0,4)&(3721,4356)/12103&1&\text{left, bottom}&\text{bottom, top}\\
(2,4)&(4026,3721)/12103&3/2&\text{right, left}&\text{bottom, left}
\end{array}
\end{equation}
For interval \(k\), let \(j=k\bmod3\) and take \(Z_j/Z_{j+1}\) as the advancing ratio, with row indices read modulo \(3\).
Take common lower and upper endpoints by subtracting \(10^{-7}\) from the smallest initial ratio across the five paths and adding \(10^{-7}\) to the largest final ratio.

Let \(Z\) be the initial point of the reference path in the interval and let \(\tau_0\) be the time to its switching plane. The candidate bands have advancing-ratio intervals
\begin{equation}\label{eq:ja-three-band-check}
 [s_r,s_r+1/1000],\qquad
 s_r=\frac{Z_j+r\tau_0/64}{Z_{j+1}},\qquad r=4,8,\ldots,56.
\end{equation}
\phantomsection\label{par:ja-three-band-filter}Restrict each candidate band to each of the five paths in the interval. Use, in increasing order, the bands whose five projected segments are disjoint from every row-switching and crossing rectangle. Reserve the first band in interval \(0\) for stopping. Each interval has room for two pulses and one compensating band per crossing passage. Since \(Z_{j+1}\) is constant in a band, the time available to traverse an advancing-ratio interval of width \(1/1000\) is \(Z_{j+1}/1000\).

Intersect the projected segment \(p+\rho(q-p)\), \(0\le\rho\le1\), with the four sides of the rectangle.
For an intersection point with projected coordinates \((\xi_0,\xi_1)\), put \(\xi_2=1-\xi_0-\xi_1\).
Since \(\dot Z=\mathbf e_j\) for the advancing row \(j=k\bmod3\) of interval \(k\), the elapsed time \(t\) from the unprojected initial point \(Z\) is
\((\xi_j\sum_i Z_i-Z_j)/(1-\xi_j)\), obtained by solving \(\xi_j=(Z_j+t)/(\sum_i Z_i+t)\).
Apply this calculation to the row-switching rectangles and the crossing rectangles in \eqref{eq:ja-three-geometry}. Each crossing passage of the five paths avoids the corners, enters and exits through the sides in the table, and takes less than \(1/100\) units of time. Since \(Z_{j+1}\ge61\), use only a portion of the total band traversal time \(Z_{j+1}/1000\) equal to the crossing passage time for compensation.
In each interval, let \(u\) be the initial lag of the next row, \(\tau\) the time to the switching plane, and \(t_+\) the time at the endpoint.
Let \(P_{\rm aux}\) be the sum of the products of the absolute values of the coefficients in \(E,H\) with their corresponding held coordinates. For all five paths,
\begin{equation}\label{eq:ja-three-leader-check}
 u>1,\qquad \tau>1,\qquad t_+-\tau>1,\qquad
 P_{\rm aux}<1/25.
\end{equation}
The bands are separated from the initial point and the switching plane by more than \(1/10\) units of time, and each crossing passage is separated from them by more than \(1\) unit of time. Hence \(u>1\) and \(1/10>P_{\rm aux}\) ensure that row \(j\) retains the lead while the row velocities are modified before the switching plane.
The segments extended to the common endpoints of the advancing ratios intersect only inside the crossing rectangles in \eqref{eq:ja-three-geometry} and the row-switching rectangles of adjacent intervals.

All these comparisons have strict margins. Thus, in a neighborhood of each map in \eqref{eq:ja-three-representatives}, we can shift the state centers and choose rational perturbations of the intermediate ratios and then narrow the encodings, keeping the row-velocity switching planes, rectangles, and boundaries of the candidate bands in the advancing direction common to all commands.

An edge of the control table is identified by \((\text{source},\text{target},\text{operation},\text{counter index})\).
In Korec's diagram~\cite[Fig.~1]{Korec1996}, count each zero or positive test and each increment or decrement as a separate edge. After adding the no-operation edge \(q_0\to q_1\), the \(46\) edges consist of \(8\) increments, \(11\) decrements, \(13\) zero tests, \(13\) positive tests, and one no-operation edge. Following Morita~\cite[Lemma~3.1 and Theorem~3.1]{Morita}, add a no-operation edge from a new initial state with no incoming edges to \(q_0\). The only states with indegree larger than two are
\begin{equation}\label{eq:ja-three-merge-input}
\begin{array}{c|l}
 q_1&q_3,q_{13},q_{15},q_0,q_{26},q_{29}\\
 q_{32}&q_{24},q_{25},q_{28},q_{31},
\end{array}
\end{equation}
where each row lists the sources of the incoming edges. In a row with \(k\) edges, keep the target of the last edge, direct the first two edges to an auxiliary state \(m_1\), and direct the \(j\)-th edge for \(3\le j\le k-1\) to \(m_{j-1}\). Join \(m_1,\ldots,m_{k-2}\) to the original target by a chain of no-operation edges. This gives \(47+4+2=53\) edges.

The targets of pairs of edges with overlapping arrival conditions are the eight states used in \eqref{eq:ja-three-merge-input} (the two original targets and six auxiliary states) and the five states in the following table.
\begin{equation}\label{eq:ja-three-history-input}
\begin{array}{c|ccccc}
 \text{Target} &q_6&q_7&q_4&q_{15}&q_{16}\\
 \text{Source pair} &(q_1,q_5)&(q_4,q_{12})&(q_6,q_7)&(q_{14},q_{32})&(q_{14},q_{22})
\end{array}
\end{equation}
Arrival conditions are mutually exclusive when one edge requires a zero value and the other requires a positive value for the same counter. Assign history bits \(0,1\) to each pair in the order shown in the table. At a merge, put the original edge first, using the order in \eqref{eq:ja-three-merge-input} at \(m_1\). By Morita's equations (2.1)--(2.21), replace the two edges in each pair with \(21\) edges and add \(16\) states. This gives \(53+13(21-2)=300\) edges and \(41+13\cdot16=249\) states.

In the prime-power conversion of Morita~\cite[Theorem~4.1]{Morita}, use equations (7.1), (8.1)--(8.11), and (9.1)--(9.11) for the no-operation, increment, and decrement edges, respectively. For the tests, place a single division block from item 4 of the construction at each source. A zero remainder corresponds to the positive test and a nonzero remainder to the zero test. Connect the relevant exit to its target only if the corresponding test edge exists. Share the restoration block from equations (11.0.1)--(11.\(p\).2) when the target and the counter being tested are the same. Assign the primes in the table to the original registers \(0,\ldots,7\), the history counter, and the work counter in that order. Let \(I,D\) count increment and decrement edges and let \(Z,P,B\) count states with only a zero test, only a positive test, or both tests leaving the state, respectively. For each prime, \(H\) counts the distinct targets of the tests. For each of the primes 23 and 29, there are 78 test edges entering 52 states. Of the \(300\) edges, eight are no-operation edges. The other edges give the following counts.
\begin{equation}\label{eq:ja-three-prime-input}
\begin{array}{c|rrrrrr}
 p&I&D&Z&P&B&H\\ \hline
 2 &1&1&0&0&1&2\\
 3 &1&1&0&0&1&2\\
 5 &1&1&0&0&1&2\\
 7 &1&1&0&0&1&2\\
11 &1&1&0&0&2&4\\
13 &1&4&0&0&4&8\\
17 &1&1&0&0&2&4\\
19 &1&1&0&0&1&2\\
23 &26&26&0&26&26&52\\
29 &26&13&26&26&13&52
\end{array}
\end{equation}
Each increment or decrement block adds \(p+7\) states and each division or restoration block adds \(2(p+1)\) states. Including the original \(249\) states gives \(16{,}493\) states.
Put \(T=Z+P+B\). For each prime, the counts of increment, decrement, zero-test, and positive-test edges, in that order, are
\begin{equation}\label{eq:ja-three-prime-tally}
\begin{pmatrix}
 (p+1)I+2D+T+pH\\
 2I+(p+1)D+pT+H\\
 3(I+D)+T+(p-1)Z+P+pB+H\\
 4(I+D)+(p+1)(T+H)
\end{pmatrix}.
\end{equation}
Each division block tests the second counter for zero at entry and performs one positive test for each remainder and one at the end of the loop. For a given prime, \((p-1)Z+P+pB\) zero-test edges leave the division blocks. Each restoration block has one branch on whether the second counter is zero or positive and one positive test after each increment. Summing over \eqref{eq:ja-three-prime-input} gives edge counts \(4{,}711,4{,}616,2{,}489,6{,}917\), respectively. Including the eight no-operation edges gives \(9{,}414\) edges other than increments and decrements.
Thus after splitting the increments and decrements the number of commands is
\begin{equation}\label{eq:ja-three-edge-count}
 E=9{,}414+(4{,}711+4{,}616)K.
\end{equation}
Each state has at most two incoming and at most two outgoing edges. When there are two in either direction, they are the zero and positive tests of the same counter. Each increment or decrement block contains two states of outdegree two, each restoration block contains one, and each exit of a division block gives one. The number of these states is
\[
 \sum_p\bigl(2(I+D)+H+(p-1)Z+P+pB\bigr)=2{,}249.
\]
The initial state is the only state of indegree zero and the halting state is the only state of outdegree zero, so also \(2{,}249\) states have indegree two. There are therefore \(4{,}498\) edges of the indicated kind in each direction, and splitting increments and decrements preserves these counts.

A band of the held ratio in a given interval ordinarily requires two planes per command. In interval \(0\), use two bands for each edge leaving a state of outdegree two. In intervals \(4,5\), use two bands for each edge entering a state of indegree two. The bands correspond to zero and positive values of the untested counter, and they add two planes per edge. The leading rows of intervals \(0,4,5\) are distinct, and each row leads in two intervals. Thus the number of held-ratio planes through the coordinate axis of row \(i\) is at most
\begin{equation}\label{eq:ja-three-axis-planes}
 n_i=4E+2\cdot4{,}498.
\end{equation}

The row-velocity switching planes and the band boundaries in the advancing direction are common to all commands. The entry and exit sides of the crossing rectangles are given in \eqref{eq:ja-three-geometry}. Fix the pulse width for each held coordinate and choose the two row payoffs to be added according to the command. The endpoints of the six intervals give 12 planes, and the endpoints of the six compensating bands give another 12. The stopping pulse has two boundary planes for the held ratio and two for the advancing ratio. We allow six planes for stopping as a conservative bound. Counting in order the interval endpoints, row-velocity switches, pulses, crossing rectangles, compensating bands, stopping bands, and subdivisions for three-dimensional column differences, the number of shared planes outside the counts \(n_i\) is at most
\begin{equation}\label{eq:ja-three-other-planes}
 12+6+24+12+12+6+3=75.
\end{equation}

Retain the gradients of the convex function for the cells that meet \(Z_0,Z_1,Z_2>0\). This preserves the prescribed maximum scores and row velocities in that region. In the interior of the projected open triangle, the lines of planes through the same coordinate axis are disjoint. Each new line adds one cell plus one for each of its interior intersections with the existing lines. Hence, including the target column,
\begin{equation}\label{eq:ja-three-column-count}
 m_0\le 2+\sum_{i=0}^2 n_i+75+
        \sum_{0\le i<j\le2}n_i n_j+75\sum_{i=0}^2n_i+\binom{75}{2}
        <1.3\times10^{27}.
\end{equation}

\subsection{Reduction at a prescribed width with three row strategies}\label{app:ja-three-preparation}

For the Type B reduction with three row strategies, it suffices to send most of the initial distribution into the region of the return section that encodes a single input. We build a two-stage path for each input into the computation and add one column \(H\) to the payoff table to bring the initial points to the start of that path.

\paragraph*{Path to the section encoding the input}
Introduce an entry state with no incoming commands, and choose its center so that \(Z_0/Z_1\) there is smaller than at every other state center. This ratio is nonconstant on the data plane, so we can choose rational centers while preserving the separation conditions for the other ratios in \eqref{eq:ja-three-held-ratios}. Narrow the encodings at every state so that the upper endpoint of the ratio at the entry state is below its lower endpoint at every other state. Substitute the two input counter values into \eqref{eq:ja-three-encoding}, choose each \(\theta_i\) to be a rational interior point of its allowed interval, and set \(W=0\). This gives a rational point on the entry section, normalized to \(Z_1=1\).
\begin{equation}\label{eq:ja-three-loader-input}
 (Z_0,Z_1,Z_2)=(s,1,g),\qquad X_0=X_2,\qquad X_0-X_1=w
\end{equation}
The parameters \(s,g,w\) range over a sufficiently small fixed neighborhood of \((61,122,3)/132\).

Start at \(Z=(0,1,0)\) with \(X_0=X_1\) and \(X_0-X_2=b>0\), where \(b\) is a sufficiently small positive rational constant used to construct the path. Assign row velocities \(C=(0,-1,-b)\) so that row \(0\) takes the lead. Put \(a=s/3\) and switch to row velocities \(E=(0,\ell_1,\ell_2)\) at \(Z_0=a\), with
\[
 \ell_2=\frac{b(1+a)}{s-a},\qquad h_*=\frac{g}{1+\ell_2},\qquad
 u=\frac{w-\ell_2 h_*+a h_* /(s-a)}{1+h_* /(s-a)},\qquad
 \ell_1=\frac{a-u}{s-a}.
\]
At the switch, row \(0\) leads rows \(1\) and \(2\) by \(a\) and \(b(1+a)\), respectively. After a further time \(s-a\), row \(2\) catches up with row \(0\), and \(Z=(s,1,0)\). The lag of row \(1\) is then \(u\). Once row \(2\) is in the lead and \(Z_2=h_*\), switch to velocities \(F_*=(1,0,0)\). At that point row \(2\) leads row \(0\) by \(\ell_2 h_*\), so rows \(0\) and \(2\) tie again after a further time \(\ell_2 h_*\). Then \(Z_2=h_*+\ell_2 h_*=g\) and the lag of row \(1\) is \(u+(\ell_2-\ell_1)h_*=w\). For sufficiently small \(b\), we have \(u>0\), and row \(1\) has a positive lag at the endpoints of each interval. The intended row crossings have velocities \(\ell_2,1>0\).

The portion of the path with row \(0\) in the lead lies on \(Z_2=0\), and the portion with row \(2\) in the lead lies on \(Z_0/Z_1=s\). Enclose each segment in a thin rational polygon and switch the row velocities at the transverse sections \(Z_0=aZ_1\) and \(Z_2=h_*Z_1\). The computation paths lie in the interior of the positive cone. By \eqref{eq:ja-three-interval-map}, the successive endpoint values of \(Z_0/Z_1\) in the six reference intervals are
\[
 61/132,\quad 2,\quad 66/61,\quad 66/61,\quad 2,\quad 61/132,\quad 61/132.
\]
The ratio is monotone or constant in each interval, and its value in the last interval is the arrival ratio. Thus we can choose the command perturbations and encoding widths so that for commands starting outside the entry state the ratio stays above that of the input path, including at both endpoints. Intersections with a command starting at the entry state occur only near the entry to its first interval with row \(0\) in the lead. Both the input path and the computation path use row velocities \(F_*\) in that neighborhood. For the rest of the paths, enclose their disjoint compact parts in the projected simplex in separate rational polygons. The row velocities prescribed for the input and computation paths are then compatible.

Add the polygons enclosing the input path to the existing partition and use \eqref{eq:ja-three-roof} to construct the columns. The number of added polygons and switching planes is fixed. Choose rational normals to the planes so that the absolute values of their coefficients are at most \(1\). Hence the number of columns and the absolute payoffs have effective upper bounds independent of the input. Choose the target column in the form \eqref{eq:ja-three-target-column} so that \(B_{\cdot *}^{\mathsf T}Z\le -c\sum_i Z_i\) for some \(c>0\) on both paths, and so that it leads in direction \(\mathbf e_0\).

Add a column \(C_0\) with row velocities \(C\) and column payoffs \((-K,L,-K)^{\mathsf T}\). Choose \(L\) greater than the payoff of every other column against row \(1\) and take \(K\) sufficiently large. Then \(C_0\) leads near \(\mathbf e_1\) and trails on the part of the input path with \(Z_0\ge aZ_1/2\) and on the computation paths. The part of the input path where \(C_0\) can lead has prescribed velocity \(C\).

Place the stopping pulse used in \eqref{eq:ja-three-stop-gate} in a band of \(Z_1/Z_2\) different from that of the entry state. Keep it away from the regions with prescribed input-path velocities, and give the refined cells the same velocity as the original pulse. Choose \(K\) so that \(C_0\) also trails in this band.

\paragraph*{Preparation from the initial distribution}
Let \(N_0\) be a common upper bound on the number of planes used to partition the computation and input paths. There are at most \(2^{N_0}\) cells. Add the target column, \(C_0\), and \(H\), and pad the table to \(m_1=2^{N_0}+3\) columns. Give each padding column the same row payoffs as \(C_0\) and column payoffs \(B_{\cdot C_0}-(1,1,1)^{\mathsf T}\).
For width \(\varepsilon\), take \(0<2\delta<1-\varepsilon\). Give \(H\) row payoffs \((0,J_H,-b)^{\mathsf T}\) and column payoffs \(B_{\cdot C_0}-(1,1/M,1)^{\mathsf T}\). Choose \(J_H\ge2\) depending on \(\delta\) and then choose \(M>1\). Let \(\mathcal O\) be the set of columns other than \(H,C_0\), and set \(Q_H=q_H\), \(Q_C=q_{C_0}\), and \(Q_O=\sum_{j\in\mathcal O}q_j\). Define the row score differences and column ratios by
\[
 Y=X_1-X_0,\quad U=X_2-X_0,\quad F=\log(J_H Q_H/Q_C),\quad D=Q_O/Q_C.
\]
Generate the uniform distributions on the two simplices by normalizing \(N=3+m_1\) independent standard exponential variables \(\xi_1,\ldots,\xi_N\) separately on each side. Let \(\mathcal E_r=\{(\xi_1,\ldots,\xi_N)\in[r,1/r]^N\}\) be the preparation event, and choose rational \(r>0\) such that \(N(r+e^{-1/r})\le\delta\). The union bound gives \(\Pr(\mathcal E_r)\ge1-\delta\). On \(\mathcal E_r\), a common effective constant \(G\) bounds the absolute values of the initial row score differences, the initial log ratio of each column to \(C_0\), and \(\log D\). Here we set \(Z(t)=\int_0^t p\,ds\) and \(\beta_j=\log(q_j(0)/q_{C_0}(0))\).

For \(i=0,2\), let \(E_i\) be the conditional mean of \(A_{1j}-A_{ij}\) given \(j\in\mathcal O\). The replicator equation gives
\begin{equation}\label{eq:ja-three-preparation-derivatives}
 \begin{split}
 \dot F&=-1/M-(1-1/M)(1-p_1),\\
 \dot Y&=\frac{e^F-1+E_0 D}{1+e^F/J_H+D},\\
 (\dot Y-\dot U)&=\frac{(1+b/J_H)e^F-1+b+E_2 D}{1+e^F/J_H+D},\\
 \dot U&=-b+O(Q_O).
 \end{split}
\end{equation}
In particular, \(\dot U=-b+O(Q_O)\) because both \(H\) and \(C_0\) give payoff difference \(-b\) between row \(2\) and row \(0\). We can choose \(A_0\ge1\) independently of the input and of \(J_H,M\) so that \(|E_i|\le A_0\) and \(\dot Y,\dot Y-\dot U\ge-A_0\).

Choose \(\eta\) so that when \(p_1\ge1-\eta\), column \(C_0\) has a payoff advantage of at least \(c>0\) over every \(j\in\mathcal O\). In this range \(\dot D\le-cD\). On \(\mathcal E_r\), we have \(Y(0),Y(0)-U(0)\ge-G\). If both grow at speed at least \(1/2\), then \(p_1\ge1-\eta\) by a common time \(t_0\) satisfying \(2e^{G-t_0/2}\le\eta/(1-\eta)\). An upper bound on the payoff differences of \(j\in\mathcal O\) relative to \(C_0\) gives a common upper bound \(D_0\) for \(D\) up to time \(t_0\).

For sufficiently large \(d>0\), \eqref{eq:ja-three-preparation-derivatives} gives \(\dot Y,\dot Y-\dot U\ge1/2\) whenever \(D\le D_0\) and \(F\ge d\). Choose \(J_H\) so that \(\log J_H-G>d+t_0\). Since \(\dot F\ge-1\), we have \(F\ge d\) through time \(t_0\). After \(t_0\), \(D\) decreases while \(p_1\ge1-\eta\), so both leads continue to grow until \(F=d\).

Let \(t_d\) be the time at which \(F=d\). Up to that time, \(\int(1-p_1)\,dt\) is bounded above by a constant \(I_0\) independent of \(J_H,M\), since the ratios of both trailing rows decay exponentially after \(t_0\). Integrating \(\dot F\) gives
\[
 M(\log J_H-G-d-I_0)\le t_d\le M(\log J_H+G-d).
\]
By increasing \(J_H\), we obtain \(Y,Y-U>(2A_0d+2)M\) at \(t_d\) for all sufficiently large \(M\). Let \(t_{-d}\) be the time at which \(F=-d\). By \eqref{eq:ja-three-preparation-derivatives}, \(t_{-d}-t_d\le2dM\) and \(Y,Y-U\ge M\) throughout this interval. Thus \(D\) decays exponentially, with \(D(t_{-d})=O(e^{-c'M})\). Also, \(\dot D\le-cD\) after \(t_0\) up to \(t_{-d}\), and \(Q_O\le D\), so \(\int_0^{t_{-d}}Q_O\,dt=O(1)\). Hence \(U(t_{-d})=-bt_{-d}+O(1)<0\).

From then on \(F\le-d\). Fix a large constant \(Y_*\). As long as \(Y\ge Y_*\) and \(U<0\), we have \(p_1\ge1-\eta\) and \(D\) decreases. If \(d\) is sufficiently large, \eqref{eq:ja-three-preparation-derivatives} gives \(\dot Y\le-1/2,\ \dot U\le-b/2\). After \(Y=Y_*\), the payoff differences between \(j\in\mathcal O\) and \(C_0\) bound the increase in \(\log D\) over the next \(2Y_*\) units of time. Thus for sufficiently large \(M\), both upper bounds on the velocities hold until the first time \(Y=0\).

Let \(T\) be this downward crossing time. Then \(c_1M\le T\le c_2M\). The lower bound follows from \(t_d\). The upper bound follows from \(t_{-d}=O(M)\), the upper bound on row velocities up to \(t_{-d}\), and \(-\dot Y\ge1/2\) thereafter. The contributions to \(\int_0^T(1-p_1)\,dt\) over the three intervals have upper bounds
\[
 [0,t_d]\colon I_0,\qquad
 [t_d,t_{-d}]\colon O(Me^{-M}),\qquad
 [t_{-d},T]\colon 4\int_0^\infty e^{-y}\,dy.
\]
For the last interval we used \(1-p_1\le2e^{-Y}\), since \(U<0\). Throughout that interval \(Q_O\) is also exponentially small, so \(\int_0^T Q_O\,dt=O(1)\). Thus the actual flow with \(Z(0)=0\) satisfies
\[
 Z(T)=T\mathbf e_1+O(1),\qquad X_0(T)=X_1(T),\qquad
 X_0(T)-X_2(T)=bT+O(1).
\]

\paragraph*{Entry into the input region and the probability gap}
Immediately after \(T\), the projection of \(Z\) is near \(\mathbf e_1\), and the score of \(C_0\) exceeds that of every \(j\in\mathcal O\) by a gap proportional to the depth. Since \(\|\dot Z\|_\infty\le1\) and \(T\ge c_1M\), we can choose \(t_1\) so that this lead persists until \(t_1\) and \(t_1-T\) is proportional to \(M\). Since \(F\le-d\), the contribution from \(H\) is small, so row \(0\) leads and \(p_0\ge1/3\) in this interval. By \eqref{eq:ja-three-preparation-derivatives}, \(\dot F\le-1/3\), so \(F(t_1)\le-c_3M\). Since \(J_HQ_H=e^FQ_C\le e^F\), we obtain
\begin{equation}\label{eq:ja-three-loader-exposure}
 \int_T^{t_1}J_HQ_H\,dt\le3e^{-d},\qquad
 \int_{t_1}^{\infty}J_HQ_H\,dt\le Me^{-c_3M}.
\end{equation}
For the second bound we used \(\dot F\le-1/M\). After \(t_1\), the pointwise contribution from \(H\) is also \(O(e^{-c_3M})\).

We use the same \(Z\) from preparation through computation. On \(\mathcal E_r\), \eqref{eq:ja-three-offset-tracking} holds. We treat \(C_0\) and the padding columns as columns with velocity \(C\) and bound the contribution from \(H\) by \eqref{eq:ja-three-loader-exposure}. The crossing conditions \ref{case:ja-three-column-switch} and \ref{case:ja-three-row-switch} in Appendix~\ref{app:ja-three-tracking} let us compare the finitely many switches in sequence. The error constants may depend on the input and on \(\delta\). The ideal path has row crossing velocities \(\ell_2\) or \(1\). At its last crossing, \(X_0-X_2\) increases at speed \(1\). Over a sufficiently wide interval of bounded duration around the ideal crossing, the actual difference is negative at the left endpoint and positive at the right endpoint, and the lag of row \(1\) throughout is \(wT+O(1)>0\). At the actual upward crossing,
\[
 (Z_0,Z_1,Z_2,X_0-X_1)=T(s,1,g,w)+O(1).
\]
After dividing by \(Z_1\), the crossing point differs from the normalized point in \eqref{eq:ja-three-loader-input} by \(O(T^{-1})\). By increasing \(M\) effectively, we can bring the point within the allowed widths in \eqref{eq:ja-three-encoding} and bring the depth above the lower bound in Appendix~\ref{app:ja-three-tracking} for keeping the sum of relative errors within the decision margin.

In subsequent rounds, there is an additional integrated error from \(H\), bounded by \eqref{eq:ja-three-loader-exposure}. The normalized error in each round is still \(O(1/R_k)\), so \eqref{eq:ja-three-round-error} applies.

On halting, use a stopping pulse of strength \(J\) satisfying \eqref{eq:ja-three-stop-gate}, with \(L\) an upper bound on the rate at which columns other than \(H\) can decrease each \(X_0-X_i\), and \(C_2R\) an upper bound on the time until the target column leads by at least \(R\). The column payoff of \(H\) against row \(0\) is below that of \(C_0\), and its integrated effect on the row scores is bounded by \eqref{eq:ja-three-loader-exposure}. Hence \(p_0\ge1-e^{-R}\) until the target column leads by at least \(R\), and the capture conditions in \eqref{eq:ja-capture-neighborhood} hold. In the nonhalting case, the flow keeps returning to the section where the two largest row scores are equal. Both conclusions hold on \(\mathcal E_r\).

Thus \(V\ge1-\delta\) on halting and \(V\le\delta\) in the nonhalting case. The Type B assertion of Theorem~\ref{thm:boundary} follows from Lemma~\ref{lem:ja-gap}.

\section{Small square games and uniqueness of Nash equilibrium}
\label{app:square-unique}

We use a binary tag system to prove Theorem~\ref{thm:size}. For Theorem~\ref{thm:unique}, we use a different construction that adds a carrier type to the fixed register computation. Both constructions use the same preparation stage for the reduction to a prescribed width.

The subscript \(*\) denotes an added target strategy. We write the second player's payoffs as \(B_{ij}\), with the row strategy as the first index. In the carrier calculation, the first index \(k\) of \(C^{(s)}_{kh}\) is player \(s\)'s own type and the second index \(h\) is the opponent's type. Thus we transpose the second player's carrier payoffs when inserting them into \(B\).

\subsection{A small computational core and its \texorpdfstring{\(32\times32\)}{32×32} terminal construction}\label{app:square-fixed}

For Theorem~\ref{thm:size}(1), we use the existing row \(H\), which reads the halt instruction, as the target row and add one target column. To keep that column suppressed until the computation halts, we estimate the integral of \(p_H\) over each cycle. After halting, we control the error in the scores conditional on the old columns and keep row \(H\) in the lead while the target column grows.

\begin{lemma}[Input and output of the small computational core]
\label{lem:ja-square-core}
A fixed rational computational core with 32 row strategies and 31 column strategies runs a fixed universal machine on finite tape inputs. Let \(H\) be the row that reads the halt instruction. Let \(D_{01}=\log(p_{r_1}/p_{r_0})\) be the actual log ratio of the first stationary label \(r_1\) of row type 1 to the label \(r_0\) of row type 0, and start at an upward crossing of \(D_{01}=0\). Write \(x_i,y_i\) for the row and column clock coordinates relative to type 0 and \(z_0=(-x_2,-y_1,-y_2)^{\mathsf T}\) for the entry deficits. Define \(R_0=\ell z_0/(\ell v_{\rm tag})\) using \(v_{\rm tag}=(u_*,v_*,w_*)^{\mathsf T}\) and \(\ell\) from \eqref{eq:ja-small-tag-clock-ray}.
Let \(W(w)\) be the initial binary tag word obtained from the universal machine input \(w\), and fix the tail coefficient of the stack encoding \(z\) at \(\theta=11/20\). Suppose the raw scores \(S_F,S_R,C\) recovered by \eqref{eq:ja-small-tag-coordinate-recovery} satisfy, relative to the input placement in \eqref{eq:ja-small-tag-input-placement},
\begin{equation}\label{eq:ja-small-tag-input-errors}
 \max\!\left\{
  4^{|W(w)|}\left|S_F/R_0-z(W(w))\right|,
  \left|S_R/R_0-z(\varnothing)\right|,
  \left|C/R_0-s_0\right|
 \right\}<\frac{1}{400}
\end{equation}
Assume a common bound \(B_{\rm ent}\in\mathbb Q_{>0}\) strictly exceeds \(\|z_0-R_0v_{\rm tag}\|_\infty\) and \(|Y-S_R|\), as well as the absolute values of the scores \(Q_{\rm cmd},G_F,B,Q_1,\ldots,Q_4\) in \eqref{eq:ja-small-tag-coordinate-recovery} and of each residual obtained by subtracting a linear score from its reference log ratio. From this bound and the input length, we can effectively obtain a lower bound on \(R_0\) by \eqref{eq:ja-small-tag-aux-error}, \eqref{eq:ja-small-tag-command-error}, \eqref{eq:ja-small-tag-clock-return-error}, and the \hyperref[par:ja-small-tag-stack-error]{sum of the stack errors}.
Let \(t_n,R_n\) denote the section times and depths, with \(t_0=0\). Every nonhalting cycle reaches the next section, with \(R_n\ge 2^nR_0\) and \(t_n>15R_n/M\) for \(n\ge1\). Here \(M>0\) is a fixed time constant of the computational core.

In the first halting cycle there are times \(d_n,\tau\) with \(t_n+8R_n<d_n<\tau<13R_n\). For a uniform effective constant \(C_H\), the integral of the probability of row \(H\) satisfies
\begin{align}
 \int_{t_n}^{t}p_H(s)\,ds
 &\le C_H
 &&\bigl(t_n\le t\le t_{n+1}\text{ (nonhalting)},\
           t_n\le t\le d_n\text{ (halting)}\bigr),\label{eq:ja-square-core-exposure}\\
 \int_{d_n}^{\tau}p_H(s)\,ds&\le 3R_n/2048
 &&\text{(halting)}\label{eq:ja-square-core-halt-exposure}
\end{align}
If the score velocity perturbation \(\delta v(t)\) has sufficiently small \(\sup_t\|\delta v(t)\|_\infty\) and \(\int\|\delta v(t)\|_\infty\,dt\) on the comparison interval, then nonhalting cycles still return and the halting cycle can be followed up to the reference time \(\tau\). With \(t_n,R_n\) measured at the sections of the perturbed orbit and \(d_n,\tau\) chosen accordingly, the depth and time inequalities and \eqref{eq:ja-square-core-exposure}, \eqref{eq:ja-square-core-halt-exposure} hold.

Evaluate the ideal scores in the halting cycle at \(\tau\) to initialize the unperturbed terminal comparison. Evolve the row scores against the first stationary old column for time \(s_R\), and the old column scores against row \(H\) for time \(s_C\). The two elapsed times may vary independently. The score of row \(H\) and that of the first stationary old column exceed their respective competitors' scores by gaps proportional to the depth throughout
\begin{equation}
 (s_R,s_C)\in[0,R_n/8]^2.\label{eq:ja-square-core-release}
\end{equation}
\end{lemma}

\begin{proof}
\emph{The halt signal of the cyclic tag system.}
From Neary and Woods~\cite[Sections 2 and 3.1]{NearyWoods2006}, take a clockwise Turing machine and a cyclic tag system that simulate a fixed universal one-tape machine. Let \(N\) be the number of states of the clockwise machine and \(q_N\) its halt state, and put \(z=30N+61\) and \(p=2z\).
The appendants \(\alpha_0,\ldots,\alpha_{p-1}\) are determined by the transition table of the fixed machine. Let \(w_{\rm cyc}\) be the initial word of the cyclic tag system obtained by encoding the input \(w\) of the universal machine by equation (3) of that paper. The cyclic tag system removes the first bit and appends the word \(\alpha_m\) at the current index \(m\) exactly when that bit is \(1\). The index advances by \(1\) modulo \(p\) at every step.

Write \(S_N=0^h1\,0^{p-h-1}\), \(h=30N+20\), for the halt-state word and set \(\alpha_h=S_N\). In Tables 1.1--3.2 of that paper, the only state-dependent appendant indices below \(z\) and congruent to \(20\bmod30\) are the indices \(30i+20\) at which the state words \(S_i=0^{30i+20}1\,0^{p-30i-21}\) are read starting from index 0. The fixed indices below \(z\) are at most 46, and \(46<h<z\).
Each simulated transition returns to index 0 after finitely many steps. Each tape codeword preceding the state word has length \(2z=p\), so the index is again 0 when the state word is reached. If the machine halts, the system then reads \(S_N\) and encounters a \(1\) at index \(h\) for the first time. Otherwise it continues simulating transitions.

Immediately after the first \(1\) is read at index \(h\), the unread part consists of the trailing zeros of \(S_N\) and tape and counter words of length \(z\) or \(2z\). After the trailing zeros have been read, the index returns to 0. The \(1\) in each word is at one of the positions 0 through 6. Hence the indices at which a \(1\) is read in the unread part lie in \(\{0,\ldots,6\}\cup\{z,\ldots,z+6\}\), which excludes \(h\). The appended copy of \(S_N\) follows this unread part.

\paragraph{A fixed binary tag system.}\label{par:ja-fixed-binary-tag}
We use the track encoding of Neary~\cite[Lemma 9]{Neary2015} and the ordinary and halting track prescriptions of Halava~\cite[Section 2.2]{Halava2026}. We fix the production words for all inputs and convert the halt signal specified above into a halt of the binary tag system.
Set \(\beta=10p\) and choose an integer \(s\) with \(s\ge\max(2\beta+3,11p+11\max_m|\alpha_m|)\) once and for all.
The production word \(P\) has length \(s\beta\), and its \(j\)-th track consists of the letters at indices \(j,j+\beta,\ldots,j+(s-1)\beta\). In one tag step, the system reads the first letter \(a\), deletes the first \(\beta\) letters, and appends \(\varphi(a)\). Here \(\varphi(b)=b,\ \varphi(c)=P\), and extend the production map to whole words by concatenation. The tag system halts when the word length falls below \(\beta\).

Let \(E,X_0,X_1\) be the images of the short words \(e_0=b^4cb^6,\ x_0=b^6cb^4,\ x_1=b^8cb^2\), respectively. For a bit word \(v\), let \(x(v)\) be the concatenation of the corresponding \(x_i\), and set \(X(v)=\varphi(x(v))\).
The entry position corresponding to cyclic index \(m\) is \(z_m=(1-10m)\bmod\beta\).
When reading \(P\) of length \(s\beta\) from position \(z_m\), setting track \(z_m\) to \(c^s\) produces \(P^s\) and leaves the next entry position at \(z_m\). In \(b^a P b^{10-a}\) (\(a=4,6,8\)), the track read is \((z_m-a)\bmod\beta\). Since \(z_0=1\) and \(z_m\ge11\) for \(m>0\), the sole letter read outside the internal \(P\) is one initial \(b\) when \(m=0\).
The block length \(s\beta+10\) gives the next entry position \(z_{m+1\bmod p}\).

For the three ordinary blocks, take \(v\) to be the empty word for \(E,X_0\) and take \(v=\alpha_m\) for \(X_1\). Prescribe the word read during passage through the block to be
\[
 e_0^{\,p}x(v)c^{\,s+\mathbf 1_{\{m=0\}}-11p-11|v|}.
\]
For \(m=0\), the \(b\) at entry position 1 supplies the first letter of this word, so the track contains its remaining letters. In all other cases the track contains the whole word. The output consists of \(E^p\), \(X(v)\), and padding copies of \(P\) in that order. Passing through \(E^p\) or a copy of \(P\) preserves the cyclic index and produces no input bits.
As an exception, for \(X_1\) with \(m=h\), set the corresponding track to \(bc^{s-1}\) so that it produces the halting block \(bP^{s-1}\).
The track indices used by \(P,E,X_0,X_1\) are respectively \(1,7,5,3\bmod10\), so the prescriptions are disjoint. Fill all remaining tracks with \(b^s\). Thus \(P\) is independent of \(w\), and every even track is \(b^s\).

Obtain \(W(w)\) by deleting the first letter of \(X(w_{\rm cyc})\). The first block is entered at position 1, corresponding to cyclic index 0. The remaining \(X_i\) represent the queue of the cyclic tag system, and passage through each block preserves the correspondence between index and output.
The last deletion extends at most \(\beta-1\) letters past the end of the block. By then each step has appended at least one letter, for a total of at least \(s-1\) letters. Each queued block has finitely many blocks ahead of it and each new output goes at the end, so every queued block is read after finitely many steps.
When the cyclic tag system first reads \(1\) at index \(h\), the corresponding step of the binary system appends the halting block \(bP^{s-1}\). The bits ahead of it are the unread part of the cyclic queue at that step. Reading this part never reads \(1\) at \(h\), so all blocks appended behind the halting block are ordinary blocks.

The entry position in the halting block is odd. After the initial \(b\), the first \(P\) is entered at an even position. Subsequent copies of \(P\) and ordinary blocks all have even length, as does the padding preceding \(P\) in an ordinary block. Thus subsequent outputs consist only of \(b\)'s. The system halts once the word length falls below \(\beta\). If it finishes reading the remaining long blocks before then, the word consists solely of \(b\)'s, and its length decreases by \(\beta-1\) at each deletion until the system halts.
If the machine never halts, the cyclic tag system reads infinitely many bits and the simulation continues on the ordinary tracks.

\paragraph{Two stacks.}
Represent the letters \(b,c\) by \(0,1\), respectively.

The normalized encoding of a stack \(a_1\cdots a_\ell\) is
\[
 z=\sum_{i=1}^{\ell}a_i4^{-i}+\theta4^{-\ell},
 \qquad a_i\in\{0,1\},\qquad 1/2<\theta<3/5.
\]
Stacks with first letter \(0,1\) and the empty stack have encodings in \([0,3/20]\), \([1/4,2/5]\), and \((1/2,3/5)\), respectively. Popping the first letter is \(z\mapsto4z-a_1\), and pushing a fixed word \(a_1\cdots a_l\) onto the front is \(z\mapsto4^{-l}z+\sum_{i=1}^l a_i4^{-i}\). The queue is represented by the front stack followed by the reversal of the rear stack. The initial placement at depth \(R\) is
\begin{equation}\label{eq:ja-small-tag-input-placement}
 S_F/R=z(W(w)),\qquad S_R/R=z(\varnothing)=\theta,\qquad C/R=s_0=\beta-1/2 .
\end{equation}
When the front stack empties, we transfer one letter at a time until the rear stack is empty and then resume the remaining deletions. Once we have deleted the prescribed number of letters, we append \(b\) or \(P\) according to the first letter deleted. If the queue runs out before that number is reached, we halt.

\paragraph{Decoding the instructions.}
Let \(S_F,S_R\) be the raw scores of the front and rear stacks, and let \(C\) be the counter score. The normalized counter value is \(s_0=\beta-1/2\) at the start, \(a_0=-1/2,a_1=-1/4\) when appending \(b,P\), respectively, and \(a_i+r\) during deletion (\(1\le r<\beta\)).
On the first pop, subtract 1 from the counter if the symbol is 0 and \(3/4\) if it is 1. Each remaining pop subtracts 1. If the front stack is empty, add \(\Gamma=3\beta+4\) to the counter and begin transferring. During transfer, pop the first symbol of the rear stack and push it onto the front stack, keeping the counter fixed. When the rear stack is empty and the front stack is nonempty, subtract \(\Gamma\) and resume deletion. If both stacks are empty, halt. Upon reaching \(a_i\), push the corresponding word in reverse order onto the rear stack and reset the counter to \(s_0\).

\phantomsection\label{par:ja-small-tag-read-bands}In the first window, use \(C/R=0,\Gamma\) as the boundaries between groups. The append codes are negative, the deletion codes lie in \([1/2,\beta-1/2]\), and the transfer codes lie in that interval shifted by \(\Gamma\).
For \(j=F,R\), set \(U_j=S_j-R/5\) and \(V_j=2S_j-13R/20\), and put \(\Delta=C-(\beta-7/8)R\).
For each label, add \(\epsilon l\) for the corresponding candidate \(l\) to the value \(A\) in the table. The resulting read score is \(A+\epsilon l\).
\begin{equation}\label{eq:ja-small-tag-read-labels}
 \begin{array}{c|c|l}
 \text{Stage}&A& \text{Candidates for }l\\ \hline
 \text{Append}&0&0,\ C+3R/8\\
 \text{Delete}&C&0,\ U_F,\ U_F+\lambda\Delta,\ V_F\\
 \text{Transfer}&2C-\Gamma R&0,\ U_R,\ V_R,\ V_R+\lambda(S_F-9R/20)
 \end{array}
\end{equation}
The first row lists the candidates for appending \(b\) or \(P\), in that order. The second row distinguishes a leading 0 on the front stack, a leading 1 on a later pop, a leading 1 on the first pop, and an empty front stack. The third row distinguishes a leading 0 on the rear stack, a leading 1 there, an empty rear stack with a nonempty front stack, and two empty stacks. The last candidate is the halt label \(H\).
Set \(H_0=\Gamma+\beta+2\), \(\lambda=1/(200H_0)\), and \(\epsilon=1/(100(H_0+4))\).
If each normalized coordinate has error at most \(1/100\), each normalized stack score \(S_j/R\) lies at distance at least \(1/25\) from the cutoffs \(1/5,9/20\).
The terms containing \(\lambda\) have absolute value less than \(R/100\), so they split a branch in two while preserving the tests for a leading symbol and an empty stack.
Each \(|\epsilon l|\) is less than \(R/100\), while the differences in \(A\) between groups exceed \(R/5\).
Thus the maximum of the ten affine forms selects the intended instruction uniquely in all admissible bands.
Write the normalized stack transformations of each instruction as \(z\mapsto a_F z+b_F\) and \(z\mapsto a_R z+b_R\). Order the execution instructions by their pairs of multipliers as \((4,1),(1,1),(1,1/4),(1,4^{-L}),(1/4,4)\) and put the halt instruction last. In this order the front multipliers form three contiguous groups and the rear multipliers form four. Here \(L=|P|\).

\paragraph{A clock with increasing depth.}
Relative to type 0, let the row clock scores be \((0,x_1,x_2)\) and the column clock scores \((0,y_1,y_2)\).
Their derivatives are the differences of type payoffs. The indices of \(B^c\) in \eqref{eq:mwu-type-payoffs} are the row type and the column type, in that order. Replace its constant \(d\) by
\[
 d=\frac{M^3-5M^2-4M-1}{4M^2-M}.
\]
We will choose a sufficiently large integer \(M\ge64\) and then keep it fixed. Set \(\kappa=M^3>8\cdot4^L\).
The ideal clock cycles through the row and column type pairs \((1,0)\), \((1,1)\), \((2,1)\), \((2,2)\), \((0,2)\), and \((0,0)\). At entry, when row types 1 and 0 tie, put \((u,v,w)=(-x_2,-y_1,-y_2)\). Column types 1 and 0 tie at time \(v\), and row types 2 and 1 tie after another \(u+3v\). After cycling the type indices back to their original positions, the deficits after these two intervals are
\begin{equation}\label{eq:ja-small-tag-clock-map}
 (2u+7v,\ (1+d)u+(3+4d)v+w,\ u+3v).
\end{equation}
The characteristic polynomial is \(t^3-(5+4d)t^2+(d-4)t-1\), and the dominant eigenvalue is \(M\).
The product of the remaining roots is \(1/M\), and the absolute value of their sum is at most \(1/4\). Thus both have absolute value less than 1.
Define a positive right eigenvector and a left eigenvector by
\begin{equation}\label{eq:ja-small-tag-clock-ray}
 (u_*,v_*,w_*)=\left(\frac{112}{3M+1},\frac{16(M-2)}{3M+1},\frac{16}{M}\right),
 \qquad \ell=\left(\frac{(1+d)M+1}{M-2},M,1\right)
\end{equation}
and set \(R=\ell(u,v,w)^{\mathsf T}/\ell(u_*,v_*,w_*)^{\mathsf T}\).
In this direction the ideal duration of one cycle is \(D_0R\), where \(D_0=(v_*+16)(1+M+M^2)\).

For the row and column clock coordinates, use
\[
 R_x=\frac{3x_1-2x_2}{Mu_*},\quad T_x=(x_1-v_*R_x)/2,\qquad
 R_y=-\frac{y_2+dy_1}{w_*+dv_*},\quad T_y=y_1.
\]
Reset time zero to the start of the interval in which both types are 1. On the ideal path both pairs are then \((R,t)\), and the interval has length \(16R\).
The values of \((R_x,T_x)/R\) at the endpoints of the preceding interval, when only the row type is 1, are \((2/M,-v_*/M),(1,0)\). At the endpoints of the following interval, when only the column type is 1, the values of \((R_y,T_y)/R\) are
\[
 (1,16),\qquad
 \left(-\frac{(1+d)(16+dMv_*)}{w_*+dv_*},\ 16+dMv_*\right).
\]
Thus for window endpoints \(0<a<b<16\), we have \(T_x-aR_x<0\) on the preceding row interval and \(T_y-bR_y>0\) on the following column interval.

\paragraph{Window scores and payoffs.}
Let the standard endpoints of window \(j\) be \(a=3+(j-1)/2,\ b=a+1/4\). Write \(T_s,R_s\) for the sender's clock coordinates, \(w_0=b-a\) for the width, and \(x=T_s-(a+b)R_s/2\) for the displacement from the center. On the ideal path, while both sides have type 1, we have \(R_s=R\), so \(x\) is the time measured from the center of the window. Let \(S_j^-,S_j^+\) be the stationary scores immediately before and after window \(j\), and set \(S_j^+-S_j^-=2K_sx\). On each side, the first \(S_j^-\) is zero, and \(S_j^-\) in each subsequent window equals \(S_j^+\) from the preceding window.

For a signed write, let \(L_m\) be the read score of instruction group \(m\) and \(Z_m\) the operand held fixed. Define the scores of the two labels relative to \(S_j^-\) by
\begin{equation}\label{eq:ja-small-signed-scores}
 K_sx+qw_0R_s/2+L_m\ \pm\ (\sigma x+Z_m)/2,\qquad q=K_s-\sigma/2>0.
\end{equation}
For the selected \(m\), the values of \(x\) at the three crossings are, in order,
\begin{equation}\label{eq:ja-small-signed-crossings}
 -w_0R/2-L_m/q+Z_m/(2q),\quad -Z_m/\sigma,\quad
 w_0R/2+L_m/q+Z_m/(2q).
\end{equation}
Thus the difference between the positive and negative residence times is \(A Z_m\), and their sum is \(w_0R+2L_m/q\), where \(A=2/\sigma+1/q\).
To add the operand times \(\lambda_m\) to the receiver, use the positive and negative labels to give velocities \(\pm\lambda_m/A\), respectively. With several instruction groups, scale the read forms so that the margin between their \(L_m\) values exceeds the difference between their \(Z_m/2\) contributions for either sign, and then take \(q\) large.
Let \(B\) be the column condition score, with ideal \(B/R_y\) equal to the condition bit \(0\) or \(1\). To use this condition to activate a window, set \(L_m=qw_0(B-R_s)\).
If \(|B/R-1|<1/16\), the endpoints shift by at most \(w_0R/16+|Z_m|/(2q)\).
If \(|B/R|<1/16\), imposing \(|Z_m|/(2q)\le w_0R/16\) suffices for both labels to trail the maximum of the two stationary scores by at least \(3qw_0R/8\).

In an unsigned window, use one label per group, with score \(K_sx+K_sw_0R_s/2+L_m\) relative to \(S_j^-\). At entry and exit the values of \(x\) are
\begin{equation}\label{eq:ja-small-unsigned-crossings}
 -w_0R_s/2-L_m/K_s,\qquad w_0R_s/2+L_m/K_s.
\end{equation}
To write a positive operand \(Z_m\), take \(L_m/K_s=(w_0/2)(Z_m/A_0-R_s)\), where \(A_0\) is a strict rational upper bound on \(Z_m/R\).
The label's residence time is then \(w_0 Z_m/A_0\), so the velocity \(A_0/w_0\) writes \(Z_m\). With a common velocity for several operands, the label with the largest \(Z_m\) is selected.

\paragraph{Labels used in one cycle.}
Write \(Y\) for the column auxiliary score. Choose fixed rational numbers \(K_0,B_0\), in that order, so that the increments to \(Y\) in windows 4 and 6 of \eqref{eq:ja-small-tag-window-table} are positive throughout the admissible bands.
In window 5, set \(r_C=1\) for the two append instructions in \eqref{eq:ja-small-tag-read-labels} and \(r_C=\kappa\) for the other execution instructions.
After that window, the counter \(C\) is negative for the append instructions and positive for the other execution instructions. Thus window 6 can implement \(-C/r_C\) as \(\max(-C,-C/\kappa)\).
The table uses the values of \(C,S_F,S_R,Y,R_s\) at the corresponding window. If \(a_F,a_R\) are the normalized multipliers specified by the instruction, the raw score multipliers in the table are \(r_F=\kappa a_F,\ r_R=\kappa a_R\).
\begin{equation}\label{eq:ja-small-tag-window-table}
\begin{array}{cclr}
 \text{Window}&\text{Sender}&\text{Write to the receiver}&\text{Active labels}\\ \hline
 1&\text{Row}&\text{Instruction no., }B,\ Q_1,\ldots,Q_4&10\\
4&\text{Row}&Y:\ C+K_0R_x-S_R&1\\
5&\text{Column}&C:\ (r_C-1)(Y-K_0R_y)&2\\
6&\text{Row}&Y:\ S_F-K_0R_x+\max(-C,-C/\kappa)+B_0R_x&2\\
7&\text{Column}&S_F:\ (r_F-1)(Y-B_0R_y),\quad \text{front multiplier group}&6\\
8&\text{Row}&Y:\ r_RS_R+\kappa b_RR_x-S_F/r_F-B_0R_x&12\\
9&\text{Column}&S_R:\ (1-1/r_R)Y&8\\
 13&\text{Column}&(S_F,S_R,C):\ \kappa R_y(b_F,b_R/r_R,d_C)&8
\end{array}
\end{equation}
Number the nonhalting instructions in \eqref{eq:ja-small-tag-read-labels} by \(j=0,\ldots,8\) in the following order. Take \(0,U_F,U_F+\lambda\Delta,V_F\) from deletion, \(V_R\) from transfer, \(0,C+3R/8\) from append, and \(0,U_R\) from transfer. Window 1 leaves the input unchanged, and the label for instruction \(j\) gives velocity \(4j\) to the column instruction score \(Q_{\rm cmd}\). For the condition score \(B\) of window 5, give velocity zero for the append instructions and velocity 4 for the other execution instructions. For the commands \(Q_1,\ldots,Q_4\) that select window 13, the velocities are four times the normalized values in \eqref{eq:ja-small-tag-final-command}.
All nonclock writes of the halt label \(H\) are zero.
In window 1 we can take \(|L_m|/K_s\) less than \(2^{-20}R\) and decrease it further if needed.
Number the front multipliers for window 7 and the rear multipliers for window 9 by \(m=0,1,\ldots\) in the following order.
\begin{equation}\label{eq:ja-small-tag-multiplier-score}
 \begin{array}{c|c|c}
 \text{Window}&\text{Normalized multipliers}&\text{Boundaries }(\mu_h)\ (h\ge1)\\ \hline
 7&(4,1,1/4)&(5/2,13/2)\\
 9&(1,1/4,4^{-L},4)&(9/2,11/2,13/2)
 \end{array}
 \qquad L_m=mQ_{\rm cmd}-R_y\sum_{h=1}^{m}\mu_h .
\end{equation}
The adjacent differences are \(Q_{\rm cmd}-\mu_mR_y\). If the normalized error in the instruction score is less than \(1/4\), the designated group leads every other group by at least \(R_y/4\). In each window \(Z_m\) is common to all groups, so the same group wins for both signs.
In window 7 let \(g\) be the number of the front multiplier group. In either active phase, give velocity \(4g\) to the row score \(G_F\). Take \(|L_m|/q\) small enough that \(|G_F/R_x-g|<1/4\) at the end of the window.

Order the six groups in window 8 as follows. First come the append operations for \(b,P\), then \(g=0,1\), then \(g=2\) with leading rear symbol \(0,1\). Their triples \((r_F,r_R,b_R)\) are, in order,
\((\kappa,\kappa/4,0),(\kappa,\kappa4^{-L},b_P)\),
\((4\kappa,\kappa,0),(\kappa,\kappa,0),(\kappa/4,4\kappa,0),
(\kappa/4,4\kappa,-1)\).
Here \(b_P\) is the translation for pushing \(P\) in reverse order.
For \(L_m\) in \eqref{eq:ja-small-signed-scores}, use the following six forms multiplied by the same positive rational constant \(A_8\).
\[
 \begin{gathered}
 0,\quad \lambda(C+3R_x/8),\quad C,\quad C+\lambda(G_F-R_x/2),\\
 C+\lambda(2G_F-2R_x),\quad
 C+\lambda\bigl(2G_F-2R_x+(S_R-R_x/5)/8\bigr).
 \end{gathered}
\]
Applying the multiplier in window 5 to the \hyperref[par:ja-small-tag-read-bands]{admissible counter bands from window 1} gives \(C\le -R_x/5\) and \(|C+3R_x/8|\ge R_x/10\) for appends, and \(C\ge R_x/4\) otherwise. Since \(\lambda\le1/200\), the sign of \(C\) separates the first two groups from the other four. On the positive side, \(|G_F/R_x-g|<1/4\) gives the designated multiplier term a lead of at least \(\lambda R_x/4\) over the other multiplier terms. The term testing the leading symbol has absolute value at most \(\lambda R_x/8\) and, by \(|S_R/R_x-1/5|\ge1/25\), separates the last two groups by at least \(\lambda R_x/200\). Each operand is \(O(R_x)\), so taking \(A_8\lambda R_x/200>\max_{m,m'}|Z_m-Z_{m'}|/2\) gives the designated group the lead for both signs.

Divide the commands for window 13 into four groups according to the stack coefficients \((b_F,b_R/r_R)\).
\begin{equation}
 \begin{array}{c|l|c}
 m&\text{Instruction}&(b_F,b_R/r_R)\\ \hline
 1&\text{Pop a 1 from the front stack}&(-1,0)\\
 2&\text{Transfer a 1 from the rear stack}&(1/4,-1/r_R)\\
 3&\text{Append the production word }P&(0,b_P/r_R)\\
 4&\text{Both stack translations are zero}&(0,0)
 \end{array}
 \label{eq:ja-small-tag-final-groups}
\end{equation}
For an append instruction the counter coefficient \(d_C\) is \(s_0-a_i/\kappa\). For the other execution instructions it is the increment of the counter code. Each transfer from the rear stack leaves the counter unchanged.
Choose a fixed small positive number \(a_0'\) satisfying \(a_0'\max|d_C|\le w_0/32\).
Use the following normalized increment for the command score \(Q_m\) in window 1.
\begin{equation}
 \begin{cases}
  w_0+a_0'd_C,&\text{for group }m\text{ in \eqref{eq:ja-small-tag-final-groups} with }(b_F,b_R,d_C)\ne(0,0,0),\\
  0,&\text{otherwise}.
 \end{cases}
 \label{eq:ja-small-tag-final-command}
\end{equation}
With \(L_m/q=Q_m-w_0R_y\) and \(Z_m=R_y\) in window 13, each unselected group is inactive provided \(|Q_m|/R\le w_0/32\).
For the selected group \(m\), the difference and sum of the signed residence times are \(AR,w_0R+2(Q_m-w_0R)\), respectively.
The velocities
\begin{equation}\label{eq:ja-small-final-stack-speed}
 \pm\frac{\kappa}{A}(b_F,b_R/r_R)
\end{equation}
give the prescribed stack translations. The counter velocities in the positive and negative phases depend only on the group number.
\begin{equation}\label{eq:ja-small-final-count-speed}
 (v_{m,+},v_{m,-})=
 \begin{cases}
  (0,0),&m=2,\\
  \dfrac{\kappa}{2a_0'}(1-w_0/A,\,1+w_0/A),&m=1,3,4 .
 \end{cases}
\end{equation}
Group 2 transfers a 1 from the rear stack, so \(d_C=0\). When one of the other groups is active, the counter increment is \(\kappa(Q_m-w_0R)/a_0'\). Transferring a 0 from the rear stack has \((b_F,b_R,d_C)=(0,0,0)\), so every command is zero and the window stays inactive.

\paragraph{Type switches and positive-measure entry.}
Write \(z_i=x_i\) on the row side and \(z_i=y_i\) on the column side. Let \(f_1z_1+f_2z_2\) be the final stationary score for type 1 on each side.
The actual type 1 scores are \(z_1\) plus \(\epsilon_0>0\) times the window scores.
Type 0 has one label with score zero, and type 2 has one label with score \((1+\epsilon_0(f_1+f_2))z_2\).
When the first and last stationary labels of type 1 beat the active labels at the respective switches, the differences that determine the switches are
\begin{equation}\label{eq:ja-small-tag-type-crossings}
 z_1,\quad (1+\epsilon_0 f_1)(z_2-z_1),\quad
 (1+\epsilon_0(f_1+f_2))z_2.
\end{equation}
For sufficiently small rational \(\epsilon_0\), the last two coefficients are positive and the margin by which the third type trails remains positive.

We check that stationary labels win outside the interval when both sides have type 1. For ordinary reads, take the endpoint displacement \(|L_m|/q+|Z_m|/(2q)\) in \eqref{eq:ja-small-signed-crossings} small. Since \(R_x/R\ge2/M\) in the preceding row interval, choosing \(A_0\) large enough for windows 4 and 6 gives \(L_m/K_s=(w_0/2)(Z_m/A_0-R_x)\le0\).
In the following column interval, if \(B/R\le 1+1/16\), then by \eqref{eq:ja-small-signed-scores} and \(x\ge0\), the difference between \(S_j^+\) and the larger score of the two active labels is at least \(q(T_y-(b-w_0)R_y-w_0 B)-|Z_m|/2\).
At the endpoint \((R_y,T_y)=(R,16R)\), the clock term has a positive margin. At the other endpoint, \(R_y<0,\ T_y>16R\), so the margin stays positive. For window 13, use \(Q_m/w_0\) in place of \(B\) in this comparison. The same endpoint test applies with \(|Q_m|/R\le2w_0\).
The adjusted window intervals are disjoint. Outside them we can sum the comparisons between adjacent stationary phases to rule out nonadjacent phases.

The payoff to each strategy is its rational linear score form evaluated at the vector of clock and write velocities specified by the opponent's pure label. Thus the difference between any log ratio and the corresponding linear form in the raw scores is constant. The difference between the first type 1 stationary label and type 0 is \(z_1\), while that for type 2 is a known nonzero multiple of \(z_2\).
In an unsigned window, subtract the clock term from the score difference between each active label and the stationary label, then divide by the known nonzero coefficient to obtain that active label's linear operand. The difference and mean of a signed label pair give \(Z_m,L_m\) after removal of the clock terms. Recover the remaining coordinates on each side in the following order.
\begin{equation}\label{eq:ja-small-tag-coordinate-recovery}
\begin{array}{c|c|l|l}
 &\text{Window}&\text{Difference or operand used}&\text{Coordinate recovered}\\ \hline
 \text{Row}&6&(-C)-(-C/\kappa)&C\\
 &4&C+K_0R_x-S_R&S_R\\
 &6&S_F-K_0R_x-C+B_0R_x&S_F\\
 &8&L_{g=1}-L_{g=0}=A_8\lambda(G_F-R_x/2)&G_F\\ \hline
 \text{Column}&5&Z_m=Y-K_0R_y&Y\\
 &5&L_m=qw_0(B-R_y)&B\\
 &7&L_1-L_0=Q_{\rm cmd}-5R_y/2&Q_{\rm cmd}\\
 &13&L_m/q=Q_m-w_0R_y\quad(m=1,\ldots,4)&Q_1,\ldots,Q_4
\end{array}
\end{equation}
In each row of the table, subtract the known coordinates and divide by the nonzero coefficient. This recovery lets us vary the raw scores and the remaining bounded offsets independently in the full set of log ratios. There are \(10+1+2+12\) active labels on the row side and \(2+6+8+8\) on the column side. Each side has four windows, hence five stationary labels and two types outside the windows, for a total of 32 rows and 31 columns.

Compose the ideal increments from \eqref{eq:ja-small-tag-window-table}. Let \(Y=S_R+\xi\) be the auxiliary score at entry and \(R\) the depth, and use the window number as a subscript for the value immediately afterward. Then
\begin{align*}
 Y_4 &= C+K_0 R+\xi,\\
 C_5 &= C+(r_C-1)(Y_4-K_0R)=r_CC+(r_C-1)\xi,\\
 Y_6 &=Y_4+S_F-K_0R-C_5/r_C+B_0R=S_F+B_0R+\xi/r_C,\\
 S_{F,7}&=S_F+(r_F-1)(Y_6-B_0R)=r_FS_F+(r_F-1)\xi/r_C,\\
 Y_8 &=Y_6+r_RS_R+\kappa b_RR-S_{F,7}/r_F-B_0R\\
     &=r_RS_R+\kappa b_RR+\xi/(r_Cr_F),\\
 S_{R,13}&=S_R+(1-1/r_R)Y_8+\kappa b_RR/r_R.
\end{align*}
The residual after the ideal cycle is
\begin{equation}\label{eq:ja-small-tag-aux-error}
 \xi'=Y_8-S_{R,13}=\xi/(r_Cr_Fr_R),\qquad r_C\ge1,\qquad
 r_F,r_R\ge\kappa4^{-L}>8,
\end{equation}
so the multiplier is less than \(1/64\).

\paragraph{Tracking errors and the halting window.}
In each window, first bound the range of the scores held fixed using the finitely many preceding writes. Next choose \(\sigma\) so that the sign switch occurs in the middle half of the window, and finally choose \(q\) to limit the endpoint displacements. The bound \(1/A\le\sigma/2\) gives an upper bound on the write velocities, and the partial effect of an unsigned read is at most its total effect. Hence we can bound the intermediate normalized scores before choosing the endpoints.
In the actual flow, the score differences between the competing labels at the endpoints and the sign switch differ by a bounded amount from affine differences with speeds \(q,\sigma,q\). Since unselected labels trail by margins proportional to the depth and the other windows are separated, the errors in the operands held fixed are controlled by the errors in earlier windows and the integrals of exponential tails.
Let \(t_*\) be the ideal crossing time and \(\nu>0\) the absolute value of the crossing velocity. If the error in the score difference is bounded by \(c\ge0\), then the probability of the label trailing on the ideal path is at most \(\min(1,e^{c-\nu|t-t_*|})\). Its integral is
\begin{equation}\label{eq:ja-single-switch-integral}
 \int_{\mathbb R}\min(1,e^{c-\nu|t-t_*|})\,dt=\frac{2(c+1)}{\nu},
\end{equation}
so the raw score error on every prefix of a window is \(O(1)\).
Each of the clock score differences in \eqref{eq:ja-small-tag-type-crossings} also crosses zero at a nonzero velocity. Thus the clock error is \(O(1)\) by \eqref{eq:ja-single-switch-integral}. These comparisons hold up to the first possible loss of a margin proportional to the depth. At sufficiently large depth, the bounds rule out that loss.
For a uniformly bounded and integrable velocity perturbation, add its integral to this bounded error and choose the pointwise bound to preserve positive crossing speeds.

Let \(P\) be the matrix in \eqref{eq:ja-small-tag-clock-map}. At actual crossings the deficit vectors satisfy \(z_{n+1}=P^3 z_n+O(1)\). The transverse component at entry and the score residuals are bounded by \(B_{\rm ent}\) from Lemma~\ref{lem:ja-square-core}.
The eigenvalues of \(P^3\) on \(\ker\ell\) have absolute value less than 1, so the geometric sum of the errors in this component is bounded. Hence \(z_n-R_n(u_*,v_*,w_*)^{\mathsf T}=O(1)\), and in every cycle the actual clock differs from the comparison path in the eigendirection by at most \(O(1)\) in raw scores. Consequently
\begin{equation}\label{eq:ja-small-tag-clock-return-error}
 R_{n+1}=\kappa R_n+O(1),\qquad t_{n+1}-t_n=D_0R_n+O(1).
\end{equation}
With relative errors less than \(1/100\), the inequality \(16<MD_0/\kappa<23\) and the geometric series for the cycle times give \(15/M<t_n/R_n<24/M\) for \(n\ge1\).
Let \(Q\) denote any score for the instruction number, the multiplier group, the condition bit, or a translation command. The amount written in one cycle is at most \(C_{\rm cmd} R_n\), and \(R_{n+1}\ge\kappa R_n/2\) for sufficiently large depth.
Thus the normalized residual \(e_n=|Q(t_n)|/R_n\) at each cycle entry satisfies
\begin{equation}\label{eq:ja-small-tag-command-error}
 e_{n+1}\le \frac{2}{\kappa}(e_n+C_{\rm cmd}),
\end{equation}
where \(C_{\rm cmd}\) is a uniform upper bound obtained from the command write velocities and window lengths.
By increasing \(M\) and taking the initial \(e_0\) and the endpoint displacements small, we can keep the values after the increments in windows 1 and 7 within the admissible read bands. If the command \(Q_m\) has error less than \(w_0/32\) after division by the depth \(R_n\), the unselected groups remain inactive in window 13.
We take \(B/R_y\) in window 5 to differ from its designated value \(0\) or \(1\) by less than \(1/16\). In windows 7 and 9, \(Q_{\rm cmd}/R_y\) differs from its ideal value by less than \(1/4\), as does \(G_F/R_x\) in window 8.
\phantomsection\label{par:ja-small-tag-stack-error}For each stack, an ideal push or pop preserves the encoding error weighted by \(4^{\ell_n}\), where \(\ell_n\) is the stack height. In one cycle the additive error with this weight is \(O(4^{\ell_n+L}/R_n)\).
Since \(\ell_n\le |W(w)|+nL\) and \(R_{n+1}>4\cdot4^L R_n\), increasing the depth brings the sum of these errors to at most \(1/400\). Combined with the initial error in \eqref{eq:ja-small-tag-input-errors}, the normalized encoding error stays below the read tolerance \(1/100\).
For the counter, the normalized error in a nonzero translation can be made at most any fixed \(\eta>0\).
One tag step has at most \(\beta+4\) such translations. Repeated transfers contribute zero counter translation throughout. In an append instruction \(r_C=1\), so the preceding normalized error shrinks by the ratio of the old scale to the new scale.
Take \(\eta<1/(800(\beta+5))\) and increase the depth so that the sum of \(O(1/R_n)\) over all cycles is at most \(1/800\). With the initial counter error in \eqref{eq:ja-small-tag-input-errors}, the error then stays below \(1/100\). The auxiliary error also satisfies \(|\xi_{n+1}|\le |\xi_n|/64+C_\xi\) by \eqref{eq:ja-small-tag-aux-error} and the one-cycle additive error bound \(C_\xi\).
We can compute the required \(R_0\) from the input length, and each entry condition is a strict inequality in independent coordinates.

In window 1 of a nonhalting cycle, the halt label \(H\) trails the correct read by a margin proportional to the depth. Outside the window, the exponential clock tails bound the time integral, so \(\int p_H\,dt\le C_H\) over each cycle and each of its prefixes.
In the first halting cycle, set the reference time to \(\tau=t_n+(v_*+3+1/1024)R_n\). The entry shifts by at most \(2^{-20}R_n+O(1)\).
Put \(d_n=t_n+(v_*+3-2^{-20})R_n\). Up to this time the integral of \(p_H\) is bounded by integrating the exponential tail at entry and accounting for the bounded time shift.
We have \(d_n>t_n+8R_n\) and \(\tau-d_n=(2^{-20}+1/1024)R_n<3R_n/2048\), so \(\int_{d_n}^\tau p_H\,dt\le\tau-d_n\).
By \(t_n/R_n<24/M\) and \(v_*<16/3\), we have \(\tau<13R_n\).

The relative time in the processing interval corresponding to the reference time is \(3+1/1024\).
After an additional \(1/8\), it is still before the adjusted right endpoint of window 1, and the entire interval is at positive distance from the left endpoint. Thus \(H\) leads the other read labels in the window and the adjacent stationary labels by a margin proportional to the depth. The first column window is window 5, so the first stationary label wins on that side throughout the same interval.
The endpoints of the type 1 interval are 0 and 16, and on both sides there is also a positive margin over the other types. These margins persist when the two sides advance independently as in \eqref{eq:ja-square-core-release}.
The halt label and the stationary column label leave the nonclock scores unchanged.

\end{proof}

Let \(K\) be a rational upper bound on the absolute values of the old payoffs, and choose
\[
 S\ge \max(16K,64M),\qquad J=D=1024S.
\]
Use row \(H\) as the target row and add only column \(*\).
Column \(*\) receives \(J-S\) against row \(H\) and \(-S\) against every other row. Row \(H\) receives \(D\) against column \(*\), while every other row receives zero against that column. Keep all old payoffs. Then \(e=(H,*)\) is a strict pure Nash equilibrium.

Set \(a=p_H\), \(b=q_*\), and \(\widetilde q_j=q_j/(1-b)\) for \(j\ne *\).
Write \(\bar B(p,\widetilde q)\) for the mean payoff of the old columns. In the interior we have the exact equality
\begin{equation}
 \frac{d}{dt}\log\frac{b}{1-b}=Ja-S-\bar B(p,\widetilde q),
 \qquad |\bar B(p,\widetilde q)|\le K .
 \label{eq:ja-square-column}
\end{equation}
The log ratio of any two old columns \(j,k\) has velocity \((B_{\cdot j}-B_{\cdot k})^{\mathsf T}p\).
For each competing row \(i\ne H\), the log ratio satisfies
\begin{equation}\label{eq:ja-square-target-row}
 \frac{d}{dt}\log\frac{p_H}{p_i}
 =(1-b)\sum_{j\ne *}\widetilde q_j(A_{Hj}-A_{ij})+Db .
\end{equation}

Choose the initial target column log-odds in \((-2SR_0,-SR_0)\). In each cycle, consider the prefix on which \(b\le e^{-R_n}\) holds. We show that this condition persists up to the next section in a nonhalting cycle and up to \(\tau\) in the halting cycle.
On this prefix the perturbation of the score velocities in Lemma~\ref{lem:ja-square-core} is \(O(e^{-R_n})\). The candidate cycle lengths are \(O(R_n)\), so the total over all prefixes is bounded by a constant times
\[
 \sum_{j\ge0}R_j e^{-R_j}
 \le \sum_{j\ge0}2^jR_0 e^{-2^jR_0}.
\]
Increasing \(R_0\) makes the right-hand side effectively small.
For a prefix of a nonhalting cycle, integrate the upper bound \(-7S/10+Ja\) in \eqref{eq:ja-square-column} using \eqref{eq:ja-square-core-exposure}. The positive contribution through cycle \(n\) is at most \(JC_H(n+1)\). Increase the initial depth so that \(JC_H(n+1)<SR_n/(16M)\). For \(n\ge1\), the start time exceeds \(15R_n/M\), so the accumulated negative contribution already exceeds this bound plus \(R_n\). In the first cycle the initial log-odds provide the required margin. The same inequalities apply at each new section with its new depth, so there can be no first violation. The target column mass of a nonhalting orbit tends to zero along the sequence of section times.

On the halting cycle, \eqref{eq:ja-square-core-exposure} gives the same upper bound up to \(d_n\) as on a nonhalting cycle. By \eqref{eq:ja-square-core-halt-exposure}, the positive contribution from \(d_n\) to \(\tau\) is at most \(3SR_n/2\). Since \((7S/10)(d_n-t_n)>(7S/10)8R_n>3SR_n/2\), the margin of suppression at the start of the cycle persists.
The target column log-odds at the reference time are bounded below by \(-17SR_n\). This follows from the initial lower bound \(-2SR_0\), the global velocity lower bound \(-S-K\), and \(\tau<13R_n\).
For \(\tau\le t\le\tau+R_n/8\), take \(s_R=\int_\tau^t(1-b(s))\,ds\) for the row comparison and \(s_C=t-\tau\) for the old column comparison. Both times lie in \eqref{eq:ja-square-core-release}. The term \(Db\) in \eqref{eq:ja-square-target-row} is nonnegative. The integral error \(O(R_ne^{-cR_n})\) from rows other than \(H\) and from the conditional probabilities of old columns other than the first stationary label, together with the bounded entry error, is less than half the score gap. At any proposed first deviation the margin therefore persists, and \(a\ge1/2\) throughout the interval.
The target column log-odds have velocity at least \(500S\), so \(b=1/2\) is reached within \(17R_n/500<R_n/8\).
Once \(a,b\ge1/2\), the velocities of \(\log(a/(1-a))\) and \(\log(b/(1-b))\) are at least \(D/2-K\) and \(J/2-S-K\), respectively. Hence this region is forward invariant and the orbit converges to \(e\).

On the section \(D_{01}=0\) of Lemma~\ref{lem:ja-square-core}, take a point satisfying \eqref{eq:ja-small-tag-input-errors}, the remaining entry inequalities of the lemma, and \(-2SR_0<\log(b/(1-b))<-SR_0\), and flow it backward for a short time.
Search in parallel over closed rational boxes and rational times \(0<t_-<t_+\). For every point in a candidate box, verify \(D_{01}(t_-)<0<D_{01}(t_+)\). Use interval estimates to certify \(\dot D_{01}(t)>0\) and the entry inequalities above for all \(t\in[t_-,t_+]\) (Appendix~\ref{app:ja-reduction}). Because these inequalities are strict for the point obtained by flowing backward, the search yields a closed rational box of positive \(\mu\)-measure.
The resulting box \(C_w\) satisfies \(C_w\subseteq P_e\) if the machine halts on input \(w\) and \(C_w\cap P_e=\varnothing\) otherwise.
By Lemma~\ref{lem:ja-localization}, \(V(A,B,e)\) is noncomputable for this fixed game. The size is \(32\times(31+1)=32\times32\).

\subsection{Synchronized preparation with two temporary strategies}\label{app:square-loader}

We synchronize the increments in log ratios produced by two temporary strategies so that they have a common scale. This sends a set of initial conditions of measure at least \(1-\gamma\) near the specified input. Applying this preparation to the fixed \(32\times32\) game yields a \(33\times33\) family for a prescribed width. We also use it to obtain a family for a prescribed width with a unique equilibrium (Appendix~\ref{app:unique-width}).
Call the game that includes the target and precedes the addition of temporary strategies and padding strategies the existing game.
For each side and each opponent strategy, subtract the reference strategy's payoff from the payoff to every strategy on that side.
Write \(z_R,z_C\) for the log ratios of existing strategies to their reference strategies and \(\mathcal F_R,\mathcal F_C\) for the bounded velocity field of the existing game.
Add one temporary strategy to each side, with physical masses \(x,y\).
If padding strategies are needed, write \(s_R,s_C\) for their total masses.
For an integer \(k\), put
\[
 a_0=k^{-4},\qquad \eta=k^{-6},\qquad J_0=k^6,\qquad \delta_0=k^{-2}.
\]
Fix the input-dependent directions \(v_R,v_C\) and corrections \(w_R,w_C\), and take \(k\) large.
Scale the normalized payoffs between existing strategies by \(\eta\), and use pulse directions \(k v_R+w_R\), \(a_0(kv_C+w_C)\) relative to the reference strategies. Assign these payoffs against the opponent's temporary strategy, with zero in the coordinate of the player's reference strategy.
The temporary column always receives \(-1\). The temporary row receives \(J_0(1-a_0)\) against the temporary column and \(-J_0a_0\) against every other column. Padding strategies always receive \(-1\), and existing strategies receive zero against padding strategies.
The velocities of the log ratios to the reference strategies, for temporary and existing strategies, are then
\begin{align*}
 \left(\log\frac{x}{p_{\mathrm{ref}}}\right)'&=J_0(y-a_0),
 \qquad \left(\log\frac{y}{q_{\mathrm{ref}}}\right)'=-1,\\
 z_R'&=\eta(1-y-s_C)\mathcal F_R(z)+y(kv_R+w_R),\\
 z_C'&=\eta(1-x-s_R)\mathcal F_C(z)+a_0 x(kv_C+w_C).
\end{align*}

In the expanded simplices, consider the set on which all existing, temporary, and padding strategies have initial probabilities at least \(\vartheta>0\). On a side with \(d_s\) strategies, the uniform simplex marginal gives the exclusion probability \(1-(1-\vartheta)^{d_s-1}\le(d_s-1)\vartheta\) for one coordinate. By summing over both sides, we can bound the excluded probability by any prescribed \(\gamma>0\).
Bound the absolute initial log ratios on this set by an integer \(B_{\rm trim}\) and let \(S_0=3^{B_{\rm trim}}\).
Then \(y(t)\le S_0e^{-t}\). For sufficiently large \(k\), the absolute velocities of log ratios of existing columns to the reference column are bounded by \(\eta\|\mathcal F_C\|_\infty+a_0\|kv_C+w_C\|_\infty\le1\). The log ratios of the temporary column and the column padding strategies to the reference column have velocity \(-1\). Thus for \(0\le t\le1\), all column log ratios to the reference column have absolute value at most \(B_{\rm trim}+1\).
If \(d\) is the largest number of strategies on either side of the preparation game, then \(I=\int_0^\infty y(t)\,dt\) satisfies \(c_0\le I\le S_0\), with \(c_0=3^{-2B_{\rm trim}-2}/d\).

Take the observation time \(T=2S_0/a_0\) and the initial-condition-dependent comparison time \(t_*=I/a_0\).
For \(\delta_0t_*\le t\le(1-\delta_0)t_*\) and sufficiently large \(k\), we have
\[
 \int_0^t y(s)\,ds-a_0t\ge\delta_0I-S_0e^{-\delta_0I/a_0}
 \ge\delta_0c_0/2.
\]
The log ratios of the existing rows are bounded above by \(B_{\rm trim}+\eta T\|\mathcal F_R\|_\infty+O(kS_0)\), while the log ratio of the temporary row is bounded below by \(-B_{\rm trim}+J_0\delta_0c_0/2\).
Consequently \(x\ge1-\delta_0\) on this interval. The temporary row satisfies the tail bound
\begin{equation}\label{eq:ja-square-loader-row-tail}
 x(t)\le S_0e^{-J_0a_0(t-t_*)}\qquad(t\ge t_*).
\end{equation}
Integration gives
\[
 \left|a_0\int_0^T x-I\right|\le 3\delta_0S_0+S_0/J_0,
 \qquad
 \left|\int_0^T y-I\right|\le S_0e^{-T}.
\]
Thus \(kI\) is the common scale on both sides, and uniformly
\begin{equation}
 z_s(T)=kIv_s+Iw_s+z_s(0)+E_s,\qquad \|E_s\|_\infty<1
 \quad (s=R,C).
 \label{eq:ja-square-loader}
\end{equation}
Here we use \(\eta T\to0\), \(kS_0e^{-T}\to0\), and \(k(3\delta_0S_0+S_0/J_0)\to0\).

After the observation time we have \(y\le S_0e^{-t}\) and \(s_R,s_C\le dS_0e^{-t}\) for the total padding masses. The mass \(x\) decays as in \eqref{eq:ja-square-loader-row-tail}.
In the time variable \(\widehat t=\eta(t-T)\) of the existing game, the velocity errors are \(O(y+s_C+(k/\eta)y)\) and \(O(x+s_R+(a_0k/\eta)x)\), respectively.
Thus both the uniform velocity error bound and its total integral bound tend to zero as \(k\to\infty\).
For example, the exponent for the temporary row contains \(J_0a_0(T-t_*)\ge J_0S_0\), so the polynomial factors from the time change do not affect this limit.
The temporary column and padding strategies are strictly dominated by their own reference strategies. In the game with the temporary column and padding strategies removed, the temporary row is also strictly dominated by its reference strategy. Hence the Nash set of the expanded game is the embedded Nash set of the existing game.

\paragraph{Application to 33 strategies.}
Let \(v_R,v_C\) be the old log ratios that represent the depth-one eigendirection and the input in \eqref{eq:ja-small-tag-input-placement}. Set \(Y=S_R\) and set \(Q_{\rm cmd},G_F,B,Q_1,\ldots,Q_4\) and all score residuals to zero.
Set the target column score equal to the maximum old column score minus \(3S/2\).
Include in \(w_R\) a component that shifts the initial crossing ratio \(\log(p_{r_1}/p_{r_0})\) a bounded distance into the negative side.
Choose this component using the bounded error in \eqref{eq:ja-square-loader} and \(I\ge c_0\). The opponent's old clock strategies still have a margin proportional to the depth.
Within a bounded time in \(\widehat t\) after preparation, \(\log(p_{r_1}/p_{r_0})\) crosses zero upward at depth \(R_0=kI+O(1)\).
At this section, the score difference between the target column and the highest old column is \(-3SkI/2+O(1)\). The log-sum-exp of the 31 old column scores differs from their maximum by at most \(\log31\). Thus the target column log-odds conditional on existing strategies are \(-3SR_0/2+O(1)\), which lies in \((-2SR_0,-SR_0)\) for sufficiently large \(k\).
The raw score errors from preparation and the bounded time to the section allow us to choose \(B_{\rm ent}\) in Lemma~\ref{lem:ja-square-core} independently of \(k\). The errors in the normalized tape and counter coordinates are \(O(1/(kc_0))\). Increasing \(k\) according to the input length ensures \eqref{eq:ja-small-tag-input-errors} and the depth condition of the lemma.

In time \(\widehat t\), let \(m_R,m_C\) be the total probabilities of the existing strategies on each side and \(a,b\) the target probabilities conditional on existing strategies.
The velocities in the column equation \eqref{eq:ja-square-column} and the row equation \eqref{eq:ja-square-target-row} are multiplied by \(m_R,m_C\), respectively, and acquire a bounded perturbation from the temporary strategies.
The suppression term in \eqref{eq:ja-square-column} and the exposure bounds \eqref{eq:ja-square-core-exposure}, \eqref{eq:ja-square-core-halt-exposure} rule out a first violation of \(b\le e^{-R_n}\).
Let \(\widehat\tau\) be the time after preparation corresponding to the halting reference time \(\tau\) from Lemma~\ref{lem:ja-square-core}. To obtain \(a\ge1/2\) after halting, use the column and row comparison times
\[
 \int_{\widehat\tau}^{\widehat t}m_R(s)\,ds,\qquad
 \int_{\widehat\tau}^{\widehat t}m_C(s)(1-b(s))\,ds
\]
in \eqref{eq:ja-square-core-release}. Both are bounded above by \(\widehat t-\widehat\tau\).
Require \(m_R,m_C>99/100\) and bound the absolute additive perturbation of the conditional target log-odds velocity by \(S/20\) on both sides at each time. The target column log-odds then have velocity at least \(500S\) until \(b=1/2\).
Once \(a,b\ge1/2\), the conditional target log-odds velocities are at least \(m_C(D/2-K)-S/20>0\) on the row side and \(m_R(J/2-S-K)-S/20>0\) on the column side.
Hence the region is forward invariant and both conditional target probabilities tend to 1. The temporary strategy masses tend to zero, so the original orbit converges to \(e\).

For a prescribed width \(\varepsilon\), choose \(2\gamma<1-\varepsilon\). The trimmed region has measure at least \(1-\gamma\), lies in \(P_e\) if the machine halts, and is disjoint from \(P_e\) otherwise. Apply Lemma~\ref{lem:ja-gap}.
There is one added strategy on each side, so the size is \(33\times33\).
The required width determines the trimming parameter \(\gamma\), and the finite tape input determines the encoding interval. Choose \(k\) to bring the entry error in \eqref{eq:ja-square-loader} and the terminal velocity perturbation within the required bounds. This determines the preparation payoffs.

\subsection{A construction with a unique Nash equilibrium}\label{app:unique-fixed}

Index the computational strategies of Appendix~\ref{app:mwu-payoffs} by labels \(a\) containing the logical clock type and the bits. In continuous time, the payoff differences in \eqref{eq:mwu-compiler-ja} give the log-ratio velocities.
Write \(f\in\{0,1\}\) for the stop bit of a computational label and add a release bit \(g\in\{0,1\}\). Against an old strategy of the opponent, add \(g_a(2f_b-1)\) to the payoff of the player's old strategy \(a\). For Type B, also add the loading bit of Appendix~\ref{app:unique-width}.
Write \(W^{(s)}_{ab}\) for the resulting old row and column payoffs, with the player's own action as the first index.
Let \(K\) be a rational upper bound on both sets of values \(|W^{(s)}_{ab}|\).
For Type B, use the same \(K\) as the loading coefficient \(\rho\) of Appendix~\ref{app:unique-width} ranges over \([0,4]\).

For each computational label \(a\), form three old strategies \((a,k)\) by adding a carrier type \(k\in\{0,1,2\}\). With the player's own type as the first index, the carrier matrices are
\[
 C^{(R)}=\begin{pmatrix}0&-2&1\\1&0&-2\\-2&1&0\end{pmatrix},\qquad
 C^{(C)}=\begin{pmatrix}1&0&-d_0\\-d_0&1&0\\0&-d_0&1\end{pmatrix},
 \qquad d_0=917/336.
\]
The payoffs between old strategies are \(W^{(s)}_{ab}+\Lambda C^{(s)}_{kh}\) on each side.
Add one target strategy \(*\) to each side. Against the opponent's target strategy, an old strategy receives \(f_a+g_a\) and the target strategy receives 4. Against an old strategy \((b,h)\) of the opponent, the target payoff is
\begin{equation}\label{eq:ja-unique-target-payoff}
 \Lambda\bar C^{(s)}_h+K+1+D g_b,\qquad
 \bar C^{(s)}_h=\tfrac13\sum_{k=0}^2 C^{(s)}_{kh}.
\end{equation}
We specify the positive rationals \(\Lambda,D\) below. At \(e=(*,*)\), each target payoff is 4 and each old strategy receives at most 2, so \(e\) is strict.

\paragraph{The Nash set.}
In the carrier game, each pure opponent type has a unique best response, and no pure pair consists of mutual best responses. Thus both equilibrium supports contain at least two types.
If the column support is \(\{j,j+1\}\), row \(j+1\) strictly outperforms row \(j\) against both columns. The row support must then be \(\{j+1,j+2\}\), but column \(j+1\) outperforms column \(j\) against both of these rows. This contradicts the column support. All type indices are taken modulo 3.
Conversely, if the row support is \(\{i,i+1\}\), column \(i\) strictly outperforms column \(i-1\) against both rows, ruling out full column support.
It remains to consider full support on both sides. For each circulant matrix, the type payoff differences have rank 2 on the two-dimensional subspace of coordinate sum zero. Indeed, if \(\zeta\) is a nonreal cube root of unity, then the real coefficients in \(a+b\zeta+c\zeta^2\) must satisfy \(a=b=c\) for that expression to vanish, a condition that fails in each row of either circulant matrix. Indifference among all types requires uniform mixing, so the unique carrier Nash equilibrium is the pair of uniform distributions.

In the expanded game, if one side concentrates on its target in an equilibrium, the other side's unique best response is also its target.
For any other Nash candidate, both sides place positive mass on old strategies. Compare an old strategy \((a,k)\) in the support with \((a,k')\).
If \(1-b\) is the opponent's old strategy mass and \(\pi=(\pi_0,\pi_1,\pi_2)\) is the opponent's carrier type marginal conditional on old strategies, the payoff difference is
\begin{equation}\label{eq:ja-carrier-type-difference}
 (1-b)\Lambda\sum_{h=0}^2 \pi_h(C^{(s)}_{kh}-C^{(s)}_{k'h}).
\end{equation}
Thus each type appearing in the support of old strategies is a carrier best response to the opponent's conditional type distribution.
The two conditional carrier type marginals are therefore uniform. Conditional on the opponent using an old strategy, the payoff of an old strategy is at most \(\tfrac\Lambda3\sum_h\bar C^{(s)}_h+K\), and the target payoff is at least \(\tfrac\Lambda3\sum_h\bar C^{(s)}_h+K+1\).
The target also strictly outperforms every old strategy against the opponent's target. Hence support on any old strategy violates the best-response condition and \(e\) is the unique Nash equilibrium, including among mixed equilibria.

\paragraph{Comparison of the computational core and carrier clock.}
The logical clock provides the windows that read the instructions, and the carrier clock keeps the target mass small until release.
As in \eqref{eq:mwu-stop-window-probability}, conditional on each side choosing an old strategy, let \(\omega_R\) and \(\omega_C\) denote the row and column probabilities, respectively, of opening window 3 and carrying the code for the stop instruction.

\begin{lemma}[The two clocks before release]
\label{lem:ja-unique-core}
At logical clock entry, take \(x_1=0\) and let the deficit \(z=(-x_2,-y_1,-y_2)^{\mathsf T}\) lie in a bounded neighborhood of \(R_0v_*\), where \(v_*=(16/7,32/7,1)^{\mathsf T}\). As in Appendix~\ref{app:mwu-clock}, for an input \((s_{\rm in},c_1,c_2)\), take \(U_i/R_0=\theta_i8^{-c_i}\) with \(1/3<\theta_i<1/2\), and \(|S/R_0-s_{\rm in}|<1/32\).
Assume that the initial reference log ratios of the instruction bits and the auxiliary scores have absolute values less than \(R_0/100\) and \(R_0\), respectively, and that the other reference log-ratio residuals are bounded.
Take \(R_0\) sufficiently large, and assume that both \(\sup_t\|\delta v(t)\|_\infty\) and \(\int\|\delta v(t)\|_\infty\,dt\) for the velocity perturbation \(\delta v(t)\) are sufficiently small over the prefix being compared. On the prefix of each cycle where both target masses are at most \(e^{-R_n}\), the instruction is read with the margin in \eqref{eq:mwu-command-margin}, and on return from a nonhalting cycle we obtain the update \eqref{eq:mwu-register-ja} and the error estimate \eqref{eq:mwu-register-relative-error}. In the halting cycle the comparison holds through \(T_n\) in \eqref{eq:ja-unique-stop-time} provided the prefix with these bounds reaches that time.
In each cycle completed in this interval, the logical clock depths satisfy \(2048\le R_{n+1}/R_n\le8192\), and the cycle has length at most \(6000R_n\).
For \(n\ge1\), the physical start times satisfy \(t_n>R_n/2\) and \(R_n\le 2(R_0+t_n)\).
On any prefix of a nonhalting cycle and before window 3 of the halting cycle, the integrals \(\int\omega_R\,dt,\int\omega_C\,dt\) are bounded uniformly over the cycles.
In the halting cycle, the ideal write window starts more than \(3R_n\) after the cycle begins and has length \(R_n/4\).
If the prefix extends to the physical time
\begin{equation}\label{eq:ja-unique-stop-time}
 T_n=t_n+(32/7+17/4)R_n,
\end{equation}
then \(\int_{t_n}^{T_n}\omega_s\,dt\) is at least \(R_n/8\) on each side \(s\).

Fix the computation label at its reference value on each side. Let \(x_i^c,y_i^c\) be the log probability ratios of carrier type \(i\) to carrier type \(0\) for the row and column players, respectively. Set \(z^c=(-x_2^c,-y_1^c,-y_2^c)^{\mathsf T}\). With \(\ell=(13/3,16,1)\), take \(S_{c,0}=\ell z^c/(\ell v_*)\) sufficiently large, \(z^c-S_{c,0}v_*\) bounded, and \(x_1^c\) in a bounded negative interval.
The first carrier section is the upward crossing of \(x_1^c=0\) while column type 0 leads. On a prefix where the target masses are pointwise sufficiently small and each has integral at most 1 in carrier time \(\Lambda t\), the difference between the maximum carrier score and the mean over the three types is at least \(\Lambda t/20000\) on each side.
\end{lemma}

\begin{proof}
\emph{Log ratios of the old strategies.}
Use as reference the old strategy whose computational and carrier types are both 0 and whose bits are all zero.
Measure the carrier scores by log ratios that change only the carrier type. Add the carrier score and the release bit term \(gG\) to the linear part of \eqref{eq:mwu-score-residual}. For Type B also add the loading bit term. Write \(\eta_{a,k}\) for the reference log ratio of old strategy \((a,k)\) minus this linear score.
Between old strategies the payoffs are additive in the computational label and carrier type. Against the opponent's target, the payoff \(f_a+g_a\) appears only in the velocities of the stop and release bit log ratios. Thus each residual has zero derivative.
The differences between the reference log ratios for window endpoints, zero and state tests, and scans and their prescribed linear forms in \eqref{eq:mwu-compiler-ja} are also constant. Against an old opponent strategy, their derivatives agree by definition. Against the target, both derivatives are zero because the forms contain neither the stop nor the release bit.
If temporary strategies are present, the residuals vary by at most a constant times the integral of the resulting velocity perturbation.
The log ratio of two strategies with all other label components held fixed equals the reference score difference \(d\) plus the residual difference \(\eta_1-\eta_0\). If each \(|\eta_{a,k}|\le B\), then \(|\eta_1-\eta_0|\le2B\), so the conditional probability of the lower-scoring choice, whose reference score trails by \(|d|\), is at most \(e^{2B-|d|}\).
Averaging over the marginal distribution of the other components gives the same bound for the marginal probability of the component under consideration.

\emph{The logical clock.}
In continuous time, the derivative of each reference log ratio is the payoff difference obtained by dividing the right side of \eqref{eq:mwu-log-update-ja} or \eqref{eq:mwu-column-log-update} by \(h_k\).
When the opponent's target mass is \(b\), the logical clock and arithmetic velocities due to the old payoffs are multiplied by \(1-b\). Thus the old payoffs on each side run for time \(\int_0^t(1-b(s))\,ds\). We compare both clocks in physical time \(t\) to the path in \eqref{eq:mwu-clock-endpoints}.
Near each individual switch, one side has a leading type with a margin proportional to the depth, and the score difference between the other side's two contenders stays within a bounded distance of an affine function with velocity one.
Indeed, while the leading type and the contenders retain half their margins over the respective lower-scoring types, the velocity error of the switching difference is exponentially small. Its integral stays bounded after adding the integrals of the target masses and the external velocity perturbation. If \(C\) bounds the error in the score difference, the integrated mass of the incorrect contender is bounded by \eqref{eq:ja-single-switch-integral} with \(c=C+2B,\ \nu=1\).
Applying this estimate successively on finitely many intervals bounds the errors in the ideal return time and scores. Choose times before and after the ideal return time at distances exceeding the time error bound. The return difference has opposite signs at these times and crosses zero with positive velocity between them. Any first loss of half the required comparison margins by the later time would have bounded integrated error up to that loss. At sufficient depth the error bound rules out such a loss.

On the kernel of the left eigenvector \(\ell=(13/3,16,1)\), the eigenvalues of \(M_0^3\) from \eqref{eq:mwu-clock-two-flights} have absolute value \(1/64\).
Accumulating bounded one-cycle errors on this subspace leaves the stable component bounded.
Thus the same ideal return gives the cycle length and depth inequalities of \eqref{eq:mwu-clock-ja} in continuous time. In particular, \(t_n\ge5000R_{n-1}>R_n/2\) for \(n\ge1\).
The condition \(b\le e^{-R_n}\) gives an integrated one-cycle error of \(O(R_ne^{-R_n})\). The same comparison applies with an additional sufficiently small uniformly bounded and integrable velocity perturbation.

At the window endpoints and scans, use the absolute crossing velocity of each score difference for \(\nu\) in \eqref{eq:ja-single-switch-integral}.
The instruction bits written in windows 1 and 2 of Appendix~\ref{app:mwu-clock} have margins \(R_n/8\), and each shear has bounded input error.
The ideal window lengths and increments follow directly by time integration. Thus the map in \eqref{eq:mwu-register-ja} and the relative error bound \eqref{eq:mwu-register-relative-error} also hold in continuous time.
The ideal interval of window 3 is \([32/7+4,32/7+17/4]R_n\) measured from the start of the cycle. Outside this window, exponential tails from the endpoints bound \(\omega_R,\omega_C\).
In a nonhalting window 3, use \eqref{eq:mwu-command-margin} for a bit that differs from the halt code to get \(\omega_s\le e^{2B-R_n/8}\). The integral within the window of length \(O(R_n)\) is \(O(R_ne^{-R_n/8})\), so every prefix integral remains uniformly bounded after the tails are included.
In the first halting window, both sides read the halt code correctly instead. The actual window endpoints differ from the ideal ones by bounded times. Thus the integral \(\int_{t_n}^{T_n}\omega_s\,dt\) up to the common physical time \(T_n\) is \(R_n/4-O(1)\ge R_n/8\) on both sides.

\emph{The carrier clock.}
Carrier time is \(\Lambda t\). With the player's own type as the first index, the payoffs in \eqref{eq:mwu-type-payoffs} are \(C^{(R)}=A^c,\ C^{(C)}=(B^c)^{\mathsf T}\). Thus the ideal two-flight map is \(M_0\) in \eqref{eq:mwu-clock-two-flights}. On each leg the dominant type is constant, so the difference between the maximum score and the mean is affine.
At the endpoints in \eqref{eq:mwu-clock-endpoints}, subtract the respective means from the maxima of the carrier scores \((0,x_1^c,x_2^c)\) and \((0,y_1^c,y_2^c)\). The minimum over both sides is \(16S_c/21\) on the row side at \(t=0\), the first entry of the table, where \(S_c\) is the cycle scale.
If the integral of each target mass in carrier time is at most 1, the integrated additional error in the payoff differences is bounded. Small pointwise bounds on target mass and velocity perturbation also preserve the positive return crossing velocity. Hence \eqref{eq:ja-single-switch-integral} applies to the carrier switches as well. At sufficient depth the true maximum score exceeds the mean by at least \(S_c/2\).

Column type 0 leads by a margin proportional to the depth, so time and score changes until the first carrier crossing are bounded.
Each cycle has length at most \(6000S_c\), and the scale grows by a factor of at least 2048. Including the first entry time and the preceding cycles, the carrier time to the end of the current cycle is at most \(10000S_c\). Thus the score gap is at least \(\Lambda t/20000\). Raising the lower bound on the scale gives the same bound during the short initial entry interval.
\end{proof}

\paragraph{Suppression before release and strict capture.}
Let \(b\) be the opponent's target mass, and let \(f_{\rm op}\) and \(g_{\rm op}\) be the probabilities of \(f=1\) and \(g=1\), respectively, conditional on the opponent using an old strategy.
Let \(F\) be the log ratio to the player's reference strategy obtained by changing only the stop bit to 1, and \(G\) the log ratio obtained by changing only the release bit to 1. Writing \(\omega_{\rm op}\) for the opponent's \(\omega_R\) or \(\omega_C\), we have, for \(J_1=2^{17}\),
\begin{equation}\label{eq:ja-unique-flag-speeds}
 \begin{gathered}
 F'=(1-b)(2f_{\rm op}-1+J_1\omega_{\rm op})+b,
 \qquad
 G'=(1-b)(2f_{\rm op}-1)+b .
 \end{gathered}
\end{equation}
Take the initial \(F,G\) on each side in \((-R_0,-R_0/2)\).
For the fixed game, take every entry residual in \((-1,1)\). The residual difference of two strategies that differ only in \(f\) or only in \(g\) then remains less than 2 in absolute value. Thus if the opponent's \(F\le-H_F\), where \(H_F=24\), then \(f_{\rm op}\le e^{2-H_F}<1/8\). If also \(b<1/8\), the common term \(G'\) in \eqref{eq:ja-unique-flag-speeds} is at most \(-1/2\). Everywhere, \(F'\ge-1\) and \(|G'|\le1\).

Write \(r\) for the mixed strategy on either side, \(a_0\) for the reference computation label, and put \(u=\log r_*-\tfrac13\sum_{k=0}^2\log r_{(a_0,k)}\). The carrier payoffs cancel in the derivative of this difference.
Take \(D>4\Lambda\max_{s,k,h}|C^{(s)}_{kh}|+4K+4\). For the fixed game the residual difference bound is 2, so choose \(H_G\) with \(e^{2-H_G}<\min(1/4,1/D)\). While \(G\le-H_G\) on both sides, the release payoff satisfies \(Dg_{\rm op}<1\), giving \(u'\le2K+6\).
Using the carrier scores \(c_k=\log(r_{(a_0,k)}/r_{(a_0,0)})\), bound the target log-odds by
\begin{equation}\label{eq:ja-unique-target-suppression}
 \log\frac{r_*}{1-r_*}\le u-\left(\max_k c_k-\frac13\sum_{k=0}^2c_k\right),
\end{equation}
since \(1-r_*\) is at least \(\max_k r_{(a_0,k)}\).
Choose \(\Lambda/20000>2K+16\) first, and take \(u(0)<-11R_0\).
On a prefix to which Lemma~\ref{lem:ja-unique-core} applies,
\begin{equation}\label{eq:ja-unique-target-cap}
 \log\frac{p_*}{1-p_*}<-11R_0-10t,\qquad
 \log\frac{q_*}{1-q_*}<-11R_0-10t.
\end{equation}

Stop the comparison at the first time either target mass reaches \(e^{-10(R_0+t)}\) or either \(G\) reaches \(-H_G\). For sufficiently large \(R_0\), this stopping condition gives the pointwise bounds on target mass in the lemma and the carrier-time integral bound \(\Lambda e^{-10R_0}/10<1\).
By \eqref{eq:ja-unique-target-cap}, neither target mass can reach the bound while both \(G\le-H_G\). The comparison between the cycle scale and time also yields the target mass bound \(e^{-R_n}\) used in the logical computation.
Before the stop instruction executes in window 3, let \(E_{\rm leak}\) be the upper bound in one cycle for each \(\int\omega_{\rm op}\,dt\). The positive contribution through cycle \(n\) is at most \(J_1E_{\rm leak}(n+1)\).
At sufficient initial depth, this is less than \(R_n/16\) for \(n\ge1\). While both \(F\le-H_F\), we have \(G'\le-1/2\). Since \(t_n>R_n/2\), the change in \(F\) is bounded above by \(-t_n/2+R_n/16<0\). In cycle 0, the initial \(F(0)<-R_0/2\) absorbs the bounded positive contribution.
Hence neither side reaches \(F=-H_F\) before the stop instruction is executed in window 3, and the bound on \(G\) persists.

In the first halting cycle, each \(G\) decreases by at least \(3R_n/2\) in the \(3R_n\) before the write window. Its increase during that window is at most \(R_n/4+O(1)\), so the bounds for the comparison hold through \(T_n\) in \eqref{eq:ja-unique-stop-time}. By that time, the integral of \((1-b)J_1\omega_{\rm op}\) contributes at least \(J_1R_n/16\) to \(F\) on each side.
After accounting for all negative contributions and the initial \(F\), the lower bound \((J_1/16-6004)R_n>H_F\) holds.
\phantomsection\label{par:ja-unique-capture}If \(F\ge H_F\) on both sides, then each \(f_{\rm op}>7/8\), and by \eqref{eq:ja-unique-flag-speeds} this region is invariant. In this region each \(G\) increases at speed at least \(1/2\), so eventually \(G\ge H_G\) on both sides. Then \(g_{\rm op}>3/4\).
From the term \(Dg_{\rm op}\) in \eqref{eq:ja-unique-target-payoff}, conditional on the opponent playing an old strategy, the target payoff exceeds that of every old strategy by at least 1. Against the opponent's target it exceeds every old payoff by at least 2. Thus both target log-odds have derivatives at least 1, and the original orbit converges to \(e\).

For input \(w\) to the fixed universal register machine, use \eqref{eq:mwu-register-relative-error} and finitely many clock and window comparisons to choose an effective lower bound on the entry depth. On the logical section, take an interior point satisfying the entry conditions of Lemma~\ref{lem:ja-unique-core}, with each residual in \((-1,1)\), \(F,G\in(-R_0,-R_0/2)\), and \(u<-11R_0\) on both sides. Flow backward from it for a short time.
Search in parallel over closed rational boxes and rational times \(0<t_-<t_+\).
For all points of a candidate box, verify \(x_1(t_-)<0<x_1(t_+)\). Use interval estimates to certify \(\dot x_1(t)>0\) and the entry inequalities other than the section condition for all \(t\in[t_-,t_+]\) (Appendix~\ref{app:ja-reduction}).
Since the conditions are strict at the point obtained by flowing backward, the search yields a positive-measure box \(C_w\).
If the machine halts, \(C_w\subseteq P_e\). Otherwise \(C_w\cap P_e=\varnothing\).
By Lemma~\ref{lem:ja-localization}, \(V(A,B,e)\) is noncomputable for this fixed game.
Multiplying both payoff matrices by a common positive integer clears their denominators and preserves the Nash set, including pure and mixed equilibria, and the limits of the continuous-time orbits. This gives the fixed finite integer game.

\subsection{A family with a unique Nash equilibrium for a prescribed width}\label{app:unique-width}

In Theorem~\ref{thm:unique}(2), we add a loading state \(s_{\rm load}\) to the same register computation and start both counters at zero, so that the payoffs can specify the machine input. The entry state of the universal computation is \(s_{\rm in}\).
Add a loading bit \(\chi\in\{0,1\}\) to each old row strategy, and let \(Y\) be the log ratio to the reference strategy obtained by changing only this bit to 1.
For a pure row label that opens window 1 and whose state bits encode \(s_{\rm load}\), assign the instruction that increments the first counter by one and returns to \(s_{\rm load}\) if \(\chi=1\). If \(\chi=0\), assign the instruction that preserves both counters and moves to \(s_{\rm in}\).
For each bit \(b\) of this instruction, use \(2b-1\) for the column instruction-bit payoff difference in \eqref{eq:mwu-compiler-ja}. For the other row labels, apply the rules of Appendix~\ref{app:mwu-payoffs}.
With raw logical clock scale \(R_x=(7/256)(3x_1-2x_2)\), if the opponent's old strategy has logical clock type \(j\), set the velocity of \(Y\) to
\[
 -\rho\frac7{256}
 \left[3(A^c_{1j}-A^c_{0j})-2(A^c_{2j}-A^c_{0j})\right].
\]
Add this velocity to the row payoff only when the player's loading bit is 1.
Against the opponent's target, the reference differences for \(Y,R_x\) are both zero, so \(Z=Y+\rho R_x\) is conserved in the system of existing strategies.
Let \(N\) be the integer to be loaded into the first counter. The temporary strategy tails perturb \(Z\) by an integrated error bounded uniformly in \(N\).
For clock multiplier \(\kappa=4096\), require \(\rho\kappa^N=4\). If \(\rho\) is sufficiently small and \(Y/R_0\) at entry is close to \(3/2\), then \(Z\) stays within \(R_0<Z<2R_0\) after entry, even with the error included.
The logical clock satisfies \(R_{n+1}=\kappa R_n+O(1)\). A geometric series bounds the additive errors, giving \(0.9\kappa^nR_0\le R_n\le1.1\kappa^nR_0\) in all cycles.
In the read window, \(R_x=R_n+O(1)\). Thus if \(n<N\), we have \(\rho R_x\le (4.4/\kappa)R_0+O(\rho)<R_0/2\) and \(Y>R_0/2\). At \(n=N\), we have \(\rho R_x\ge3.6R_0-O(\rho)>3R_0\) and \(Y<-R_0\).
All error bounds are uniform over the common entry band.
The read margin is \(R_0/2\), independent of the current depth \(R_n\).
In window 1 of the loading state, if \(B\) bounds the absolute residuals, the conditional probability of the loading bit disagreeing with the sign of \(Y\) is at most \(e^{2B-R_0/2}\). Take the initial depth large independently of the input. The combined conditional probability, including any misread of a required state test bit, is then at most \(1/16\). By the window length \(R_n/4+O(1)\), each instruction bit moves by at least \(7R_n/32-O(1)\) in the correct direction.
Its absolute value before the write is at most \(R_n/16\), so the new margin is at least \(R_n/8\).
Subsequent windows read that bit, and the contribution of misreads in one cycle is bounded.
The counters \(c_i\) start at zero and reach at most \(n\) in \(n\) cycles, so the accumulated error in the encoding coefficient \(8^{c_i}U_i/R\) is bounded by \(O(R_0^{-1}\sum_{n\ge0}(8/2048)^n)\).
After \(N\) increments the machine enters the universal computation with counters \((N,0)\). A lower bound on the depth can be computed independently of the input from the window errors and the geometric series above.

Use the synchronized preparation with temporary strategies from \eqref{eq:ja-square-loader}.
For the linear scores of \(v_R,v_C\), set \(x_1=x_1^c=0\) and \(z=z^c=v_*\) in the two clocks (Lemma~\ref{lem:ja-unique-core}).
At depth one, set \(U_i=5/12\) for zero counters and \(S=s_{\rm load}\) for the state. Take \(Y=3/2,\ F=G=-3/4,\ u=-20\) and set the other basic scores and residuals to zero. This direction is independent of \(N,\rho\).
Use the correction directions \(w_s\) to shift \(x_1\) a bounded distance into the negative side and to keep \(x_1^c\) negative until the logical section. By \(I\ge c_0\) and the bounded initial log errors, both shifts can be chosen in advance as rational numbers.
The actual logical section is crossed within bounded time at depth \(kI+O(1)\).
The bounded error in \eqref{eq:ja-square-loader} and the integral of the temporary strategy velocity errors give an absolute residual bound \(B\) on the comparison interval that is uniform in the input. The residual difference in a pair differing only in \(f\) or only in \(g\) has absolute value at most \(2B\). Choose thresholds with \(e^{2B-H_F}<1/8\) and \(e^{2B-H_G}<\min(1/4,1/D)\).
Increasing the entry depth and making the post-preparation temporary strategy velocity errors and their integrals sufficiently small preserves the clock comparisons until halting, the sign margin of the loading bit, and the estimates for reaching \(F\ge H_F,\ G\ge H_G\) after halting.

After adding one temporary strategy on each side, let \(d\) be twice the larger of the two strategy counts. Use strictly dominated strategies to pad both sides to this size.
To bound \(d\), use the control table of Appendix~\ref{app:ja-column-bound} after prime-power conversion and before division into elementary instructions. It has \(16{,}493\) states. One additional loading state gives \(Q\le16{,}494\).
Counting the four combinations of zero tests, and including the two loading instructions and the default, \(b=17\) instruction bits suffice to distinguish \(4Q+2\) words.
The basic bits consist of the two counters and state, the stop and release bits, the instruction bits, and the row loading bit, for a total of at most \(3+2+b+1=b+6\).
The test bits include both endpoints of windows \(1,\ldots,16\), the zero tests for counters \(1,2\), the \(Q-1\) boundaries between adjacent states, and the scans of windows \(4,\ldots,15\), for a total of at most \(32+2+(Q-1)+12=Q+45\).
Taking all bit combinations and multiplying by the three types of each of the logical and carrier clocks gives at most \(9\cdot2^{Q+b+51}\) old strategies per side.
Adding the target and temporary strategies and doubling gives \(d\le18\cdot2^{16{,}562}+4\).
The temporary column and padding strategies, followed by the temporary row, can be eliminated by dominance as in Appendix~\ref{app:square-loader}. Thus the expanded game also has Nash set \(\{e\}\).
For a prescribed width \(\varepsilon\), choose the trimming probability \(\gamma<(1-\varepsilon)/2\) and the preparation scale \(k\) before encoding the input.
Replace the input integer from Appendix~\ref{app:ja-three-machine} for machine \(a\) and input \(d_{\rm in}\) by \(N=31^\ell 3^{g(a)}5^{d_{\rm in}}\). The primes in \eqref{eq:ja-three-prime-input} exclude 31.
The divisibility tests, multiplications, and divisions operate only on exponents of the primes used. Hence increasing \(\ell\) brings \(N\) above the required lower bound without changing the halting outcome.
Take \(\rho=4\kappa^{-N}\) for this \(N\).
Every point in the trimmed region runs the same input. If the machine halts then \(V\ge1-\gamma\), and otherwise \(V\le\gamma\). By Lemma~\ref{lem:ja-gap}, there is no algorithm that guarantees width \(\varepsilon\) on every input.

\section{Proofs for exponential multiplicative weights}\label{app:ja-mwu}

For Theorem~\ref{thm:update-rules}, we give an algorithm for the two-strategy case and a rational payoff table whose trajectories encode a halting problem. Write \(V_h(A,B,e)\) for the fixed-step basin probability.

\subsection{Log-ratio updates}

The clock and computation below use log ratios. In the interior, update \(k\) satisfies
\begin{align}
 \log\frac{p_i^+}{p_a^+}-\log\frac{p_i}{p_a}
   &=h_k\bigl((Aq)_i-(Aq)_a\bigr),\label{eq:mwu-log-update-ja}\\
 \log\frac{q_j^+}{q_b^+}-\log\frac{q_j}{q_b}
   &=h_k\bigl((B^{\mathsf T}p)_j-(B^{\mathsf T}p)_b\bigr)\label{eq:mwu-column-log-update}
\end{align}
with \(h_k=h\) in the fixed-step case. We use \eqref{eq:ja-box-capture} to certify capture after finitely many updates.

\subsection{Two strategies for each player}\label{app:mwu-binary}

Relabel the strategies so that \(e=(1,1)\). Let \(u=p_1,\ v=q_1,\ x=\log(u/(1-u)),\ y=\log(v/(1-v))\). The payoff differences for the row and column target strategies are \(f(v)=(Aq)_1-(Aq)_0\) and \(g(u)=(B^{\mathsf T}p)_1-(B^{\mathsf T}p)_0\), respectively. The functions \(f,g\) are affine and \(f(1),g(1)>0\). In the interior the update is
\[
 x^+=x+h f(v),\qquad y^+=y+h g(u).
\]

\paragraph{\(f(0)>0\), \(g(0)>0\), or \(f(0)=g(0)=0\).}
If \(f(0)>0\), for example, \(f\) is bounded below by a positive constant on \([0,1]\), so \(x\to+\infty\). Since \(u\to1\), eventually \(g(u)\) is also bounded below by a positive constant, giving \(y\to+\infty\). Hence \(V_h=1\). The case \(g(0)>0\) is symmetric. If \(f(0)=g(0)=0\), both payoff differences are positive in the interior. Then \(u,v\) increase, and each payoff difference is bounded below by its initial value. Thus \(V_h=1\) in this case as well.

\paragraph{Both payoff differences change sign.}
Suppose \(f(0)<0,\ g(0)<0\). Let \(v_*,u_*\) be the respective zeros of \(f,g\) and \(y_*,x_*\) their log-odds. The sets
\[
 Q_+=\{u>u_*,\ v>v_*\},\qquad Q_-=\{u<u_*,\ v<v_*\}
\]
are forward invariant. In either set, the magnitudes of the payoff differences at entry bound the subsequent magnitudes from below. Hence trajectories in \(Q_+\) converge to \(e\), and those in \(Q_-\) converge to \((0,0)\).

On a trajectory that never enters \(Q_+\cup Q_-\), if \(x>x_*\) then \(y\le y_*\) and \(x\) cannot increase. If \(x<x_*\) then \(y\ge y_*\) and \(x\) cannot decrease. A single step crossing \(x_*\) changes \(x\) by at most \(h\max_{v\in[0,1]}|f(v)|\). Thus \(x\) is bounded, and the same argument bounds \(y\).

Since \(f,g\) are strictly increasing, the update preserves the coordinatewise order on log ratios. For two trajectories with the same initial \(y\), the difference between the larger and smaller \(x\) stays at least as large as the initial difference. If both trajectories stay outside \(Q_+\cup Q_-\), the derivative of \(x\mapsto g((1+e^{-x})^{-1})\) is bounded below by a positive constant on their bounded \(x\)-range. Then the difference in \(y\) grows by at least a fixed positive amount on each update, contradicting boundedness. Thus at most one initial point on each fiber of fixed initial \(v\) remains unclassified. By Fubini's theorem these points form a \(\mu\)-null set.

\paragraph{One endpoint payoff difference is zero and the other is negative.}
If \(f(0)<0,\ g(0)=0\), exchange the players, swapping \(f,g\), \(x,y\), and \(u,v\). We may therefore take \(f(0)=0,\ g(0)<0\). Put \(a=f(1)>0\) and let \(u_*\in(0,1)\) be the unique zero of \(g\). Since \(f(v)=av\), \(u\) increases strictly. Once \(u>u_*\), the increments of \(y\) are bounded below by a positive constant, and \(x\) also tends to infinity. Otherwise \(u\uparrow u_\infty\le u_*\) and \(v\downarrow0\), since a positive limit for \(v\) would imply that \(x\) tends to infinity. For a common initial \(v\), order preservation ensures that a positive difference in initial \(x\) cannot decrease. Hence on each fiber at most one initial point has \(u_\infty=u_*\).

Let \(0<s<u_*\) be rational and choose a positive rational \(\lambda\le-g(s)\). A sufficient condition for the current state to lie in \(P_e^c\) is
\begin{equation}\label{eq:mwu-losing-ja}
 x+a e^y(h+1/\lambda)<\log\frac{s}{1-s}.
\end{equation}
Index the current state by \(k=0\). Before the first iterate with \(u\ge s\), we have \(y_k\le y_0-\lambda kh\). Including the update that would first make \(u\ge s\), the increase in \(x\) is at most \(a e^{y_0}h\sum_{k\ge0}e^{-\lambda kh}\). Since \(e^b\ge1+b\), we have \(h/(1-e^{-\lambda h})\le h+1/\lambda\). Thus \eqref{eq:mwu-losing-ja} keeps \(u<s\), and \(v\to0\). Conversely, if \(u_\infty<u_*\), choose a rational \(s\) with \(u_\infty<s<u_*\). Since \(y\to-\infty\), \eqref{eq:mwu-losing-ja} eventually holds.

Enumerate in parallel the preimages of the capture neighborhood and of the open sets certified to lie outside the basin under all finite iterates of the update map. For the latter, use \(Q_-\) if \(f(0),g(0)<0\), and use the regions in \eqref{eq:mwu-losing-ja} over all rational \(s,\lambda\) if exactly one endpoint difference is zero and the other is negative. The two certificates cover all initial points except a null set, so the width \(1-L_+-L_-\) in \eqref{eq:ja-two-sided-enclosure} eventually falls below the prescribed bound.

\subsection{The fixed rational payoff table}\label{app:mwu-payoffs}

For both fixed and variable step sizes, we use the fixed universal two-counter machine obtained by the prime-power conversion of Appendix~\ref{app:ja-three-machine}. The initial counter values encode the input. Number the states \(0,\ldots,Q-1\). An instruction uses the current state and the two zero tests to determine the next state and the two changes \(\delta_j\in\{-1,0,1\}\). An instruction that only tests whether a counter is zero or positive leaves both counters unchanged. The halting state has its own instruction.

Give each player a set of old strategies and a target strategy. An old strategy consists of a clock type \(0,1,2\) and a choice of all the bits defined below. With \(d=917/336\), the type-dependent payoffs are
\begin{equation}\label{eq:mwu-type-payoffs}
 A^c=\begin{pmatrix}0&-2&1\\1&0&-2\\-2&1&0\end{pmatrix},
  \qquad B^c=\begin{pmatrix}1&-d&0\\0&1&-d\\-d&0&1\end{pmatrix}.
\end{equation}
Use type 0 with all bits zero as the reference strategy for each player. The log ratios obtained by changing only the type are \(x_1,x_2\) for the row player and \(y_1,y_2\) for the column player, with \(x_0=y_0=0\). A basic score is the log ratio to the reference of the type-0 strategy with only the corresponding basic bit set. Use \(U_1,U_2,S\) for the row player and \(\widehat U_1,\widehat U_2,\widehat S\) for the column player. Both have command-bit scores and a stop score, \(F_p,F_q\), respectively. Assign distinct binary words to the machine instructions, the stop instruction, and the default instruction.

Assign each test bit a rational linear form \(D=c_D\cdot z+a_D\cdot X\), where \(z\) is the pair of reference log ratios for the types on that side and \(X\) is the vector of basic scores. Fix a pure old strategy of the opponent and let \(c\) be the vector of payoff differences for each type against the reference type. Let \(f\) be the vector of basic-bit payoff differences specified below. In one update, \(z,X\) change by \(h_kc,h_kf\), respectively. If the player's strategy has basic bits \(\alpha_\ell\in\{0,1\}\) and test bits \(\alpha_D\in\{0,1\}\), set its payoff to
\begin{equation}\label{eq:mwu-compiler-ja}
 \text{type payoff}+\sum_\ell\alpha_\ell f_\ell+
   \sum_D\alpha_D(c_D\cdot c+a_D\cdot f).
\end{equation}
Use this rule for both players. An old strategy earns zero against the opponent's target.

The clock uses the rational linear forms
\[
 R_x=\frac7{256}(3x_1-2x_2),\quad
 T_x=\frac12(x_1-\tfrac{32}{7}R_x),\qquad
 R_y=-\frac{21}{283}(y_2+dy_1),\quad T_y=y_1.
\]
For \(1\le j\le16\), set \(a_j=3+(j-1)/2,\ b_j=a_j+1/4\). An old strategy on side \(v\in\{x,y\}\) opens window \(j\) if it has type \(1\), its test bit for \(T_v-a_jR_v\) is 1, and its test bit for \(T_v-b_jR_v\) is 0. For the row player, read counter \(i\) as zero if the bit for \(U_i-R_x/6\) is 1. Read state \(r\) when the state test bits for \(S-(s+1/2)R_x\) (\(0\le s\le Q-2\)), in index order, form the word \(1^r0^{Q-1-r}\).

State words of any other form, undefined transitions, and unassigned command words all give the nonhalting default instruction. For this instruction, \(\delta_1=\delta_2=0\) and \(s'-s=0\). From window 4 onward the stop word uses these same coefficients.

For each component of \(f\), the rules below specify the contribution from the opponent's type and bits. Add contributions when multiple rules apply and put zero in any component with no contribution.
\begin{enumerate}
 \item In the row player's first window, use the state and zero-test bits to choose the instruction and write it to the column player's command bits. The payoff difference for a bit written as \(b\) is \(2b-1\). In the second window, decode the column player's command word and write the resulting instruction to the row player by the same rule.
 \item\label{item:mwu-shear-rule} In windows 4 through 15, apply four shears per pair, in order, to \((U_1,\widehat U_1),(U_2,\widehat U_2),(S,\widehat S)\). For a pair \((X,Y)\), let \(E_X(t)\) add \(tY\) to \(X\), and let \(E_Y(t)\) add \(tX\) to \(Y\). In time order the shears are
 \[
 E_Y(-g),\quad E_X(g^{-1}-1),\quad E_Y(1),\quad E_X(g-1).
 \]
 Use \(g=\kappa8^{-\delta_i}\) for counter \(i\) and \(g=\kappa=4096\) for the state. Here \(\delta_i\) is the change specified by the sender's command bits, and the command and window determine the shear coefficient \(t\). Give the sender in window \(j\) a test bit for \(Z+s_0(T_v-(a_j+b_j)R_v/2)\), where \(Z\) is its basic score and \(s_0>0\) is a common rational constant. When the window is open and this bit is \(b\), give the recipient's basic score a payoff difference of \((s_0t/2)(2b-1)\).
 \item In the column player's sixteenth window, decode the column strategy's command bits to obtain \(s\to s'\) and give the row player's \(S\) a payoff difference of \(4\kappa(s'-s)\).
 \item If the opponent's stop bit is \(b\), always give the player's stop score a payoff difference of \(2b-1\). If the opponent opens window 3 and carries the stop word, add \(J=2^{17}\).
\end{enumerate}
Over all instructions and all partial products of the four shears, let \(B_0\) be \(Q+1\) times the maximum row-sum norm. Set \(s_0=16(B_0+1)\).

For each pure strategy of the opponent, \eqref{eq:mwu-compiler-ja} requires only finitely many rational operations. Take a rational upper bound \(K\ge1\) on the absolute values of all payoffs between old strategies. The target strategy earns \(D_+=4K\) against the opponent's target or an old strategy with stop bit one, and \(-D_-=-2^{20}K\) against an old strategy with stop bit zero. Thus the target profile \(e\) is a strict pure Nash equilibrium.

By the update equations \eqref{eq:mwu-log-update-ja} and \eqref{eq:mwu-column-log-update} and the payoffs in \eqref{eq:mwu-compiler-ja}, the log ratio to the reference of an old strategy with type \(i\) and bits \(\alpha\) is
\begin{equation}\label{eq:mwu-score-residual}
 z_i+\sum_\ell\alpha_\ell X_\ell+\sum_D\alpha_DD+\eta_{i,\alpha},
\end{equation}
where \(z_i=x_i\) or \(y_i\). The residual \(\eta_{i,\alpha}\) is the difference from the linear part. It is zero for the strategies defining the reference coordinates and invariant under the update for all other strategies. If the opponent plays its target with probability \(b\), the increment of the log ratio between old strategies is \(h_k(1-b)\) times the expected payoff difference conditional on the opponent playing an old strategy.

Take the free residuals in \((-1,1)\). By \eqref{eq:mwu-score-residual}, the probability ratio of two types \(i,i'\) with the same bits is \(e^{z_i-z_{i'}}\) times a factor in \([e^{-2},e^2]\). Comparing two strategies that differ only in the test bit for \(D\), we find that, conditional on the other bits, the probability that this bit differs from \(\mathbf1_{\{D>0\}}\) is at most \(\min(1,e^{2-|D|})\).

\subsection{The clock and instructions in cumulative time}\label{app:mwu-clock}

Suppose \(0<h_k\le1\), \(\sum_k h_k=\infty\), and write \(\tau_k=\sum_{j<k}h_j\) for the cumulative time just before update \(k\). The \(O(1)\) bounds below can be computed from the fixed payoff table and are uniform in \(R\), the round index, and the step-size sequence.

Consider a piecewise-linear clock using only the type with the largest reference log ratio on each side. On the section \(x_1=0\) where row type \(1\) overtakes type \(0\) while column type \(0\) is ahead, put \(z=(-x_2,-y_1,-y_2)^{\mathsf T}\). Write \((u,v,w)\) for the deficits on a cyclically relabeled section. The next two intervals have lengths \(v,u+3v\). Integrating the payoff differences from \eqref{eq:mwu-type-payoffs} and relabeling gives the map on deficits
\begin{equation}\label{eq:mwu-clock-two-flights}
 M=M_0=\begin{pmatrix}
 2&7&0\\179/48&167/12&1\\1&3&0
 \end{pmatrix}.
\end{equation}
The map for one round is \(M^3\). For the eigenvalue \(16\) of \(M\), take the right and left eigenvectors
\[
 v_*=(16/7,32/7,1)^{\mathsf T},\qquad \ell=(13/3,16,1),
\]
and put \(R=\ell z/(\ell v_*)\). The other two eigenvalues of \(M\) are the roots of \(48s^2+4s+3=0\), so their cubes have modulus \(1/64\).

The switching times for a round starting at \(z=v_*\) are given below. The type pair lists the row and column types immediately after the switch.
\begin{equation}\label{eq:mwu-clock-endpoints}
\begin{array}{c|r|rrrr}
\text{Types}&\text{Time}&x_1&x_2&y_1&y_2\\ \hline
(1,0)&0&0&-16/7&-32/7&-1\\
(1,1)&32/7&32/7&-80/7&0&-283/21\\
(2,1)&144/7&256/7&256/7&16&-400/7\\
(2,2)&656/7&1280/7&256&4528/21&4528/21\\
(0,2)&2448/7&-4096/7&0&6400/7&8192/7\\
(0,0)&1520&-4096&-8192/7&-72448/21&0\\
(1,0)&5616&0&-65536/7&-131072/7&-4096
\end{array}
\end{equation}
Split the round at the six midpoints between successive times in \eqref{eq:mwu-clock-endpoints}, and extend the final pair \((1,0)\) to time \(5716\). The resulting seven intervals \(\mathcal I_r\) contain one switch apiece, from the initial section through the return. On \(\mathcal I_r\), write \(\chi_i(t)\) for the scores of the side whose type stays at \(u_r\). Write \(\psi_i(t)\) for the scores of the side that switches from \(i_r^-\) to \(i_r^+\), put \(C_r=\{i_r^-,i_r^+\}\), and let \(v_r\) be its third type. The type pair just before the first switch is \((0,0)\). The index \(i\) runs over \(0,1,2\). Interpolation in \eqref{eq:mwu-clock-endpoints} gives
\begin{equation}\label{eq:mwu-clock-gap-minima}
 \min_{t\in\partial\mathcal I_r}
 \min\left\{\min_{i\ne u_r}\bigl(\chi_{u_r}(t)-\chi_i(t)\bigr),
             \ \min_{i\in C_r}\bigl(\psi_i(t)-\psi_{v_r}(t)\bigr)\right\}
 \quad(r=1,\ldots,7)
\end{equation}
equal to \(1,16/7,8,256/7,128,4096/7,2048\), respectively. At the switch, the four differences are also at least this large. Thus the same lower bound holds on each linear interval. The difference \(\psi_{i_r^+}-\psi_{i_r^-}\) crosses zero with slope \(+1\).

The switching times and interval endpoints are rational affine functions of the initial deficits. We can therefore take a rational \(\eta_{\rm c}>0\) sufficiently small that, when \(\|z/R-v_*\|_\infty<\eta_{\rm c}\), the four differences in \eqref{eq:mwu-clock-gap-minima} are at least \(\rho R\) for some rational \(\rho>0\), and the time to the extended endpoint is at most \(6000R\). Move each ideal interval endpoint to the first node at or after its time. This moves it by at most 1.

For a function \(F\) of bounded variation, bound its difference from its left-endpoint value on each interval by its variation there. This yields
\begin{equation}\label{eq:mwu-variable-variation}
 \left\|\sum_{k=a}^{b-1}h_k F(\tau_k)-\int_{\tau_a}^{\tau_b}F(t)\,dt\right\|
 \le \sum_{k=a}^{b-1} h_k\operatorname{Var}_{[\tau_k,\tau_{k+1}]}F
 \le \operatorname{Var}_{[\tau_a,\tau_b]}F .
\end{equation}
Suppose the ideal score difference at a switch or test is \(s(t-t_0)\), with \(s\ne0\), and the error in that difference is at most \(C\). At a switch, condition on the two candidate types and consider the probability of choosing the type with the lower ideal score. At a test, fix the other bits and consider the probability that the test bit disagrees with the ideal sign. By \eqref{eq:mwu-score-residual}, each probability is at most \(\min(1,\exp(C+2-|s||t-t_0|))\). This bound has integral \(2(C+3)/|s|\) and total variation 2. By \eqref{eq:mwu-variable-variation}, the sum of the mismatch probabilities weighted by \(h_k\) over any prefix is at most
\begin{equation}\label{eq:mwu-switch-sum}
 \frac{2(C+3)}{|s|}+2.
\end{equation}

An actual round starts at \(0\le x_1\le2\), and we compare it with the ideal clock starting at \(x_1=0\). We estimate an update from a node at which both target probabilities are at most \(e^{-R}\) and the score error is at most \(\rho R/4\). The third type on the switching side, both nonleading types on the other side, and both target strategies have exponentially small probabilities. Thus the actual score of the incoming type minus that of the outgoing type increases by \(h_k(1+O(e^{-cR}))\). The comparison lasts at most \(6000R+1\), so for sufficiently large \(R\) the sum of the exponential errors weighted by \(h_k\) is at most 1. If the entry score error for the comparison interval is \(E\), the error in the difference between the two candidate scores is at most \(2E+1\). We use \eqref{eq:mwu-switch-sum} for the error from mixing the two candidates and \eqref{eq:mwu-variable-variation} for the left-endpoint sum of the ideal velocities. With \(L_c\ge1\) an upper bound on all clock payoff differences, the error at an arrival node in the comparison interval is at most
\begin{equation}\label{eq:mwu-clock-step-error}
 E+4L_c\bigl(2(2E+4)+4\bigr)+12L_c .
\end{equation}
The last term includes rounding the ideal interval endpoints to nodes and integrating the piecewise-constant velocities. The estimate \eqref{eq:mwu-clock-step-error} uses only the hypotheses at the nodes before the updates, so it holds through the first arrival node at which the error or target-probability bound might fail. Starting at \(E=2\), form the seven successive bounds and take \(R\) large enough that each is less than \(\rho R/4\). Then the error bound cannot fail first.

At the ideal return time, column type \(0\) is strictly ahead of the other types, and \(x_1\) crosses zero at speed 1. The bounded error in \eqref{eq:mwu-clock-step-error} gives nodes at bounded times before and after the ideal return with opposite signs of \(x_1\). The next round starts at the first node \(k\) between them for which \(x_1\ge0\). The preceding update increases \(x_1\) by at most \(2h_{k-1}\le2\), so again \(0\le x_1\le2\). Consequently,
\[
 z^+=M^3z+O(1),\qquad R^+=\kappa R+O(1).
\]
In a rational basis, search for a power of \(M^3|_{\ker\ell}\) with row-sum norm less than \(1/2\). Grouping the additive terms over that many rounds gives \(\|z-Rv_*\|_\infty=O(1)\) from the initial condition \(\|z-Rv_*\|_\infty<1\). Thus in the rounds tracked by the comparison,
\begin{equation}\label{eq:mwu-clock-ja}
 2048R_n\le R_{n+1}\le8192R_n,\qquad
 5000R_n\le t_{n+1}-t_n\le6000R_n,
\end{equation}
where \(t_n\) is the cumulative time at the start node of round \(n\). Since \(\|z-Rv_*\|_\infty=O(1)\) on the section and switching times are affine, we may start each round's ideal clock at \(Rv_*\).

\paragraph*{Effective duration of a window}
Let \(t\) be the time within a round of the ideal clock. While the type pair is \((1,1)\), for \(32R/7\le t\le144R/7\), we have \((R_x,T_x)=(R_y,T_y)=(R,t-32R/7)\). Outside this interval, type 1 leads in the ideal system for the row player at the beginning of the round and after the return, and for the column player immediately after the interval, as in \eqref{eq:mwu-clock-endpoints}. Outside those portions and neighborhoods of the switches, the actual mass of type 1 for either sender, conditional on old strategies, is exponentially small. Immediately before the interval, the endpoints of the row pair \((R_x,T_x)\) are \((R/8,-2R/7),(R,0)\), and the column coordinates satisfy \(R_y=R,T_y\le0\). Thus \(T_v-a_j R_v<0\) for both sides. Immediately after it, the endpoints of the column pair \((R_y,T_y)\) are \((R,16R),(-1253R/21,4528R/21)\), and the row coordinates satisfy \(R_x=R,T_x\ge16R\). Thus \(T_v-b_jR_v>0\) for both sides. At the return, the row pair is \((R_x,T_x)=(512R,-8192R/7)\), so \(T_x-a_jR_x<0\).

At update \(k\), let \(W_{j,k}\) be the probability, conditional on the sender playing an old strategy, that it opens window \(j\). In cumulative time the ideal window \(I_j\) is \([t_n+32R/7+a_jR,\ t_n+32R/7+b_jR]\). Define the end node of window 3 by \(k_3(n)=\min\{k:\tau_k\ge\sup I_3\}\). Let \(\mathcal K_n\) consist of the updates in the prefix of round \(n\) used for the comparison. Applying \eqref{eq:mwu-switch-sum} at both window endpoints and adding the exponential errors at nodes away from the window gives
\begin{equation}\label{eq:mwu-window-mismatch}
 \sum_{k\in\mathcal K_n} h_k\left|W_{j,k}-\mathbf1_{I_j}(\tau_k)\right|=O(1).
\end{equation}
Outside the window, either the probability of type 1 or the probability of a wrong test is exponentially small. At the window boundaries the test score crosses zero with slope 1. The ideal window indicator has total variation at most 2, so \eqref{eq:mwu-variable-variation} bounds the difference between its left-endpoint sum and its integral. Multiplying by the probability of an old strategy adds an error \(O(Re^{-R})\). Thus the effective duration over a full window is \(R/4+O(1)\).

\paragraph*{Reading commands and updating the registers}
Take the initial absolute values of the command-bit log ratios to be less than \(R_0/100\). Just before the command is written in round \(n\), their absolute values, including writes outside the window by \eqref{eq:mwu-window-mismatch}, are bounded by
\[
 R_0/100+\tfrac14\sum_{j<n}R_j+C(n+1)<R_n/16.
\]
The constant \(C\) comes from the window error bound, and the last inequality follows from \eqref{eq:mwu-clock-ja} for sufficiently large \(R_0\). If the row player's state and zero tests have score gaps proportional to depth, the probability of reading a wrong bit is exponentially small. Writing the command to the column player in window 1 and copying it to the row player in window 2 advances each player's command scores in the direction of the correct signs by \(R/4-O(1)\). Subsequent writes outside the writing windows contribute a bounded total increment in absolute value. Thus each command bit read from window 3 onward, with correct sign \(\varsigma\in\{-1,1\}\) and score \(X_\ell\), retains the margin
\begin{equation}\label{eq:mwu-command-margin}
 \varsigma X_\ell\ge R/8 .
\end{equation}

Let \(Z\) be the ideal score held fixed during a shear window, and let \(\lambda\) be the shear coefficient specified by the command. The row-sum norms of the partial products and the choice of \(s_0\) give \(|Z|<s_0R/16\). The test score vanishes in the middle half of the window, and the integral of its sign over the window is \(2Z/s_0\). At the rate \((s_0\lambda/2)(2b-1)\) from payoff rule~\ref{item:mwu-shear-rule}, the ideal increment is \(\lambda Z\).

The actual score differs from \(Z\) because of endpoint errors of earlier shears and increments to the sender from other windows. The latter are \(O(1)\) by \eqref{eq:mwu-window-mismatch}. Apply \eqref{eq:mwu-switch-sum} to the test of slope \(s_0\) and \eqref{eq:mwu-variable-variation} to the ideal sign pulse, whose total variation is at most 4. The errors in effective duration and quadrature are \(O(1)\). By \eqref{eq:mwu-command-margin} the probability of misreading any command bit is \(O(e^{-cR})\), so its contribution to the increment error in one round is \(O(Re^{-cR})\). Combining the shear product \(\operatorname{diag}(g,g^{-1})\) with the effective duration \(R/4+O(1)\) of window 16 gives the return map on a nonhalting round, with \(\delta_i\) and \(s'\) taken from the intended command:
\begin{equation}\label{eq:mwu-register-ja}
 U_i^+=\kappa8^{-\delta_i}U_i+O(1),\qquad
 S^+=\kappa S+\kappa(s'-s)R+O(1).
\end{equation}
Each of the three auxiliary scores contracts by a factor at most \(1/512\), with a bounded additive error.

Let the input specify initial counter values \(c_i\) and initial state \(s_{\rm in}\). Take \(U_i/R_0\) initially equal to \(\theta_i8^{-c_i}\) with \(1/3<\theta_i<1/2\), and take \(|S/R_0-s_{\rm in}|<1/32\) and each auxiliary score less than \(R_0\) in absolute value. Over correctly tracked nonhalting rounds, let \(U_i^*\) be the value obtained by omitting the additive errors in \eqref{eq:mwu-register-ja}. Let \(C_U,C_R\) bound the respective one-round additive errors. Dividing by the products of the multipliers and summing the geometric series gives
\begin{equation}\label{eq:mwu-register-relative-error}
 \left|\frac{U_i}{U_i^*}-1\right|\le\frac{C_U}{511U_i(0)},\qquad
 \left|\frac{R_n}{\kappa^nR_0}-1\right|\le\frac{C_R}{(\kappa-1)R_0}.
\end{equation}
The first denominator uses that each multiplier is at least 512. If both errors are less than \(1/10\), then a zero counter gives \(U_i/R_n>(9/11)/3>1/6\), and a positive counter gives \(U_i/R_n<(11/9)/16<1/6\). For a state transition \(s\to s'\), we have \(S^+-s'R^+=\kappa(S-sR)+O(1)\). The same argument keeps \(|S/R-s|<1/8\) in each round. The contraction of auxiliary scores and growth of \(R_n\) keep their absolute values below \(R_n\). This gives the margins for the zero and state tests in the first window of the next round. We use this induction on prefixes where both target probabilities are at most \(e^{-R_n}\), up to node \(k_3(n)\) of the first halting round.

\subsection{Target suppression and capture after halting}\label{app:mwu-terminal}

We show that the bound \(e^{-R_n}\) on both target probabilities persists throughout the comparison and that both probabilities tend to one after a halt. Let \(a,b\) be the target probabilities of the player and the opponent, respectively. For the player, put \(L=\log(a/(1-a))\), the log-odds of the target against all old strategies together. Write \(\bar p_i\) for the player's probabilities conditional on old strategies and \(g_i\) for their expected payoffs. Old strategies earn zero against the opponent's target, so \(|g_i|\le(1-b)K\). Let \(\xi_k\) be a pure strategy drawn from the opponent's mixture just before update \(k\), and let \(\mathcal O\) be the set of old strategies. Let \(\mathcal W_3\) consist of the old strategies that open window 3 and \(\mathcal H\) of the old strategies that carry the stop word. Write
\begin{equation}\label{eq:mwu-stop-window-probability}
 f=\Pr(\text{the stop bit of }\xi_k\text{ is 1}\mid\xi_k\in\mathcal O),\qquad
 W_k=\Pr(\xi_k\in\mathcal W_3\cap\mathcal H\mid\xi_k\in\mathcal O).
\end{equation}
The increments in the target log-odds and the stop score are
\begin{align*}
 \frac{\Delta L}{h_k}&=(1-b)((D_++D_-)f-D_-)+D_+b
           -\frac1{h_k}\log\sum_{i\text{ old}}\bar p_i e^{h_k g_i},\\
 \Delta F&=h_k(1-b)(2f-1+JW_k).
\end{align*}
The logarithmic term divided by \(h_k\) lies between \(\min_i g_i\) and \(\max_i g_i\).

Let \(F_{\rm op}\) be the opponent's stop score. If \(F_{\rm op}\le-24\) then \(f\le e^{-22}\), and if \(F_{\rm op}\ge24\) then \(1-f\le e^{-22}\). Since \(e^{-22}<\min(1/4,K/(D_++D_-))\), the increments satisfy
\begin{equation}\label{eq:mwu-terminal-target-bounds}
 \begin{array}{ll}
 \Delta L/h_k\le5K & \text{always},\\
 \Delta L/h_k\le-D_-/4 & (F_{\rm op}\le-24,\ b\le1/4),\\
 \Delta L/h_k\ge2K & (F_{\rm op}\ge24).
 \end{array}
\end{equation}
The second line follows from \(f\le1/4\) and \(1-b\ge3/4\). For the third line, use that the target's expected payoff conditional on an old opponent strategy is at least \(D_+-K\), and that the logarithm divided by \(h_k\) is at most \((1-b)K\).

On any prefix of a nonhalting round, \(\sum_k h_kW_k\le E_W\) for a uniform constant \(E_W\). Outside window 3 use \eqref{eq:mwu-window-mismatch}, and inside it apply \eqref{eq:mwu-command-margin} to a command bit that differs from the stop word. In the first halting round, the same estimates give \(R/4-O(1)\ge R/8\) on each side for the sum \(\sum_k h_kW_k\) over updates in that round with \(k<k_3(n)\). Neither estimate depends on the value of the stop score.

Take the initial stop score \(F\) and target log-odds \(L\) on each side to satisfy
\begin{equation}\label{eq:mwu-terminal-entry}
 -R_0<F<-R_0/2,\qquad L<-40000KR_0 .
\end{equation}
If the completed rounds satisfy \eqref{eq:mwu-clock-ja}, then for \(n\ge1\),
\[
 R_n/2<t_n<3R_n.
\]
The lower bound follows from the length of the preceding round, and the upper bound from the geometric sum of the upper bounds on the lengths. If before each update up to the start of round \(n\) both stop scores satisfy \(F\le-24\) and both target probabilities are at most \(1/4\), summing \eqref{eq:mwu-terminal-target-bounds} gives \(L(t_n)\le L(0)-D_-t_n/4<-D_-R_n/8\) on each side.

Consider the first arrival node at which either target probability exceeds \(e^{-R_n}\) or, on a nonhalting round, either stop score exceeds \(-24\). If this node is more than \(6000R_n+1\) after the start of the round, the round has already returned by \eqref{eq:mwu-clock-ja}.

For the target probabilities, sum the unconditional bound \(5K\) in \eqref{eq:mwu-terminal-target-bounds} up to the candidate node. Starting from the initial value or the bound \(-D_-R_n/8\), both \(L\) remain less than \(-R_n\), which rules out a violation.

For the stop scores, before every update leading to the candidate node we have \(F_{\rm op}\le-24\) and \(b\le1/4\), so the increment is at most \(h_k(-3/8+JW_k)\). Thus at candidate time \(t\) the score is at most
\[
 -R_0/2-(3/8)t+JE_W(n+1).
\]
Since \(R_n\ge2048^nR_0\), we can increase the initial scale to ensure
\begin{equation}\label{eq:mwu-terminal-leak-cutoff}
 JE_W(n+1)\le R_n/16.
\end{equation}
In the first round the upper bound on the stop score is less than \(-24\). In later rounds, \(t\ge t_n>R_n/2\) gives the upper bound \(-R_n/8\le-24\). For either kind of candidate, the estimate uses only the nodes preceding its arrival update. Thus if the computation does not halt, correctly tracked rounds continue and both target probabilities tend to zero.

In the first halting round, the unconditional bound \(5K\) in \eqref{eq:mwu-terminal-target-bounds} again keeps both target probabilities at most \(e^{-R_n}\) up to node \(k_3(n)\). On the updates leading to this node, \(1-b\ge1/2\) on both sides. Thus at that node both stop scores are bounded below by
\[
 -R_0-6003R_n-1+JR_n/16>24.
\]
Once \(F\ge24\) on both sides, each player's opponent has conditional stop-bit probability \(f\ge1-e^{-22}>1/2\). Thus both stop scores increase and the condition persists. By \eqref{eq:mwu-terminal-target-bounds}, both target log-odds increase by at least \(2Kh_k\) on every update. Since \(\sum_k h_k=\infty\), the trajectory converges to \(e\).

\subsection{Positive-measure input boxes and the fixed-step reduction}\label{app:mwu-launch}

For each input choose \(R_0\) large enough for \eqref{eq:mwu-clock-step-error}, \eqref{eq:mwu-register-relative-error}, and \eqref{eq:mwu-terminal-leak-cutoff}, and so that \(U_i(0)=\theta_i8^{-c_i}R_0\) exceeds its required lower bound. We can bound the exponential error by \(Re^{-cR}\le2/(c^2R)\).

For the starting state \(s_{\rm in}\) of input \(w\), take \(z=R_0v_*\), \(x_1=1/4\), \(\theta_i=5/12\), and \(S=s_{\rm in}R_0\). Set the command scores, auxiliary scores, and free residuals to zero. On both sides take the stop score to be \(-3R_0/4\) and the target log-odds \(L\) to be \(-50000KR_0\). This gives a computable interior point satisfying the strict entry conditions, including \eqref{eq:mwu-terminal-entry}. Interval bounds for exponentials and logarithms yield a closed rational box \(C_w\) of positive measure around this point on which the same conditions hold.

If the machine halts on input \(w\), \(C_w\) lies in the basin, and otherwise \(C_w\) is disjoint from it. For \(h_k=1\), Lemma~\ref{lem:ja-localization} gives noncomputability of \(V_1\). For a fixed positive rational step size \(h\), dividing both payoff matrices by \(h\) gives the unit-step update. The positive rescaling preserves strictness of \(e\).

\subsection{Variable step sizes and payoff normalization}\label{app:mwu-variable-step}

Divide both payoff matrices by a rational \(D\ge1\) so that all payoffs lie in \([-1,1]\). An update with \(h_k\) in this game is the same as an update with \(h_k/D\) in the original game. Fix a computable sequence with \(0<h_k\le1\) and \(\sum_k h_k=\infty\). The sequence \(h_k/D\) satisfies the same conditions. The tracking estimates in Appendix~\ref{app:mwu-clock} and the terminal comparison in Appendix~\ref{app:mwu-terminal} give the same halting and nonhalting basin relations for the box \(C_w\) of Appendix~\ref{app:mwu-launch} under the sequence \(h_k/D\). Applying the finite-update capture certificate \eqref{eq:ja-box-capture} and Lemma~\ref{lem:ja-localization} gives Theorem~\ref{thm:update-rules}(2).

\section{Reproducing the finite checks}\label{app:ja-verification}

Verification code is available at
\href{https://github.com/anmo-fish/replicator-basin-verification}{\nolinkurl{github.com/anmo-fish/replicator-basin-verification}}.

The finite checks for the column bound, the small square construction, and the MWU clock can be carried out in the following order.

\begin{enumerate}
\item For the five maps in \eqref{eq:ja-three-representatives}, check passage through the crossing rectangles in \eqref{eq:ja-three-geometry}, the \hyperref[par:ja-three-band-filter]{selection} of the candidate bands in \eqref{eq:ja-three-band-check}, the leading row in \eqref{eq:ja-three-leader-check}, and the derivatives of the ratios held fixed along the corresponding intervals in \eqref{eq:ja-three-middle-derivatives} and \eqref{eq:ja-three-corner-derivatives}. To check the column count, start from the rewiring, history, and prime-by-prime tables \eqref{eq:ja-three-merge-input}, \eqref{eq:ja-three-history-input}, and \eqref{eq:ja-three-prime-input}. Then check the edge counts \eqref{eq:ja-three-prime-tally}--\eqref{eq:ja-three-edge-count}, the plane counts \eqref{eq:ja-three-axis-planes} and \eqref{eq:ja-three-other-planes}, and the bound on cells in \eqref{eq:ja-three-column-count}.
\item Use the crossings relative to the window midpoints in \eqref{eq:ja-small-signed-crossings} and \eqref{eq:ja-small-unsigned-crossings} to compute the durations, and check the increments in Table~\eqref{eq:ja-small-tag-window-table}. The command in window 13 is given by \eqref{eq:ja-small-tag-final-command} and the rates by \eqref{eq:ja-small-final-stack-speed} and \eqref{eq:ja-small-final-count-speed}. In the terminal comparison of Lemma~\ref{lem:ja-square-core}, compare row \(H\) with each competing row and the first stationary old column with each competing old column. The differences are affine in \(s_R,s_C\). Check the positive margins at all four corners of the rectangle in \eqref{eq:ja-square-core-release}.
\item Check the differences in \eqref{eq:mwu-clock-gap-minima} at the switching times in \eqref{eq:mwu-clock-endpoints}, their adjacent midpoints, and the extended endpoint \(5716\). Check the signs of \(T_v-a_jR_v\) and \(T_v-b_jR_v\) before and after the windows.
\end{enumerate}

\section{Basins under synchronous pure best response}\label{app:ja-best-response}

For Theorem~\ref{thm:update-rules}(3), partition the initial points by the outcome of the first update. From a pure profile \((i,j)\), the row player moves to \(\min\operatorname*{arg\,max}_a A_{aj}\) and the column player to \(\min\operatorname*{arg\,max}_b B_{ib}\). The target \(e\) is a fixed point because it is a strict equilibrium. Starting from each vertex, follow the updates until the path reaches \(e\) or repeats a vertex. This gives the set \(S_e\) of vertices that lead to \(e\).

Let \(C_i\) be the region of column strategies \(q\) for which the first update selects row \(i\), and let \(D_j\) be the region of row strategies \(p\) for which it selects column \(j\). Since ties go to the smaller index,
\[
\begin{aligned}
 C_i&=\{q\in\Delta^{m-1}:\ (Aq)_i>(Aq)_a\ (a<i),\
                              (Aq)_i\ge(Aq)_a\ (a>i)\},\\
 D_j&=\{p\in\Delta^{n-1}:\ (B^{\mathsf T}p)_j>(B^{\mathsf T}p)_b\ (b<j),\
                              (B^{\mathsf T}p)_j\ge(B^{\mathsf T}p)_b\ (b>j)\}.
\end{aligned}
\]
To test whether a payoff difference vanishes identically on the opponent's simplex, evaluate it at the vertices. A strict inequality for an identically zero difference gives an empty region, and a weak inequality for that difference can be dropped. The equality sets of the remaining strict inequalities have measure zero, so we may use weak inequalities to compute volumes.

If the original simplex has positive dimension, drop one coordinate, triangulate each region of the same dimension, and compute volume ratios from determinants of rational vertices. A region of lower dimension than the original simplex has probability zero. If the original simplex is a point, a region containing it has probability one. From the resulting \(\mu_q(C_i),\mu_p(D_j)\) and independence of the initial strategies we obtain \(V=\sum_{(i,j)\in S_e}\mu_q(C_i)\mu_p(D_j)\in\mathbb Q\).

\paragraph*{AI disclosure}
The author led the formulation of the research question and the development of the proof strategy and main technical constructions, revisiting the hypotheses and approach as the work progressed. OpenAI Codex was used to test hypotheses, implement verification and figure-generation code, critically review and edit the manuscript, and translate it into English.

\end{document}